\pdfoutput=1
\documentclass[sigconf,nonacm]{acmart}

\usepackage{graphicx}
\usepackage{amsmath}
\newtheorem{assumption}{Assumption}
\usepackage{tabularx,booktabs,multirow,array}
\usepackage{xspace}
\usepackage[ruled,vlined,linesnumbered]{algorithm2e}
\usepackage{xcolor}
\usepackage{arydshln}
\usepackage{nicematrix}
\usepackage{hyperref}
\usepackage{cleveref}
\usepackage{amsthm}
\usepackage{stmaryrd}

\DeclareFontFamily{U}{stmry}{}
\DeclareFontShape{U}{stmry}{m}{n}{<-5.5>stmary5<5.5-6.5>stmary6<6.5-7.5>stmary7<7.5-8.5>stmary8<8.5-9.5>stmary9<9.5->stmary10}{}
\DeclareFontShape{U}{stmry}{b}{n}{<->ssub*stmry/m/n}{}
\usepackage{tikz}
\usepackage{enumitem}
\usetikzlibrary{arrows.meta,calc}
\expandafter\let\csname endtabular*\endcsname\endtabular
\hypersetup{colorlinks,linkcolor=blue!60!black,citecolor=blue!60!black,urlcolor=blue!60!black}
\usepackage{pgfplots}
\pgfplotsset{compat=1.18}
\usepgfplotslibrary{groupplots}

\newcommand{\ct}{\mathsf{ct}}
\newcommand{\bbf}[1]{\mathbf{#1}}

\newcommand{\bfx}{\mathbf{x}}
\newcommand{\bff}{\mathbf{f}}
\newcommand{\bfu}{\mathbf{u}}
\newcommand{\bfy}{\mathbf{y}}
\newcommand{\bfh}{\mathbf{h}}
\newcommand{\ini}{\mathsf{ini}}

\crefname{assumption}{Assumption}{Assumptions}
\Crefname{assumption}{Assumption}{Assumptions}

\title{Computationally Efficient Nonlinear Encrypted Dynamic Control with Fully Homomorphic Encryption}

\author{Saebyul Jung}
\affiliation{%
  \institution{Seoul National University}
  \city{Seoul}
  \country{Republic of Korea}}
\email{newstar0329@snu.ac.kr}

\author{Taeseong Kim}
\affiliation{%
  \institution{Seoul National University}
  \city{Seoul}
  \country{Republic of Korea}}
\email{kts1023@snu.ac.kr}

\author{Hanee Rhee}
\affiliation{%
  \institution{Seoul National University}
  \city{Seoul}
  \country{Republic of Korea}}
\email{hnrhee11@snu.ac.kr}

\author{Yeongjun Jang}
\affiliation{%
  \institution{Seoul National University}
  \city{Seoul}
  \country{Republic of Korea}}
\email{jangyj0512@snu.ac.kr}

\author{Junsoo Kim}
\affiliation{%
  \institution{Seoul National University of Science and Technology}
  \city{Seoul}
  \country{Republic of Korea}}
\email{junsookim@seoultech.ac.kr}

\author{Jung Hee Cheon}
\affiliation{%
  \institution{Seoul National University, \\  CryptoLab Inc.}
  \city{Seoul}
  \country{Republic of Korea}}
\email{jhcheon@snu.ac.kr}

\theoremstyle{remark}
\newtheorem{remark}{Remark}

\begin{document}

\begin{abstract}
Homomorphic encryption (HE) has been studied extensively for encrypted control. However, although nonlinearity is inherent in many control systems, evaluating nonlinear dynamic controllers over encrypted data remains challenging due to high computational costs and the need to sustain recursive computation. We develop an HE-friendly evaluation architecture by revisiting the bilinear representation of polynomial approximations to nonlinear controller equations. By separating state and input basis terms, this representation enables recursive updates of the lifted controller state without reconstructing the state basis at every iteration. For the core bilinear computation, our circuit achieves $O(\sqrt n)$ key-switching complexity, improving upon the $\Theta(n\log n)$ worst-case complexity of tensor-product evaluation, where $n$ is the maximum of the state and input basis dimensions. 
We further improve efficiency through alternating state layouts, controller-output fusion, and linear-layer fusion into bootstrapping.
We implement both approaches using the same CKKS library and evaluate them on an inverted pendulum and a quadruple-tank system. Our method achieves speedups of $3.02\times$ and $19.6\times$, respectively, based on the maximum per-iteration latency, and completes controller evaluation within the sampling periods in both benchmarks, whereas the tensor-product implementation exceeds them.
\end{abstract}




\maketitle

 % introduction
\section{Introduction}

%%%%%%%%%%%%%%%%%%%%%%%%%%%%%%%%%%
Outsourcing control computations to a remote controller can reduce the computational burden on the plant~\cite{schulzedarup2021encrypted}. At each sampling instant, the plant transmits sensor measurements to the controller, which computes the control input and updates its internal state for the next iteration. The measurements, control inputs, and controller states may contain sensitive information about the plant's operating conditions and behavior. Confidentiality is therefore required not only against network eavesdroppers during transmission but also against the remote controller performing the computations.

%%%%%%%%%%%%%%%%%%%%%%%%%%%%%%%%%%%

Privacy-preserving techniques include differential privacy (DP), secure multi-party computation (MPC), and homomorphic encryption (HE). DP limits information disclosure through randomized perturbations, which can affect control performance~\cite{dp2006,Yazdani2023DPLQ}. MPC enables joint computation over private inputs but typically requires interaction among participating parties, introducing communication overhead~\cite{MPC-GMW1987,MPC-Yao1982,AdelipourHaeri2024}. HE instead allows the remote controller to compute directly on encrypted data without decryption~\cite{Gentry2009fhe,FV2012,BGV2014,CKKS17}. This capability has enabled encrypted-control implementations that evaluate controller equations over encrypted measurements and states~\cite{KogiFuji15,FaroSham17,schulzedarup2021encrypted,KimTAC23,inputoutput24,jang2025ringlwe,KawaSawa26,Patent2024,kim2021toward,hong2025arx}.

%%%%%%%%%%%%%%%%%%%%%%%%%%%%%%%%%%%

Existing studies on HE-based control have primarily considered linear controllers, whose updates admit relatively simple homomorphic circuits~\cite{KogiFuji15,FaroSham17,schulzedarup2021encrypted,KimTAC23,inputoutput24,jang2025ringlwe}. Nonlinearity is inherent in many control systems, however, motivating encrypted implementations that retain nonlinear controller dynamics.
Polynomial approximation provides a common way to evaluate nonlinear functions under HE~\cite{ckks-poly-logistic,ckks-poly-minimaxLee22}. 
For dynamic controllers, the resulting multivariate polynomials depend jointly on the controller state and plant output. A straightforward approach evaluates them over the tensor product of monomial bases, reconstructing the state basis and forming the products at every sampling instant. The same polynomials can also be evaluated as bilinear forms of the two bases, without explicitly constructing their tensor product. Although these formulations have the same asymptotic arithmetic complexity in plaintext, they can incur substantially different costs under HE. This difference motivates an HE-friendly evaluation architecture that reduces costly encrypted operations to meet the sampling deadline.

%%%%%%%%%%%%%%%%%%%%%%%%%%%%%%%%%%%

We develop an HE-friendly evaluation architecture by revisiting the bilinear representation of polynomially approximated nonlinear controller dynamics. The update propagates the lifted controller state across iterations, avoiding expensive repeated reconstruction of its monomial basis. We reduce the lifted dimension through monomial basis selection and design homomorphic circuits with alternating state layouts and circuit fusion to lower computational cost and level consumption. To maintain accuracy throughout recursive operation, we analyze approximation-error propagation and derive a sufficient condition for periodic re-lifting to control the accumulated lifted-state discrepancy. CKKS implementations on an inverted pendulum and a quadruple-tank system demonstrate faster evaluation than the tensor-product approach while completing controller computation within the sampling periods.

%%%%%%%%%%%%%%%%%%%%%%%%%%%%%%%%%%%

\subsection{Our Contributions}
\begin{itemize}[leftmargin=1.5em]
    \item \textbf{HE-friendly Evaluation Architecture.}
    We formulate a recursive lifted-state update for a given analytic nonlinear dynamic controller by revisiting its bilinear representation. The lifted state is propagated directly across iterations, avoiding repeated reconstruction of its monomials. We use Smolyak basis selection to limit the lifted dimension. To control approximation errors over repeated updates, we analyze their propagation and derive a sufficient re-lifting condition that bounds the closed-loop deviation under the stated robustness assumptions.
    
    \item \textbf{Computationally Efficient Homomorphic Evaluation Algorithm and Circuits.}
    Our bilinear evaluation circuit reduces the worst-case key-switching complexity from $\Theta(n\log n)$ for explicit tensor-product evaluation to $O(\sqrt n)$ under the stated packing assumptions, where $n$ is the larger state or input basis dimension. Building on this circuit, alternating state layouts further reduce key-switching counts and state-level consumption. Controller-output fusion and fusion of linear transformations into bootstrapping provide additional computational savings.

    \item \textbf{End-to-end Evaluation within the Sampling Periods.}
    We implement both approaches using the same CKKS library and evaluate an inverted pendulum and a quadruple-tank system on an NVIDIA RTX~4090 GPU. Our method achieves speedups of $3.02\times$ and $19.6\times$, respectively, based on the maximum per-iteration latency, and completes controller evaluation within the corresponding sampling periods of $20$\,ms and $100$\,ms, whereas the tensor-product implementation exceeds both timing budgets.
\end{itemize}

\subsection{Technical Overview }
\paragraph{Bilinear representation and lifted-state reuse.}
Consider an analytic nonlinear dynamic controller
\[
    \mathbf x_{k+1}=\mathbf f(\mathbf x_k,\mathbf y_k),
    \qquad
    \mathbf u_k=\mathbf h(\mathbf x_k).
\]
We approximate its equations by multivariate polynomials and lift the controller state and input separately into monomial vectors $\mathbf z_k=\bbf{\Phi}_1(\mathbf x_k)\in\mathbb R^p$ and $\mathbf v_k=\bbf{\Phi}_2(\mathbf y_k)\in\mathbb R^q$. Let $\widehat{\mathbf z}_k$ denote the approximate lifted state maintained by the controller, initialized as $\widehat{\mathbf z}_0=\bbf{\Phi}_1(\mathbf x_0)$. Expanding each monomial update and retaining the selected basis terms gives
\[
    \widehat{\mathbf z}_{k+1}[i]
    =\widehat{\mathbf z}_k^{\mathsf T}\mathbf C_i\mathbf v_k,
    \qquad i=0,\ldots,p-1,
\]
where $[i]$ denotes the $(i+1)$-th coordinate and the coefficient matrices $\mathbf C_i\in\mathbb R^{p\times q}$ are computed offline from the controller equations. The output approximation similarly takes the form $\widehat{\mathbf u}_k=\mathbf H\widehat{\mathbf z}_k$, where $\mathbf H$ contains the polynomial output coefficients. The updated lifted state is retained for the next iteration, avoiding the costly reconstruction of state monomials under HE.

\paragraph{Error control through re-lifting.}
Residuals from polynomial approximation and basis restriction can propagate through repeated updates, causing $\widehat{\mathbf z}_k$ to deviate from the monomials of $\widehat{\mathbf x}_k=\mathbf P\widehat{\mathbf z}_k$, where $\mathbf P$ selects the original state coordinates. We measure this discrepancy and periodically reconstruct the lifted state:
\[
    \mathbf e_k^{\mathsf{lift}}
    =\widehat{\mathbf z}_k-\bbf{\Phi}_1(\widehat{\mathbf x}_k),
    \qquad
    \widehat{\mathbf z}_k\leftarrow\bbf{\Phi}_1(\widehat{\mathbf x}_k).
\]
This \textit{re-lifting} restores the monomial relations while preserving the controller-state coordinates. Accounting for the per-update residuals and their propagation, we derive a sufficient condition on the re-lifting period that bounds the closed-loop deviation under the stated robustness assumptions.

\paragraph{Homomorphic evaluation circuit.}
Our basic circuit first applies the plaintext coefficients to the encrypted lifted input and then computes inner products with the retained encrypted state:
\[
\begin{aligned}
    \llbracket\mathbf a_{i,k}\rrbracket
    =\underbrace{\mathbf C_i\llbracket\mathbf v_k\rrbracket}_{\text{PCMV}} \rightarrow
    \llbracket\widehat{\mathbf z}_{k+1}[i]\rrbracket
    \approx
    \underbrace{
        \llbracket\widehat{\mathbf z}_k\rrbracket^{\mathsf T}
        \llbracket\mathbf a_{i,k}\rrbracket
    }_{\text{inner product}},
    \qquad i=0,\ldots,p-1.
\end{aligned}
\]
Here, the ciphertext SIMD property enables parallel evaluation across coordinates. We use BSGS optimization to reduce the PCMV key-switching, but recursive evaluation also requires the output packing to match the input packing of the next iteration. Our basic circuit therefore rearranges the inner-product results before retaining the updated state. This step incurs additional rotations and level consumption, which we reduce through the alternating-layout construction described next.

\paragraph{Alternating state layouts.}
We reduce rearrangement overhead by alternating between two layouts: $\mathcal R$ repeats the state vector across blocks, while $\mathcal T$ repeats each coordinate within its block. For two coordinates,
\[
    \mathcal R:[z_0,z_1\mid z_0,z_1],
    \qquad
    \mathcal T:[z_0,z_0\mid z_1,z_1].
\]
By adapting the PCMV output arrangement, an update from $\mathcal R$ produces $\mathcal T$, and the next returns to $\mathcal R$. The first transition replaces gathering with within-block replication; the second produces $\mathcal R$ directly through block summation. This reduces rearrangement rotations and averages $1.5$ retained-state levels per update:
\[
    \underbrace{\llbracket\widehat{\mathbf z}_k\rrbracket}_{\mathcal R}
    \xrightarrow{\text{2 levels}}
    \underbrace{\llbracket\widehat{\mathbf z}_{k+1}\rrbracket}_{\mathcal T}
    \xrightarrow{\text{1 level}}
    \underbrace{\llbracket\widehat{\mathbf z}_{k+2}\rrbracket}_{\mathcal R}.
\]

\paragraph{Further optimizations.}
With $\mathbf A(\mathbf v_k)[i,:]=(\mathbf C_i\mathbf v_k)^{\mathsf T}$, we combine the state update and output evaluation as
\[
    \begin{pmatrix}\widehat{\mathbf z}_{k+1}\\ \widehat{\mathbf u}_k\end{pmatrix}
    =
    \begin{pmatrix}\mathbf A(\mathbf v_k)\\ \mathbf H\end{pmatrix}
    \widehat{\mathbf z}_k.
\]
When packing capacity permits, the additional output rows share multiplication and summation operations with the state update; a separate mask extracts only $\widehat{\mathbf u}_k$ for transmission. We also rewrite the update as $\widehat{\mathbf z}_{k+1}=\sum_r\mathbf v_k[r]\mathbf K_r\widehat{\mathbf z}_k$, where $\mathbf K_r[i,j]=\mathbf C_i[j,r]$, and incorporate the fixed state-side linear transformation into scheduled bootstrapping, eliminating its separate evaluation at those steps.

\subsection{Related Works}
Most encrypted-control studies focus on linear controllers~\cite{FaroSham17,KogiFuji15,schulzedarup2021encrypted,KimTAC23,jang2025ringlwe,song2025rationalcanonical}, which admit simple homomorphic circuits. To handle nonlinearities, Teranishi et al.~\cite{TeraKogi20} delegate nonlinear computation to the plant, requiring per-iteration state decryption and additional communication. Aoki et al.~\cite{AokiMiya26} and Bian et al.~\cite{fhecap2025} instead evaluate nonlinear actuation under encryption using polynomial approximation and piecewise evaluation with homomorphic lookup tables, respectively. Bian et al.~\cite{ENClose} support dynamic controllers through bootstrapping, but nonlinearities remain confined to actuation. Their end-to-end latencies exceed 10 s in some experiments, limiting applicability to systems with short sampling periods.

Other approaches address recursive evaluation through controller reformulation. ARX-based methods~\cite{kim2021toward,hong2025arx} express the controller output using input--output histories and employ re-encryption~\cite{KimTAC23} to avoid bootstrapping. However, higher accuracy in the approximation-based construction of Hong et al.~\cite{hong2025arx} requires longer histories and greater per-update computation, while output re-encryption introduces additional communication.

Koopman- and Carleman-based encrypted nonlinear control approaches share our use of lifted representations of nonlinear dynamics. Kawakami et al.~\cite{KawaSawa26} identify a lifted plant model using EDMDc and compute an LQR feedback gain offline; online, nonlinear lifting is performed at the edge and the cloud evaluates encrypted linear feedback. Tanaka et al.~\cite{Patent2024} lift a nonlinear dynamic controller, including state--input monomials, but subsequently fit an LTI surrogate for encrypted implementation. Our work addresses the cost of evaluating the lifted bilinear controller dynamics themselves: we design efficient HE circuits for recursive state updates and periodic re-lifting, enabling nonlinear controller evaluation without additional communication rounds.

% preliminaries
\section{Preliminaries}\label{sec:preliminary}
In this section, we summarize the notation and review the CKKS scheme and some important concepts used in our paper.

\paragraph{Notations}
We use boldface lowercase letters for vectors and boldface uppercase letters for matrices, e.g.,
$\mathbf{v} \in \mathbb{C}^{d_2}$ and $\mathbf{A} \in \mathbb{C}^{d_1 \times d_2}$.
We use $O(\cdot)$ and $\Theta(\cdot)$ for asymptotic upper bounds and tight bounds, respectively.
For the vector inputs, the symbols $\otimes$, $\odot$ and $+$ denote tensor (Kronecker) product, element-wise multiplication and addition, respectively.
For $a,b \in \mathbb{R}$ with $a \leq b$, we define $[a,b] := \{x \in \mathbb{R} \mid a \leq x \leq b\}$. 
The superscript ${}^{\mathsf T}$ denotes the transpose of a vector or matrix.
For matrices with the same number of columns, $[\mathbf A;\mathbf B]$ denotes their vertical concatenation.
For an $(|\alpha|+|\beta|)$-times continuously differentiable function $f(\mathbf{x},\mathbf{y})$, we denote its mixed partial derivative by
\[
    \partial_{\mathbf{x}}^{\alpha}\partial_{\mathbf{y}}^{\beta}f
    :=
    \frac{\partial^{|\alpha|+|\beta|}f}
    {\partial x_1^{\alpha_1}\cdots\partial x_m^{\alpha_m}
     \partial y_1^{\beta_1}\cdots\partial y_n^{\beta_n}},
\]
where $\partial$ denotes partial differentiation,
$\alpha \in \mathbb{Z}_{\geq 0}^{m}$ and $\beta \in \mathbb{Z}_{\geq 0}^{n}$ are multi-indices, $|\alpha|=\sum_{i=1}^{m}\alpha_i$, and $|\beta|=\sum_{j=1}^{n}\beta_j$.

\subsection{The CKKS Scheme}
We employ the Cheon--Kim--Kim--Song (CKKS) scheme~\cite{CKKS17}, which supports approximate arithmetic over real and complex numbers.
Let $N$ be the ring degree, which is a power-of-two, and $\ell$ denote the ciphertext level.
CKKS supports single-instruction-multiple-data (SIMD) arithmetic, allowing a single ciphertext to hold $N/2$ complex values, called slots, and process them in parallel.

\paragraph{Encryption/Decryption}
A message vector is encrypted using a public key ($\mathsf{pk}$) and approximately recovered by decryption using the corresponding secret key ($\mathsf{sk}$).
For $\mathbf z\in\mathbb C^{N/2}$, we denote its encryption by $\llbracket\mathbf z\rrbracket$; decrypting this ciphertext yields $\mathbf z$ up to a small approximation error. Detailed equations are shown in \Cref{appendix:CKKS}.

\paragraph{Arithmetic Operations}
CKKS supports the following operations on encrypted message vectors. For ciphertexts $\mathsf{ct}=\llbracket\mathbf z\rrbracket$ and $\mathsf{ct}'=\llbracket\mathbf z'\rrbracket$, the results below hold up to approximation errors:

\begin{itemize}[leftmargin=1.5em]
    \item \textbf{Addition.}
    $\operatorname{Add}(\mathsf{ct},\mathsf{ct}')$ returns a ciphertext encrypting $\mathbf z+\mathbf z'$.

    \item \textbf{Multiplication.}
     $\operatorname{Mult}(\mathsf{ct},\mathsf{ct}')$ returns a ciphertext encrypting the slot-wise product $\mathbf z\odot\mathbf z'$. For an unencrypted plaintext vector $\mathbf w$, plaintext--ciphertext multiplication $\operatorname{PMult}(\mathbf w,\mathsf{ct})$ returns a ciphertext encrypting $\mathbf w\odot\mathbf z$.

    \item \textbf{Rotation.}
    $\operatorname{Rot}(\mathsf{ct};r)$ returns a ciphertext encrypting the cyclic left shift of $\mathbf z$ by $r$ slots.

    \item \textbf{Conjugation.}
    $\operatorname{Conj}(\mathsf{ct})$ returns a ciphertext encrypting the componentwise complex conjugate $\overline{\mathbf z}$.
    
\end{itemize}

\noindent Some of these operations require additional procedures:
\begin{itemize}[leftmargin=1.5em]
    \item \textbf{Key-switching.}
    Following $\operatorname{Mult}$, $\operatorname{Rot}$, or $\operatorname{Conj}$, key-switching restores the ciphertext to its standard form for decryption under the original $\mathsf{sk}$. It is a major source of computational cost.

    \item \textbf{Rescaling.}
    After multiplications ($\operatorname{Mult}, \operatorname{PMult}$), rescaling adjusts the ciphertext scale,
    consuming one level.
\end{itemize}

\paragraph{Bootstrapping}
Since rescaling consumes levels, only a limited number of successive multiplications can be performed. When remaining levels are insufficient, bootstrapping (BTS)~\cite{ckksbts} restores levels while approximately preserving the message, enabling further computation. Despite efforts to improve its efficiency~\cite{betterckksbts,sse,grafting,ckksbts_pkc26}, it remains the most computationally expensive operation in CKKS.

\paragraph{Plaintext--ciphertext matrix--vector multiplication (PCMV)}
Given a plaintext matrix $\mathbf A\in\mathbb C^{r\times c}$ and an encrypted vector $\llbracket \mathbf z \rrbracket$ for $\bbf{z} \in\mathbb C^c$,
PCMV multiplication computes $\llbracket\mathbf A\mathbf z\rrbracket$ homomorphically. For power-of-two dimensions $r\le c\le N/2$, define
$
 \mathbf d_\ell
 =\bigl(\mathbf A[t\bmod r,(t+\ell)\bmod c]\bigr)_{t=0}^{c-1},
 ~ 0\le\ell<r.
$
Using the diagonal method~\cite{BSGS_diag_HS2014} and its rectangular variant~\cite{gazelle},
\[
 \llbracket\mathbf A\mathbf z\rrbracket
 =\sum_{\ell=0}^{r-1}
 \operatorname{PMult}\!\left(
  \mathbf d_\ell,
  \operatorname{Rot}(\llbracket\mathbf z\rrbracket;\ell)
 \right).
\]

To reduce rotations, the baby-step giant-step (BSGS) method~\cite{BSGS_HS2018} decomposes each diagonal index as $\ell=jn_1+i$, where $1\le n_1\le c$ and $n_2=\lceil c/n_1\rceil$. Each baby rotation $\operatorname{Rot}(\llbracket\mathbf z\rrbracket;i)$ is reused across $j$:
\begin{equation*}
 \llbracket\mathbf A\mathbf z\rrbracket
 =
 \sum_{j=0}^{n_2-1}
 \operatorname{Rot}\!\left(
  \sum_{i=0}^{n_1-1}
  \operatorname{PMult}\!\left(
   \operatorname{Rot}(\mathbf d_{jn_1+i};-jn_1),
   \operatorname{Rot}(\llbracket\mathbf z\rrbracket;i)
  \right);
  jn_1
 \right).
\end{equation*}

Here, $\mathbf d_k=\mathbf0$ for $k\ge c$, and the plaintext rotations are precomputed.
This requires at most $n_1-1$ baby rotations and $n_2-1$ giant rotations. Choosing $n_1\approx\sqrt c$ reduces the rotation count from $c-1$ to $n_1+n_2-2=O(\sqrt c)$, while retaining $c$ $\operatorname{PMult}$s.

\subsection{Carleman Bilinearization}\label{subsec:carleman-bilin}

Functions of the state, called observables, represent nonlinear dynamics in higher dimensions.
The Koopman operator~\cite{Koopman1931} linearly advances observables to the next step.
For analytic discrete-time dynamics, monomial observables yield an infinite-dimensional Carleman representation
where the power series converges~\cite{Carleman}.
For controller dynamics depending on state and input,
separate monomial liftings give a bilinear representation in the lifted state and lifted input.
Truncation yields a finite-dimensional approximation.

Now, consider a nonlinear controller in discrete time:
\begin{equation}
\begin{aligned}
    \mathbf{x}_{k+1}
    = \mathbf{f}(\mathbf{x}_k,\mathbf{y}_k),
    \qquad  
    \mathbf{u}_k
    = \mathbf{h}(\mathbf{x}_k),
\end{aligned}
\label{eq:general-nonlinear-controller}
\end{equation}
where $k=0,1,2,\ldots$ is the discrete-time index, $\bbf{x}_{0} = \bbf{x}^\ini$, and
$\mathbf{x}_k\in\mathbb{R}^{m}$,
$\mathbf{y}_k\in\mathbb{R}^{n}$, and
$\mathbf{u}_k\in\mathbb{R}^{\ell}$ denote the controller state, sensor measurement, and controller output, respectively.
The functions
$\mathbf{f}=(f_1,\ldots,f_m)^{\mathsf T}:
\mathbb{R}^m\times\mathbb{R}^n\rightarrow\mathbb{R}^m$
and
$\mathbf{h}=(h_1,\ldots,h_\ell)^{\mathsf T}:
\mathbb{R}^m\rightarrow\mathbb{R}^\ell$
describe the state update and controller output,
respectively, and are assumed to be analytic.

\paragraph{Monomial lifting.}
To define the monomial observables, consider
$\mathbf{x}=(x_1,\ldots,x_m)^{\mathsf T}$ and
$\mathbf{y}=(y_1,\ldots,y_n)^{\mathsf T}$.
Let
$\bbf{\alpha}=(\alpha_1,\ldots,\alpha_m)\in\mathbb{Z}_{\geq0}^{m}$
and
$\mathbf{\beta}=(\beta_1,\ldots,\beta_n)\in\mathbb{Z}_{\geq0}^{n}$
be multi-indices, and write

\begin{equation}
\label{eq:multiindex_rep}
\begin{aligned}
    \mathbf{x}^{\alpha}
    &:= \prod_{j=1}^{m}x_j^{\alpha_j},
    &
    \mathbf{y}^{\beta}
    &:= \prod_{j=1}^{n}y_j^{\beta_j}.
\end{aligned}
\end{equation}

Let $\Lambda_{\mathbf{x}}\subset\mathbb{Z}_{\geq0}^{m}$,
$\Lambda_{\mathbf{y}}\subset\mathbb{Z}_{\geq0}^{n}$
be finite ordered multi-index sets for the controller state and input, respectively, and define lifting maps
\begin{equation}
    \bbf{\Phi}_1(\mathbf{x})
    = (\bbf{x}^{\alpha})_{\alpha\in\Lambda_{\mathbf{x}}}
    \in\mathbb{R}^{p},
    \quad
    \bbf{\Phi}_2(\mathbf{y})
    = (\bbf{y}^{\beta})_{\beta\in\Lambda_{\mathbf{y}}}
    \in\mathbb{R}^{q},
\label{eq:carleman-lifting-bases}
\end{equation}
where $p=|\Lambda_{\mathbf{x}}| \geq m$ and $q=|\Lambda_{\mathbf{y}}| \geq n$ are the lifted dimensions.
We choose $\mathbf{\Phi}_1(\mathbf{x})[0]=1$ and
$\mathbf{\Phi}_1(\mathbf{x})[j]=x_j$
for $j=1,\ldots,m$.

\paragraph{Lifted state update.}
The next lifted state $\bbf{\Phi}_1(\mathbf{x}_{k+1})$
can be approximated using products of the selected
state and input monomials, yielding a finite bilinear
representation.
The lifted dynamics satisfy
\begin{equation}
    \bbf{\Phi}_1(\mathbf{x}_{k+1})
    =
    \begin{bmatrix}
        \bbf{\Phi}_1(\bbf x_{k})^{\mathsf T}\mathbf{C}_0\bbf{\Phi}_2(\bbf y_k)\\
        \vdots\\
        \bbf{\Phi}_1(\bbf x_{k})^{\mathsf T}\mathbf{C}_{p-1}\bbf{\Phi}_2(\bbf y_k)
    \end{bmatrix}
    +\mathbf{r}(\mathbf{x}_k,\mathbf{y}_k),
\label{eq:carleman-lifted-dynamics}
\end{equation}
where $\mathbf{C}_i\in\mathbb{R}^{p\times q}$
for $i=0,\ldots,p-1$ are constant coefficient matrices,
and $\mathbf{r}:\mathbb{R}^m\times\mathbb{R}^n
\rightarrow\mathbb{R}^p$ denotes the approximation residual.

\paragraph{Lifted controller output.}
The controller output
is given by
\begin{equation*}
    \mathbf{u}_k
    =
    \mathbf{H}\mathbf{\Phi}_1(\mathbf{x}_k)
    +
    \mathbf{r}_h(\mathbf{x}_k),
\end{equation*}
where $\mathbf{H}\in\mathbb{R}^{\ell\times p}$ is a constant
coefficient matrix and
$\mathbf{r}_h:\mathbb{R}^m\to\mathbb{R}^{\ell}$
denotes the output approximation residual.

\subsection{Smolyak Algorithm}
\label{subsec:smolyak}
Smolyak algorithm~\cite{smolyak1963} approximates a multivariate function
by a sparse combination of low-level tensor-product interpolants, avoiding the
full tensor grid whose size grows exponentially with the number of variables.
After an affine change of variables mapping the bounded domain of the controller state and input to $[-1,1]^{m+n}$, we use the nested
Clenshaw-Curtis points $S_i$~\cite{clenshaw1960method}, with $|S_0|=1$ and
$|S_i|=2^i+1$ for $i\ge1$. Since interpolation on $S_i$ is exact for polynomials
of degree less than $|S_i|$, an exponent $p$ requires level
$\lambda(p):=\min\{i : |S_i|>p\}$, that is, $\lambda(0)=0$, $\lambda(1)=1$, and
$\lambda(p)=\lceil\log_2 p\rceil$ for $p\ge 2$. The level-$L$ approximation
combines interpolants on $S_{i_1}\times\cdots\times S_{i_{m+n}}$ with
$i_1+\cdots+i_{m+n}\le L$, so its output lies in the Smolyak space
\begin{equation} \label{eq:gamma_L}
    \Gamma(L)=\Bigl\{\mathbf{x}^{\alpha}\mathbf{y}^{\beta} :
    \textstyle\sum_{i=1}^{m}\lambda(\alpha_i)+\sum_{j=1}^{n}\lambda(\beta_j)\le L\Bigr\}.
\end{equation}
Unless otherwise stated, we select the state and input lifting bases from
$\Gamma(L)$, with $\lambda$ as the cost of each exponent. Further details are provided
in~\Cref{appendix:smolyak-detail}.

\subsection{Threat Model}\label{sec:threat-model}
Considering outsourced control setting, we assume the controller is a semi-honest server: it follows the protocol but may attempt to infer private information from the available data.

The vector dimensions, coefficient matrices $\mathbf{C}_i$ and $\mathbf{H}$, liftings $\mathbf{\Phi}_1$ and $\mathbf{\Phi}_2$, and controller maps $\bf f$ and $\bf h$ are public.
Our security goal is to protect the confidentiality of the sensor output $\mathbf{y}_k$, the controller state $\mathbf{x}_k$, and the controller output $\mathbf{u}_k$ from the controller.

\begin{figure*}[ht!]
    \centering
    \resizebox{0.85\textwidth}{!}{%
        \begingroup
\colorlet{ecPlain}{blue!75!black}
\colorlet{ecCipher}{orange!86!black}
\colorlet{ecText}{black}
\colorlet{ecMuted}{black}
\colorlet{ecRefresh}{green!40!black}
\begin{tikzpicture}[
    x=1cm,y=1cm,
    every node/.style={font=\sffamily\fontsize{10}{12}\selectfont,text=ecText},
    pblock/.style={draw=ecPlain!55,fill=blue!7,line width=.65pt,
        rounded corners=6pt,align=center,inner sep=5pt,
        minimum height=1.14cm},
    cblock/.style={draw=ecCipher!65,fill=orange!12,line width=.65pt,
        rounded corners=6pt,align=center,inner sep=5pt,
        minimum height=1.14cm},
    bridge/.style={draw=black!28,fill=black!2,line width=.65pt,
        rounded corners=6pt,align=center,inner sep=5pt,
        minimum height=1.14cm},
    plain/.style={draw=ecPlain,line width=.95pt,
        -{Latex[length=2.05mm,width=1.35mm]},rounded corners=9pt},
    cipher/.style={draw=ecCipher,line width=.95pt,
        -{Latex[length=2.05mm,width=1.35mm]},rounded corners=9pt},
    small/.style={font=\sffamily\fontsize{8.8}{10.5}\selectfont,text=ecMuted},
    domainhead/.style={font=\sffamily\bfseries\fontsize{12}{14}\selectfont},
    title/.style={font=\sffamily\bfseries\fontsize{10}{12}\selectfont}
]

\path[use as bounding box] (-.10,1.45) rectangle (20.36,6.42);

% Domain headers.
\node[domainhead,anchor=west] at (.18,6.02) {Plant-side};
\node[domainhead,anchor=west] at (10.48,6.02) {Controller-side};

\draw[black!17,line width=.55pt]
    (.18,5.58) -- (8.52,5.58);
\draw[black!17,line width=.55pt]
    (10.48,5.58) -- (20.02,5.58);

% Plant-side.
\node[pblock,minimum width=1.90cm,minimum height=1.20cm]
    (plant) at (1.28,3.575)
    {\textbf{Plant}};

\node[pblock,minimum width=5.54cm,minimum height=1.14cm]
    (sensor) at (5.645,4.55)
    {\textbf{Sensor}\\[4pt]
     $\mathbf{y}_k\longmapsto\boldsymbol{\Phi}_2(\mathbf{y}_k),
     ~~
     \operatorname{Encrypt}\boldsymbol{\Phi}_2(\mathbf{y}_k)$};

\node[pblock,minimum width=5.54cm]
    (act) at (5.645,2.60)
    {\textbf{Actuator}\\[4pt]
     {\color{black}Decrypt $\llbracket\mathbf{u}_k\rrbracket$ using $\mathsf{sk}$}};

% Controller-side.
\node[cblock,minimum width=7.10cm,minimum height=1.75cm]
    (update) at (14.03,4.55) {};

\node[title,anchor=west]
    at (10.80,5.11) {State update};

\node[small,anchor=east]
    at (17.26,5.11) {$i=0,\ldots,p-1$};

\node[font=\sffamily\fontsize{10}{12}\selectfont,text=black]
    at (14.03,4.61)
    {{\color{ecRefresh}Every $T$ steps:}\quad
     $\llbracket\mathbf{x}_k\rrbracket
     \longmapsto
     \llbracket\boldsymbol{\Phi}_1(\mathbf{x}_k)\rrbracket$};

\node[font=\sffamily\fontsize{10.5}{12.6}\selectfont,text=black]
    at (14.03,4.03)
    {$\llbracket\boldsymbol{\Phi}_1(\mathbf{x}_{k+1})[i]\rrbracket
       \approx
       \llbracket\boldsymbol{\Phi}_1(\mathbf{x}_k)^{\mathsf T}\rrbracket
       \mathbf{C}_i
       \llbracket\boldsymbol{\Phi}_2(\mathbf{y}_k)\rrbracket$};

\node[cblock,minimum width=7.10cm,minimum height=1.35cm]
    (output) at (14.03,2.60)
    {\textbf{Output evaluation}\\[4pt]
     $\llbracket\mathbf{u}_k\rrbracket
     =\mathbf{H}
     \llbracket\boldsymbol{\Phi}_1(\mathbf{x}_k)\rrbracket$};

% Boundary between plant-side and controller-side.
\path (sensor.east) -- (update.west)
    coordinate[midway] (boundary);

\draw[black!20,dash pattern=on 2.2pt off 3.2pt,line width=.5pt]
    (boundary |- 0,1.83) -- (boundary |- 0,5.38);

% Plant-side connections.
\draw[plain]
    (plant.north) -- (1.28,4.55) -- (sensor.west);

\node[small,anchor=south,text=black]
    at (2.03,4.72) {$\mathbf{y}_k$};

\draw[plain]
    (act.west) -- (1.28,2.60) -- (plant.south);

\node[small,anchor=north,text=black]
    at (2.03,2.43) {$\mathbf{u}_k$};

% Plant-to-controller encrypted signal.
\draw[cipher]
    (sensor.east) --
    node[midway,above,small,text=black]
    {$\llbracket\boldsymbol{\Phi}_2(\mathbf{y}_k)\rrbracket$}
    (update.west);

% Controller-to-plant encrypted signal.
\draw[cipher]
    (output.west) --
    node[midway,below,small,text=black]
    {$\llbracket\mathbf{u}_k\rrbracket$}
    (act.east);

% The output map reads the current lifted state.
\draw[cipher]
    (update.east)
    -- (19.15,4.55)
    -- (19.15,2.60)
    -- (output.east);

% Bootstrapping condition.
\node[small,text=ecRefresh,align=center,
      anchor=south,inner sep=1pt]
    at (18.80,4.76)
    {If level $=0$,\\bootstrap};

% Color legend.
\node[small,anchor=east,text=black]
    (ctlabel) at (20.02,6.02) {Ciphertext};

\draw[ecCipher,line width=1.2pt]
    ([xshift=-.13cm]ctlabel.west)
    -- ++(-.55,0) coordinate (ctline);

\node[small,anchor=east,text=black]
    (ptlabel) at ([xshift=-.45cm]ctline) {Plaintext};

\draw[ecPlain,line width=1.2pt]
    ([xshift=-.13cm]ptlabel.west) -- ++(-.55,0);

\end{tikzpicture}
\endgroup%
    }
    \Description{Block diagram split into a plant side and a controller side. On the plant side, the sensor measurement is lifted and encrypted before transmission, and the actuator decrypts the received encrypted control output and applies it to the plant. On the controller side, the encrypted lifted state is updated with the coefficient matrices, and the encrypted control output is evaluated from the lifted state.}
    \caption{
    Overview of the proposed encrypted nonlinear dynamic controller.
    Here, $\mathbf{x}_k$, $\mathbf{y}_k$, and $\mathbf{u}_k$ denote the controller state, sensor measurement, and controller output, respectively.
    The lifting maps $\boldsymbol{\Phi}_1$ and $\boldsymbol{\Phi}_2$ generate the lifted state and input bases; $p$ is the lifted state basis dimension, and $\mathbf{C}_i$ and $\mathbf{H}$ are the coefficient matrices for state update and output evaluation.
    Every $T$ steps, re-lifting (\Cref{subsec:Re-lifting}) reconstructs the lifted state from the current state $\mathbf{x}_k$ before the update.
    Bootstrapping can be performed when no levels remain for further computation.
    $\mathsf{sk}$ denotes the plant's secret key.
    $\llbracket \mathbf{z} \rrbracket$ denotes the encryption of $\mathbf{z}$.
    }
    \label{fig:pipeline}
\end{figure*}
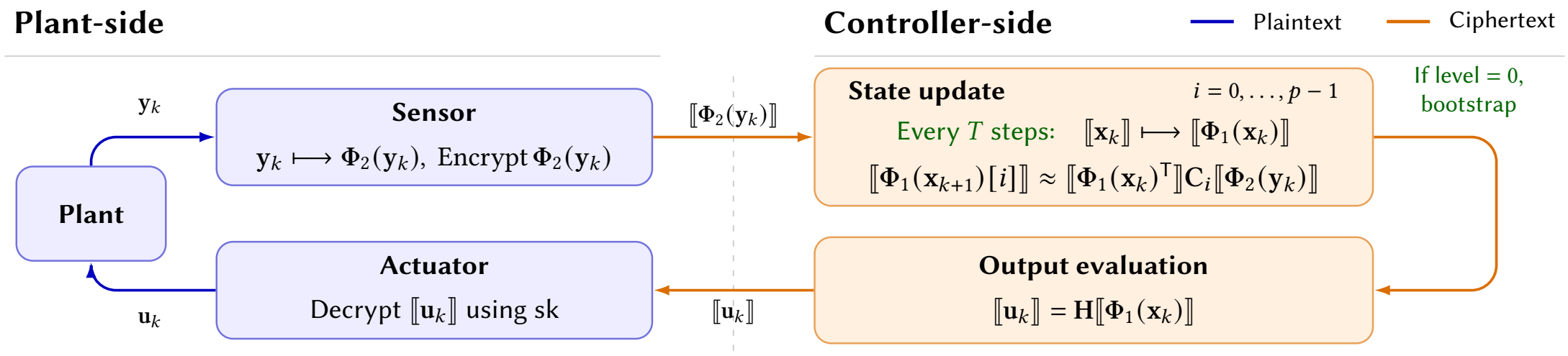

As shown in \Cref{fig:pipeline}, the plant holds the secret key, evaluates the lifted controller input $\mathbf{\Phi}_2(\mathbf{y}_k)$ from the sensor measurement, and sends its encryption to the controller, which holds the key-switching and bootstrapping keys but not the secret key.
It updates the encrypted lifted controller state $\llbracket\mathbf{\Phi}_1(\mathbf{x}_k)\rrbracket$ and computes the encrypted controller output $\llbracket\mathbf{u}_k\rrbracket$.
The actuator decrypts the returned ciphertext to recover the message and applies $\mathbf{u}_k$ as the plant input.

% figure - our pipeline
\section{Motivation}\label{sec:motivations}
In this section, we compare tensor-product and bilinear evaluation of polynomially approximated controller dynamics. Although the two formulations have comparable arithmetic complexity in plaintext, their different costs under HE motivate our evaluation architecture.

A straightforward way to approximate an analytic nonlinear function is using multivariate Taylor polynomials.
For an analytic function $\mathbf{f}(\mathbf{x}, \mathbf{y}) = (f_1, f_2, \cdots, f_m)$,
we approximate its components by Taylor polynomials of total degree at most $d$:
\begin{equation}\label{eq:multi_taylor}
    \widetilde f_i(\mathbf x,\mathbf y)
    =
    \sum_{|\alpha|+|\beta|\le d}
    \frac{
        \partial_{\mathbf x}^{\alpha}
        \partial_{\mathbf y}^{\beta}
        f_i(\mathbf 0,\mathbf 0)
    }{\alpha!\,\beta!}
    \mathbf x^\alpha\mathbf y^\beta,
    \qquad i=1,\ldots,m.
\end{equation}
Here, $\alpha!:=\prod_{r=1}^{m}\alpha_r!$ and $\beta!:=\prod_{r=1}^{n}\beta_r!$. 
An expansion about another point can be rewritten in the original variables.
Define $\widetilde{\mathbf f}:=(\widetilde f_1,\ldots,\widetilde f_m)^{\mathsf T}$.
If $\mathbf f$ is a polynomial of degree at most $d$, $\widetilde{\mathbf f}=\mathbf f$.

Each Taylor polynomial $\widetilde{f}_i$ can be evaluated by taking the inner product between a coefficient vector
$\mathbf{c} \in \mathbb{R}^{pq}$ and the tensor product of two lifted bases $\mathbf{\Phi}_1(\mathbf{x}) \otimes \mathbf{\Phi}_2(\mathbf{y})$. Alternatively, using Carleman bilinearization, it can be expressed in bilinear form as
$\widetilde{f}_i(\mathbf{x}, \mathbf{y}) = \mathbf{\Phi}_1(\mathbf{x})^\mathsf{T} \mathbf{C}_i \mathbf{\Phi}_2(\mathbf{y})$
for $\mathbf{C}_i \in \mathbb{R}^{p \times q}$, where
\[
    \mathbf C_i[\alpha,\beta]
    :=\frac{
        \partial_{\mathbf x}^{\alpha}
        \partial_{\mathbf y}^{\beta}
        f_i(\mathbf 0,\mathbf 0)
    }{\alpha!\,\beta!},
    \qquad
    \alpha\in\Lambda_{\mathbf{x}},\quad\beta\in\Lambda_{\mathbf{y}}.
\]
We assume each $\mathbf{\Phi}_1(\mathbf{x}) \in \mathbb{R}^p, \mathbf{\Phi}_2(\mathbf{y}) \in \mathbb{R}^q$
is fixed in a specific order.

\paragraph{Plaintext-perspective}
We compare the computational costs of the two methods. For the tensor-product, we need to calculate
\[
    \sum_{j = 0}^{p-1} \sum_{k = 0}^{q-1} \mathbf{C}_i[j, k]\mathbf{\Phi}_1(\mathbf{x})[j] \mathbf{\Phi}_2(\mathbf{y})[k], \quad i = 0, \ldots, {p-1},
\]
requiring $pq$ multiplications for calculating $\mathbf{\Phi}_1(\mathbf{x})[j] \cdot \mathbf{\Phi}_2(\mathbf{y})[k]$, and we need $p \cdot pq$ for the remaining evaluation. Here, $p$ is the dimension of output (number of $i$), and $pq$ is the number of multiplications between $\mathbf{C}_i[j, k]$ and $(\mathbf{\Phi}_1(\mathbf{x})[j]  \cdot \mathbf{\Phi}_2(\mathbf{y})[k])$ for each $j, k$.
Hence, tensor-product method requires $pq+p^2q$ scalar multiplications.

In the bilinear form, computing $\mathbf{C}_i\mathbf{\Phi_2(\mathbf{y})}$ requires $pq$ scalar multiplications, and the inner product with $\mathbf{\Phi}_1(\mathbf{x})$ requires $p$ scalar multiplications. Since we need to calculate for each $i = 0, 1, \ldots, p-1$, the total number of required scalar multiplications is $p^2q+p^2$. Hence, both methods have a computational complexity of $O(p^2q)$ in plaintext.

\paragraph{HE-perspective}
Under HE, however, the two formulations have significant differences in computation costs.

Let $P=2^{\lceil\log_2p\rceil}$. We compare the evaluation of the $p$ bilinear forms $\bbf{\Phi_1(\bbf{x})}^{\mathsf T}\mathbf C_i\bbf{\Phi_2(\bbf {y}})$, assuming sufficient ciphertext slots.

For tensor-product evaluation, we align the encrypted state and input as
\[
\begin{aligned}
    \mathsf{ct}_{\mathbf z}[rP+j]&=\mathbf \Phi_1(\bbf{x})[j],\\
    \mathsf{ct}_{\mathbf v}^{\mathrm{rep}}[rP+j]&=\mathbf \Phi_2(\bbf{y})[r],
\end{aligned}
\qquad r<q,\quad j<p,
\]
with zeros in padded positions. Ciphertext multiplication constructs the tensor-product terms:
\[
\begin{gathered}
    \mathsf{ct}_{\mathrm{tensor}}
    =
    \operatorname{Mult}
    \bigl(\mathsf{ct}_{\mathbf z},
          \mathsf{ct}_{\mathbf v}^{\mathrm{rep}}\bigr),\\
    \mathsf{ct}_{\mathrm{tensor}}[rP+j]
    \approx \mathbf \Phi_1(\bbf{x})[j]\mathbf\,\bbf{\Phi}_2(\bbf{y})[r].
\end{gathered}
\]
For each output coordinate $i$, we apply a plaintext vector satisfying $\mathbf c_i[rP+j]=\mathbf C_i[j,r]$ at valid positions and zero elsewhere:
\[
    \mathsf{ct}_i
    \leftarrow
    \operatorname{PMult}
    (\mathbf c_i,\mathsf{ct}_{\mathrm{tensor}}).
\]
We then reduce the weighted products:
\[
    \mathsf{ct}_i\leftarrow
    \operatorname{Add}
    \bigl(\mathsf{ct}_i,
          \operatorname{Rot}(\mathsf{ct}_i;2^\ell)\bigr),
\]
for $\ell=0,\ldots,\log_2P+\lceil\log_2q\rceil-1$. The result is
\[
    \mathsf{ct}_i[0]
    \approx
    \sum_{j=0}^{p-1}\sum_{r=0}^{q-1}
    \mathbf C_i[j,r]\mathbf \Phi_1(\bbf{x})[j]\mathbf \Phi_2(\bbf{y})[r]
    =
    \mathbf \Phi_1(\bbf{x})^{\mathsf T}\mathbf C_i\mathbf \Phi_2(\bbf{y}).
\]
This reduction is repeated separately for all $p$ outputs, requiring
\[
    \underbrace{p}_{\text{outputs}}
    \underbrace{
        \bigl(\log_2P+\lceil\log_2q\rceil\bigr)
    }_{\text{rotations per output}}
\]
rotations. Thus, when $p=\Theta(q)$ and the slot count is polynomial in $n=\max\{p,q\}$, the construction has $\Theta(n\log n)$ key-switching complexity. Packing restoration and the complete cost analysis are provided in~\Cref{app:direct-evaluation}.

For bilinear evaluation, we retain the repeated state packing and use the periodic input packing $\mathsf{ct}_{\mathbf v}[s]=\mathbf v[s\bmod q]$. The coefficient-dependent terms are generated by PCMV:
\[
    \mathsf{ct}_{\mathbf A}^{\mathrm{row}}
    =
    \sum_{a=0}^{q-1}
    \operatorname{PMult}
    \bigl(\mathbf W_a^{\mathrm{row}},
          \operatorname{Rot}(\mathsf{ct}_{\mathbf v};a)\bigr),
\]
where $\mathbf W_a^{\mathrm{row}}$ are plaintext vectors precomputed from the coefficient matrices $\mathbf C_i$. Their entries are arranged so that
\[
    \mathsf{ct}_{\mathbf A}^{\mathrm{row}}[iP+j]
    \approx
    \sum_{r=0}^{q-1}\mathbf C_i[j,r]\mathbf \Phi_2(\bbf{y})[r],
    \qquad i,j<p.
\]
Multiplication with the retained state gives
$
    \mathsf{ct}
    \leftarrow
    \operatorname{Mult}
    (\mathsf{ct}_{\mathbf A}^{\mathrm{row}},
     \mathsf{ct}_{\mathbf z}).
$
A common reduction computes all output coordinates simultaneously:
$
    \mathsf{ct}\leftarrow
    \operatorname{Add}
    \bigl(\mathsf{ct},
          \operatorname{Rot}(\mathsf{ct};2^\ell)\bigr),
    ~
    \ell=0,\ldots,\log_2P-1,
$
yielding
\[
    \mathsf{ct}[iP]
    \approx
    \mathbf \Phi_1(\bbf{x})^{\mathsf T}\mathbf C_i\mathbf \Phi_2(\bbf{y}),
    \qquad 0\le i<p.
\]
Unlike the output-wise reductions above, this step requires only $\log_2P$ rotations in total. Together with BSGS-optimized PCMV and packing restoration, the circuit uses $O(\sqrt p+\sqrt q+\log S)$ key switches, where $S$ is the used slot count. This becomes $O(\sqrt n)$ under the stated assumptions. Details are provided in~\Cref{subsec:basic-const}.

These observations motivate us to exploit the bilinear structure of polynomially approximated controller dynamics to design efficient homomorphic circuits. \Cref{sec:PtxtNonlinear} develops recursive lifted-state evaluation, establishes error bounds and a re-lifting condition, and constructs the basic HE circuits. \Cref{sec:addopt} reduces their evaluation cost through alternating state layouts and circuit fusion.
\section{Nonlinear Controller Evaluation via State Lifting}\label{sec:PtxtNonlinear}

We develop a recursive approximation of a given nonlinear dynamic controller using Carleman bilinearization (\Cref{subsec:carleman-bilin}). We first construct a bilinear lifted-state update and analyze its approximation error. We then introduce periodic re-lifting and derive a sufficient condition for controlling the accumulated error. Finally, we construct CKKS circuits for the recursive update and re-lifting.

\subsection{Controller Approximation via Carleman Bilinearization}\label{subsec:PtxtCarleman}

We connect the controller in~\Cref{eq:general-nonlinear-controller} to the discrete-time plant
\begin{equation}\label{eq:plant}
    \bfx_{p,k+1}
    =\bff_p(\bfx_{p,k},\bfu_k),
    \quad \bfx_{p,0}=\bfx_p^\ini,
    \quad \bfy_k=\bfh_p(\bfx_{p,k}),
\end{equation}
where $\bfx_{p,k}$ is the plant state, and $\bff_p$ and $\bfh_p$ are the state-update and output functions, respectively. We assume that the original controller \eqref{eq:general-nonlinear-controller}, \textit{nominal controller}, is designed to stabilize this plant.

For error analysis, we express the \textit{perturbed controller} as
\begin{equation}\label{eq:ctrlPer}
    \bfx_{k+1}
    =\bff(\bfx_k,\bfy_k)+e_k^x,
    \quad \bfx_0=\bfx^\ini+e^\ini,
    \quad
    \bfu_k=\bfh(\bfx_k)+e_k^u,
\end{equation}
where $e_k^x$, $e_k^u$, and $e^\ini$ denote the state-update, output, and initial-state perturbations, respectively.
Barred and unbarred variables denote nominal and perturbed trajectories, respectively.

\begin{assumption}[Boundedness of the nominal trajectory]
\label{assumption:boundness}
There exists a constant $M>0$ such that
\[
    \left\|
    \begin{pmatrix}
        \bar{\bfx}_{p,k}^{\mathsf T}&
        \bar{\bfx}_k^{\mathsf T}&
        \bar{\bfu}_k^{\mathsf T}&
        \bar{\bfy}_k^{\mathsf T}
    \end{pmatrix}^{\mathsf T}
    \right\|_\infty
    \le M,
    \qquad \forall k\ge0.
\]
\end{assumption}

\begin{assumption}[Robustness to perturbations]
\label{assumption:perturbstability}
There exist $\delta_0>0$ and a class-$\mathcal K$ function $\gamma:\mathbb R_{\ge0}\to\mathbb R_{\ge0}$ such that, for every perturbation sequence satisfying
\[
    \max\left\{
        \|e^\ini\|_\infty,\,
        \sup_{\tau\ge0}
        \left\|
        \begin{pmatrix}
            e_\tau^x\\
            e_\tau^u
        \end{pmatrix}
        \right\|_\infty
    \right\}
    \le\delta_0,
\]
the closed-loop trajectories satisfy, for all $k\ge0$,
\[
    \left\|
    \begin{pmatrix}
        \bar{\bfx}_{p,k}-\bfx_{p,k}\\
        \bar{\bfx}_k-\bfx_k\\
        \bar{\bfu}_k-\bfu_k\\
        \bar{\bfy}_k-\bfy_k
    \end{pmatrix}
    \right\|_\infty
    \le
    \gamma\left(
        \max\left\{
            \|e^\ini\|_\infty,\,
            \max_{0\le\tau\le k}
            \left\|
            \begin{pmatrix}
                e_\tau^x\\
                e_\tau^u
            \end{pmatrix}
            \right\|_\infty
        \right\}
    \right).
\]

\end{assumption}

Similar assumptions
are used in~\cite{KimTAC23,hong2025arx}. For perturbations bounded by $\delta\le\delta_0$, $\|\bfx_k\|_\infty,\|\bfy_k\|_\infty\le M+\gamma(\delta)$. The domain
\begin{equation} \label{eq:domain}
    \mathcal D
    :=\{(\mathbf x,\mathbf y):
    \|\mathbf x\|_\infty\le X_{\mathsf{max}},
    \ \|\mathbf y\|_\infty\le Y_{\mathsf{max}}\}    
\end{equation}
contains these pairs, and $\bff,\bfh$
are assumed analytic near $\mathcal D$.

We use the lifting maps defined in~\eqref{eq:carleman-lifting-bases}. Assume both bases include the constant monomial, and the state basis includes $x_1,\ldots,x_m$.

\subsubsection{Construction of Lifted Coefficient Matrices}
\label{subsubsec:bilin-representation}

Recall the bilinear form of a polynomial controller state update:
\[
    f_j(\mathbf x,\mathbf y)
    =
    \bbf{\Phi}_1(\mathbf x)^{\mathsf T}
    \mathbf C_j\bbf{\Phi}_2(\mathbf y),
    \qquad j=1,\ldots,m.
\]
We extend this representation to the updates of all lifted
coordinates using the Taylor approximation
$\widetilde{\mathbf f}$ in~\Cref{eq:multi_taylor}.

Write the state basis as $\bbf{\Phi}_1(\mathbf x)=(\phi_0(\mathbf x),\ldots,\phi_{p-1}(\mathbf x))^{\mathsf T}$, where $\phi_i(\mathbf x)=\mathbf x^{\alpha^{(i)}}$ for some $\alpha^{(i)} \in \Lambda_{\mathbf{x}}$.
Replacing $\mathbf f$ with $\widetilde{\mathbf f}$ gives
\begin{equation}\label{eq:expanded-lifted-update}
    \phi_i\!\left(\widetilde{\mathbf f}(\mathbf x,\mathbf y)\right)
    =
    \prod_{j=1}^{m}
    \widetilde f_j(\mathbf x,\mathbf y)^{\alpha_j^{(i)}}
    =
    \sum_{\alpha,\beta}
    c_{i,\alpha,\beta}\mathbf x^\alpha\mathbf y^\beta.
\end{equation}
The coefficients are computed offline by expanding the product.
We collect the terms represented by the selected bases into $\mathbf C_i\in\mathbb R^{p\times q}$:
\[
    \mathbf C_i[\alpha,\beta]
    :=c_{i,\alpha,\beta},
    \qquad
    \alpha\in\Lambda_{\mathbf{x}},\quad\beta\in\Lambda_{\mathbf{y}},
\]
where the rows and columns follow the fixed basis orderings and absent coefficients are zero. Separating the remaining terms yields
\[
    \phi_i\!\left(\widetilde{\mathbf f}(\mathbf x,\mathbf y)\right)
    =
    \bbf{\Phi}_1(\mathbf x)^{\mathsf T}
    \mathbf C_i\bbf{\Phi}_2(\mathbf y)
    +\rho_i(\mathbf x,\mathbf y),
\]
where $\rho_i$ collects the polynomial terms whose indices lie outside $\Lambda_{\mathbf{x}}\times\Lambda_{\mathbf{y}}$.
Consequently, $\mathbf{r}(\mathbf{x}_k,\mathbf{y}_k)$
in~\Cref{eq:carleman-lifted-dynamics} decomposes as
\begin{align} \label{eq:error-definition}
    r_i(\mathbf x_k,\mathbf y_k)
    &=\eta_i(\mathbf x_k,\mathbf y_k)+\rho_i(\mathbf x_k,\mathbf y_k),\\
    \eta_i(\mathbf x_k,\mathbf y_k)
    &:=\phi_i\!\left(\mathbf f(\mathbf x_k,\mathbf y_k)\right)
       -\phi_i\!\left(\widetilde{\mathbf f}(\mathbf x_k,\mathbf y_k)\right). \nonumber
\end{align}
Here, $\eta_i$ arises from replacing $\mathbf f$ with its Taylor polynomial, while $\rho_i$ contains the terms excluded by the selected lifting bases.

\subsubsection{Recursive evaluation}
\label{subsubsec:ptxt-recursive-eval}

The coefficient matrices update every coordinate 
of the lifted state $\mathbf z_k:=\bbf{\Phi}_1(\mathbf x_k)$. Omitting the residual $\mathbf r$ in~\eqref{eq:carleman-lifted-dynamics}, we obtain a recursive approximation with $\widehat{\mathbf z}_0=\bbf{\Phi}_1(\mathbf x_0)$:
\[
    \widehat{\mathbf z}_{k+1}[i]
    =
    \widehat{\mathbf z}_k^{\mathsf T}\mathbf C_i\mathbf v_k,
    \qquad
    \mathbf v_k:=\bbf{\Phi}_2(\mathbf y_k),
    \qquad i=0,\ldots,p-1.
\]
At each iteration,
we compute $\widehat{\mathbf z}_{k+1}$ from the lifted state and newly supplied lifted controller input.
The vector is retained for the next iteration, avoiding reconstruction of the lifted state monomials.

\paragraph{Controller output.}
Let $\widetilde{\mathbf h}=(\widetilde h_1,\ldots,\widetilde h_\ell)^{\mathsf T}$ be a polynomial approximation of $\mathbf h$ expressed in the selected state basis:
\[
    \widetilde h_i(\mathbf x)
    =
    \sum_{\alpha\in\Lambda_{\mathbf{x}}}
    d_{i,\alpha}\mathbf x^\alpha,
    \qquad i=1,\ldots,\ell.
\]
Collecting these coefficients into $\mathbf H\in\mathbb R^{\ell\times p}$, with $\mathbf H[i,\alpha]=d_{i,\alpha}$ and columns ordered as in $\Lambda_{\mathbf{x}}$, gives $\widetilde{\mathbf h}(\mathbf x)=\mathbf H\bbf{\Phi}_1(\mathbf x)$. We compute
\[
    \widehat{\mathbf u}_k=\mathbf H\widehat{\mathbf z}_k.
\]
The output error depends on the approximation of $\mathbf h$ and the discrepancy between $\widehat{\mathbf z}_k$ and $\bbf{\Phi}_1(\widehat{\mathbf x}_k)$, where $\widehat{\mathbf x}_k$
collects the controller-state entries of $\widehat{\mathbf z}_k$.
We analyze it in~\Cref{subsec:Re-lifting}. Algorithm~\ref{alg:itercontroleq_ptxt} in~\Cref{app:coefficient-construction} summarizes the recursive evaluation in plaintext.

%%%%%%%%%%%%%%%% Brief Error Analysis %%%%%%%%%%%%%%%%
\subsubsection{Error analysis}
\label{subsubsec:PtxtError}
We bound the lifted-update residual $\mathbf r=\boldsymbol\eta+\boldsymbol\rho$ defined in~\Cref{eq:error-definition}.
\begin{proposition}\label{prop:basis_error}
For every $(\mathbf x,\mathbf y)\in\mathcal D$, the basis approximation error satisfies
\[
    \|\bbf{r}(\mathbf x,\mathbf y)\|_\infty
    \le
    \max_{0\le i<p} B_i
    +
    \max_{\substack{\alpha\in\Lambda_{\mathbf x}\\|\alpha|\ge1}}
    |\alpha|U_{\mathbf f}^{|\alpha|-1}\epsilon_{\mathbf f},
\]
where
\[
    B_i :=
    \sum_{(\alpha,\beta)\notin\Lambda_{\mathbf x}\times\Lambda_{\mathbf y}}
    |c_{i,\alpha,\beta}|
    X_{\mathsf{max}}^{|\alpha|}
    Y_{\mathsf{max}}^{|\beta|},
\]
and $\epsilon_{\mathbf f}\ge0$ and $U_{\mathbf f}>0$ satisfy, throughout $\mathcal D$,
\[
\begin{aligned}
    \|\mathbf f(\mathbf x,\mathbf y)-\widetilde{\mathbf f}(\mathbf x,\mathbf y)\|_\infty
    &\le\epsilon_{\mathbf f},\\
    \max\{\|\mathbf f(\mathbf x,\mathbf y)\|_\infty,\,
           \|\widetilde{\mathbf f}(\mathbf x,\mathbf y)\|_\infty\}
    &\le U_{\mathbf f}.
\end{aligned}
\]
\end{proposition}
As a multivariate Taylor approximation error, $\epsilon_{\mathbf f}$ can be bounded for any analytic function.
See \Cref{appendix:lifted-error-analysis} for the proof.

\begin{remark}[Additional errors from homomorphic evaluation]
The above bound covers polynomial approximation and basis truncation. Homomorphic evaluation introduces additional numerical errors in recursive updates and re-lifting. These errors are treated separately in~\Cref{sec:app-relift}, which extends the plaintext analysis of~\Cref{subsec:Re-lifting}.
\end{remark}

\subsection{Error Control through Re-lifting}
\label{subsec:Re-lifting}
\Cref{prop:basis_error} bounds the approximation residual introduced by each lifted update. Under recursive evaluation, however, these residuals can accumulate, causing the retained lifted state to deviate from the monomials of its underlying controller state. We address this discrepancy through periodic \textit{re-lifting}, which reconstructs the lifted state from its current original-state coordinates. Related resetting techniques have been studied for Carleman approximations~\cite{fang2016carleman}. Here, we derive a sufficient condition on the re-lifting period to keep the resulting perturbations within the prescribed tolerance.

\paragraph{Re-lifting the controller state.}
Define $\mathbf A(\mathbf y)\in\mathbb R^{p\times p}$ by
\[
    \mathbf A(\mathbf y)
    =
    \begin{pmatrix}
        (\mathbf C_0\bbf{\Phi}_2(\mathbf y))^{\mathsf T}\\
        \vdots\\
        (\mathbf C_{p-1}\bbf{\Phi}_2(\mathbf y))^{\mathsf T}
    \end{pmatrix},
\]
and let $\mathbf P\in\mathbb R^{m\times p}$ select the original controller-state coordinates, so that $\mathbf P\bbf{\Phi}_1(\mathbf x)=\mathbf x$. The approximate controller is evaluated as
\[
\begin{aligned}
    \widehat{\mathbf z}_{k+1}^{-}
    =\mathbf A(\widehat{\mathbf y}_k)\widehat{\mathbf z}_k,
    \qquad
    \widehat{\mathbf x}_k
    =\mathbf P\widehat{\mathbf z}_k,
    \qquad
    \widehat{\mathbf u}_k=\mathbf H\widehat{\mathbf z}_k,
\end{aligned}
\]
where $\widehat{\mathbf y}_k$ is the resulting plant output
and the superscript ${}^{-}$ denotes the lifted state before re-lifting. Define the lifted-state discrepancy
\begin{equation}\label{eq:re-lift-4}
    \mathbf e_k^{\mathsf{lift}}
    :=\widehat{\mathbf z}_k-\bbf{\Phi}_1(\widehat{\mathbf x}_k).
\end{equation}
Every $T_{\mathsf{rlft}}$ iterations, we replace the retained lifted state by
\[
    \widehat{\mathbf z}_k
    =\bbf{\Phi}_1\!\left(\mathbf P\widehat{\mathbf z}_k^{-}\right),
    \qquad k=jT_{\mathsf{rlft}},\quad j=1,2,\ldots,
\]
which preserves $\widehat{\mathbf x}_k$ and resets $\mathbf e_k^{\mathsf{lift}}$ to zero. At other times, $\widehat{\mathbf z}_k=\widehat{\mathbf z}_k^{-}$.

\paragraph{Selecting the re-lifting period.}
The lifted-state discrepancy determines how approximation errors affect the controller state update and output. As derived in~\Cref{app:relifting-analysis}, the perturbations satisfy
\begin{equation}\label{eq:errorinfnorm}
    \left\|
    \begin{pmatrix}
        \mathbf{e}_k^\mathbf{x}\\
        \mathbf{e}_k^\mathbf{u}
    \end{pmatrix}
    \right\|_\infty
    \le\epsilon_0+C_1\|\mathbf e_k^{\mathsf{lift}}\|_\infty,
\end{equation}
and the discrepancy evolves according to
$
    \|\mathbf e_{k+1}^{\mathsf{lift},-}\|_\infty
    \le K_1\|\mathbf e_k^{\mathsf{lift}}\|_\infty+K_2.
$
These bounds hold within the approximation domain. The nonnegative constants $\epsilon_0,C_1,K_1,K_2$, defined in~\Cref{app:relifting-analysis}, quantify the approximation residuals and their propagation. Since initialization and re-lifting both give zero discrepancy, the recurrence yields the following sufficient condition.

\begin{proposition}[Sufficient condition of re-lifting ]
\label{prop:relifting-period}
Let $\epsilon_{\mathsf{accum}}>0$ be the desired bound on the closed-loop deviation. Choose $0<\delta\le\delta_0$ such that $\gamma(\delta)<\epsilon_{\mathsf{accum}}$, and suppose that $\|e^\ini\|_\infty\le\delta$. Take $\mathcal{D}$ as \Cref{eq:domain},
with $X_{\mathsf{max}},Y_{\mathsf{max}}>M+\gamma(\delta)$, and initialize $\widehat{\mathbf z}_0=\bbf{\Phi}_1(\widehat{\mathbf x}_0)$, where $\widehat{\mathbf x}_0=\mathbf x^\ini+e^\ini$. If
$\epsilon_0+C_1K_2\sum\limits_{s=0}^{T_{\mathsf{rlft}}-2}K_1^s\le\delta,$
then periodic re-lifting keeps the controller perturbations bounded by $\delta$ and the deviation from the nominal closed-loop trajectory bounded by $\gamma(\delta)<\epsilon_{\mathsf{accum}}$ for all time. An empty sum is interpreted as zero.
\end{proposition}

The proof and explicit period bounds for the plaintext approximation are provided in~\Cref{app:relifting-analysis}. Numerical errors from homomorphic evaluation and inexact reconstruction are incorporated separately in~\Cref{sec:app-relift}; this HE-aware bound is used for the parameter selection in our experiments.

\subsection{Homomorphic Evaluation Circuit}\label{subsec:basic-const}
This section develops a CKKS circuit combining BSGS-optimized PCMV with state rearrangement to preserve the packing across iterations.

Recall that $\mathbf z_k=\bbf{\Phi}_1(\mathbf x_k)\in\mathbb R^p$ and $\mathbf v_k=\bbf{\Phi}_2(\mathbf y_k)\in\mathbb R^q$ denote the lifted controller state and the lifted controller input, respectively. The recursive approximation updates $\widehat{\mathbf z}_k$ according to
\begin{equation}\label{eq:he-update}
 \widehat{\mathbf z}_{k+1}[i]
 =\widehat{\mathbf z}_k^{\mathsf T}\mathbf C_i\mathbf v_k,
 \qquad 0\le i<p,
\end{equation}
where $\mathbf C_i\in\mathbb R^{p\times q}$ is a coefficient matrix. Define $\mathbf A(\mathbf v)\in\mathbb R^{p\times p}$ by
\begin{equation*}
 \mathbf A(\mathbf v)[i,j]
 =\sum_{r=0}^{q-1}\mathbf C_i[j,r]\mathbf v[r].
\end{equation*}
Then, \Cref{eq:he-update} can be written as $\widehat{\mathbf z}_{k+1}=\mathbf A(\mathbf v_k)\widehat{\mathbf z}_k$. Moreover,
\[
 \operatorname{vec}_{\mathrm{row}}
 \bigl(\mathbf A(\mathbf v_k)\bigr)
 =\mathbf C\mathbf v_k,
\]
where $\mathbf C=[\mathbf C_0;\ldots;\mathbf C_{p-1}]\in\mathbb R^{p^2\times q}$ stacks the coefficient matrices and $\operatorname{vec}_{\mathrm{row}}$ stacks rows into a column vector.
Each update computes $\mathbf C\llbracket\mathbf v_k\rrbracket$ by PCMV, then multiplies by $\llbracket\widehat{\mathbf z}_k\rrbracket$.
At each step, the plant supplies a fresh 
$\llbracket\mathbf v_k\rrbracket$, while the controller retains
$\llbracket\widehat{\mathbf z}_k\rrbracket$ (\Cref{fig:pipeline}).

\paragraph{State packing.}
Let $S\le N/2$ be the number of ciphertext slots used for evaluation, where $S$ is a power of two, and define
$L=\lceil\log_2p\rceil$, $P=2^L$, $H=\log_2(S/P).$
We assume $S\ge P^2$ and divide the slots into $S/P$ blocks of length $P$. $\mathsf{ct}_{\mathbf z}[s]$ denotes the value encoded in slot $s$ of the state ciphertext.

Define the row-block layout $\mathcal R$ and transposed layout $\mathcal T$ through the slot value $\mathsf{ct}_{\mathbf z}[jP+t]$, for $0\le j<S/P$ and $0\le t<P$:
\[
\begin{aligned}
\mathcal R:\;&
\begin{cases}
    \mathbf z[t], & t<p,\\
    0, & p\le t<P,
\end{cases}
&\qquad
\mathcal T:\;&
\begin{cases}
    \mathbf z[j], & j<p,\\
    0, & j\ge p.
\end{cases}
\end{aligned}
\]

These layouts support complementary evaluation strategies: $\mathcal R$ aligns the state with the rows of $\mathbf A(\mathbf v_k)$, whereas $\mathcal T$ aligns its entries with the columns. The PCMV output is packed accordingly.

\paragraph{Complexity metric}
We compare the evaluation circuits by their per-update HE operation counts and level consumption,
focusing on key-switching operations ($\mathsf{KS}$) associated with rotations ($\operatorname{Rot}$) and ciphertext--ciphertext multiplications ($\operatorname{Mult}$).
Level consumption is also important since
lower level consumption allows more controller updates between bootstrapping operations.

\subsubsection{Row-block evaluation}\label{sec:he-row}
We first construct an evaluation circuit that preserves layout $\mathcal R$ across iterations.
We generate $\llbracket\mathbf A(\mathbf v_k)\rrbracket$ row by row, multiply them with the corresponding state entries, and sum within each block. Rearranging the result restores layout $\mathcal R$ for the next update.
Using the periodic input packing
$\mathsf{ct}_{\mathbf v}[s]=\mathbf v_k[s\bmod q]$, we evaluate the PCMV $\mathbf C\llbracket\mathbf v_k\rrbracket$ as
\begin{equation}\label{eq:he-coeff}
 \mathsf{ct}_{\mathbf A}^{\mathrm{row}}
 =\sum_{a=0}^{q-1}
 \mathbf W_a^{\mathrm{row}}\odot
 \operatorname{Rot}(\mathsf{ct}_{\mathbf v};a).
\end{equation}
The plaintext coefficient vectors $\mathbf W_a^{\mathrm{row}}$ are chosen so that
\[
 \mathsf{ct}_{\mathbf A}^{\mathrm{row}}[iP+j]
 =\mathbf A(\mathbf v_k)[i,j],
 \qquad 0\le i,j<p,
\]
with zeros in remaining slots.
This directly produces the arrangement.
To avoid input wraparound at the slot boundary, we require
\begin{equation}\label{eq:he-capacity}
 S\ge\max\{P^2,\,(p-1)P+p+q-1\}.
\end{equation}

\paragraph{Homomorphic PCMV}
We evaluate \Cref{eq:he-coeff} using PCMV algorithm and BSGS optimization (\Cref{sec:preliminary}). For a linear transformation with $r$ diagonal offsets of the form $0,\delta,\ldots,(r-1)\delta$, define
\begin{equation*}
 \beta(r)
 =\min_{\substack{b\in\mathbb Z\\1\le b\le r}}
 \left(b+\left\lceil\frac rb\right\rceil-2\right)
 =2\sqrt r+O(1).
\end{equation*}
Here, $b$ is the baby-step size, and $\beta(r)$ counts the rotations under the optimal integer BSGS split.
The PCMV requires $\beta(q)$ $\operatorname{Rot}$s, $q$ $\operatorname{PMult}$s, and one (lazy) rescaling. The fresh input ciphertext is supplied one level above the state, so this rescaling consumes no state level.

\paragraph{Inner-product}
A multiplication between $\mathsf{ct}_{\mathbf A}^{\mathrm{row}}$ and $\mathsf{ct}_{\mathbf z}$ computes all products $\mathbf A(\mathbf v_k)[i,j]\widehat{\mathbf z}_k[j]$. After rescaling, we accumulate
\[
 \mathsf{ct}\leftarrow
 \operatorname{Add}(\mathsf{ct}, \operatorname{Rot}(\mathsf{ct};2^\ell)),
 \qquad \ell=0,\ldots,L-1.
\]
The first slot $iP$ of each block then contains $\widehat{\mathbf z}_{k+1}[i]$, while other slots may contain contributions from adjacent blocks.

\paragraph{Rearrange layout}
To restore layout $\mathcal R$, we first gather the updated state components into the first block:
\begin{equation}\label{eq:he-gather}
 \mathsf{ct}_{\mathrm{gather}}
 =\sum_{i=0}^{p-1}
 \operatorname{PMult}(\mathbf e_i,
 \operatorname{Rot}(\mathsf{ct};i(P-1))),
\end{equation}
where $\mathbf e_i$ is a plaintext that selects slot $i$.
This can be evaluated using BSGS with
$\beta(p)$ rotations. We set $\mathsf{ct}\leftarrow\mathsf{ct}_{\mathrm{gather}}$ and replicate the first block by
\[
 \mathsf{ct}\leftarrow
 \operatorname{Add}(\mathsf{ct},\operatorname{Rot}(\mathsf{ct};-2^\ell P)),
 \qquad \ell=0,\ldots,H-1.
\]

\begin{remark}[Cost of preserving the state layout]
Each update consumes two levels and requires one $\operatorname{Mult}$, $q+p$ $\operatorname{PMult}$s, and
\[
 \mathsf{KS}_{\mathrm{row}}
 =\beta(q)+\beta(p)+L+H+1
\]
key-switching operations.
\end{remark}

\begin{remark}[Comparison with tensor-product evaluation]
Under the same input packing, a tensor-product evaluation requires
\[
 \mathsf{KS}_{\mathrm{tensor}}
 =\beta(q)+p\bigl(L+\lceil\log_2q\rceil\bigr)+p+H
\]
key-switching operations and consumes three state levels per update.
For $p=\Theta(q)$ and $S$ polynomial in $n=\max\{p,q\}$,
\[
 \mathsf{KS}_{\mathrm{tensor}}=\Theta(n \log n),
 \qquad
 \mathsf{KS}_{\mathrm{row}}=O(\sqrt n).
\]
Thus, our circuit reduces both key-switching cost and level consumption.
The direct construction and analysis are in \Cref{app:direct-evaluation}.
\end{remark}

\subsubsection{Homomorphic re-lifting}\label{subsec:HE-relift}
Re-lifting reconstructs the selected state monomials
homomorphically from the retained original-state coordinates.
We use a balanced multiplication tree with shared BSGS
rotations to construct the required monomials in their
ciphertext slots.
For a baby-step size $n_1$, the circuit requires
\[
    \mathsf{KS}_{\mathrm{relift}}
    =(n_1-1)+\sum_{s=1}^{n_f}g_s(n_1;S)+(n_f-1)
\]
key-switching operations.
For $d=\max_i|\alpha^{(i)}|$, the circuit consumes
$D_{\mathrm{relift}}=1+\lceil\log_2 d\rceil$ state levels.
{Here, $n_f=2^{\lceil\log_2 d\rceil}$, and $g_s(n_1;S)$ is the number of required nonzero giant-step rotations.}
The detailed construction and key-switching analysis are
in \Cref{app:relift-circuit}.

\begin{remark}[Fusion with the controller update]
Re-lifting can be fused with a preceding $\mathcal T\to\mathcal R$ update (\Cref{sec:he-alt}) by incorporating factor-placement maps into the plaintext coefficients.
Then the update saves one state level but requires additional PCMV outputs and ciphertext multiplications.
\end{remark}
\section{Optimization of HE Evaluation Cost}\label{sec:addopt}
We further reduce the homomorphic evaluation cost through packing and circuit optimizations. We first introduce alternating state layouts to reduce rearrangement overhead and level consumption. We then combine controller-output evaluation with the state update and fuse a fixed linear transformation into scheduled bootstrapping, eliminating its separate evaluation at those steps.

\subsection{Alternating-Layout Evaluation}\label{sec:he-alt}
The row-block construction restores layout $\mathcal R$ after every update
through gathering and replication.
We reduce this overhead by alternating between layouts $\mathcal R$ and $\mathcal T$
, so each update produces the layout required by the next.
The first transition replaces gathering with replication within each block, while the second produces layout $\mathcal R$ directly through summation across blocks.
\[
\resizebox{\columnwidth}{!}{$\displaystyle
\begin{aligned}
\cdots \xrightarrow{\;\llbracket\mathbf v_{k-1}\rrbracket\;}
&\underbrace{
\bigl(\llbracket\widehat{\mathbf z}_k\rrbracket,\mathcal R\bigr)
\xrightarrow{\;\llbracket\mathbf v_k\rrbracket\;}
\bigl(\llbracket\widehat{\mathbf z}_{k+1}\rrbracket,\mathcal T\bigr)
\xrightarrow{\;\llbracket\mathbf v_{k+1}\rrbracket\;}
\bigl(\llbracket\widehat{\mathbf z}_{k+2}\rrbracket,\mathcal R\bigr)
}_{\text{two successive controller updates}}
\xrightarrow{\;\llbracket\mathbf v_{k+2}\rrbracket\;} \cdots
\end{aligned}
$}
\]
Each arrow represents one controller update using
a fresh input.

\paragraph{From $\mathcal R$ to $\mathcal T$.}
We perform row-block evaluation
in \Cref{sec:he-row},
but replace
gathering with masking and within-block replication:
\[
 \ct\leftarrow\operatorname{Add}(\ct,\operatorname{Rot}(\ct;-2^\ell)),
 \qquad \ell=0,\ldots,L-1.
\]
The resulting ciphertext is in layout $\mathcal T$.

\paragraph{From $\mathcal T$ to $\mathcal R$.}
We arrange the PCMV output in column-major order:
\[
 \ct_{\mathbf A}[jP+i]=\mathbf A(\mathbf v_k)[i,j],
 \qquad 0\le i,j<p,
\]
with zeros in all remaining slots.
After ciphertext multiplication and rescaling, we sum across blocks:
$
 \ct\leftarrow \operatorname{Add}(\ct,\operatorname{Rot}(\ct;2^\ell P))
 $, $\ell=0,\ldots,H-1.$
These rotations preserve the position within each block. Consequently, slot $i$ of every block contains
\[
 \sum_{j=0}^{p-1}\mathbf A(\mathbf v_k)[i,j]\widehat{\mathbf z}_k[j]
 =\widehat{\mathbf z}_{k+1}[i],
 \qquad 0\le i<p,
\]
yielding layout $\mathcal R$ without masking or gathering.
Further construction details are provided in
\Cref{app:alternating-layout}.

The plaintext coefficient vectors for both transitions are precomputed from $\{\mathbf C_i\}$ and selected only by the public iteration index.

\begin{remark}[Cost of alternating layouts]
The $\mathcal R\to\mathcal T$ transition requires $\beta(q)+2L+1$ $\mathsf{KS}$s and consumes two state levels, whereas the $\mathcal T\to\mathcal R$ transition requires $\beta(q)+H+1$ $\mathsf{KS}$s and consumes one state level.
Averaging over two updates gives
\[
 \mathsf{KS}_{\mathrm{alt}}
 =\beta(q)+1+L+\frac H2,
 \qquad
 D_{\mathrm{alt}}=\frac32.
\]
Each update uses one $\operatorname{Mult}$ and, on average, $q+\frac12$ $\operatorname{PMult}$s. Compared with row-block evaluation, alternating layouts save $\beta(p)+H/2$ $\mathsf{KS}$s and half a state level per update on average. These savings reduce both the computation between bootstrappings and the rate at which the retained state exhausts its level budget.
\end{remark}

\begin{remark}[Diagonal-wise evaluation]
With a limited level budget,
diagonal-wise evaluation provides an alternative that consumes one
state level.
It evaluates $\llbracket\mathbf A(\mathbf v_k)\widehat{\mathbf z}_k\rrbracket$ through cyclic diagonals, avoiding the masking step. This reduction in depth comes at the cost of $p$ $\operatorname{Mult}$s and up to $pq$ $\operatorname{PMult}$s per update, compared with one and $q+\frac{1}{2}$, respectively, for alternating layouts on average. The construction requires $S\ge 2p+q$ slots. Details are in~\Cref{sec:he-diag}.
\end{remark}

Table~\ref{tab:he-cost-revised} summarizes the circuit costs. 
By assigning each output coordinate to a separate slot block, PCMV and one $\mathsf{Mult}$ evaluate all coordinates in parallel.
The bilinear circuits first apply the coefficient matrices to the encrypted input basis via PCMV, then compute inner products with the lifted state and rearrange the results for the next update.
The depth figures describe level consumption on the retained state ciphertext. Bootstrapping is scheduled according to the remaining level budget.

\begin{table}[t]
\centering
\caption{Per-update evaluation costs, excluding bootstrapping and the control-output map. Alternating-layout costs are averaged over two updates. The asymptotic key-switching costs assume $p=\Theta(q)$ and a slot count polynomial in $n=\max\{p,q\}$.}
\label{tab:he-cost-revised}
\resizebox{\columnwidth}{!}{%
\begin{tabular}{lccc}
\toprule
 & Tensor-based & Row-block & Alternating layouts\\
\midrule
State depth
 & $3$ & $2$ & $3/2$\\
$\operatorname{Mult}$
 & $1$ & $1$ & $1$\\
$\operatorname{PMult}$
 & $q+2p$ & $q+p$ & $q+1/2$\\
 \addlinespace[5pt]
$\mathsf{KS}$
 & $\begin{gathered}
     \beta(q)+p(L+\lceil\log_2q\rceil)\\
     {}+p+H
   \end{gathered}$
 & $\begin{gathered}
     \beta(q)+\beta(p)\\
     {}+L+H+1
   \end{gathered}$
 & $\begin{gathered}
     \beta(q)+1\\
     {}+L+H/2
   \end{gathered}$\\
   \addlinespace[5pt]
Asymptotic $\mathsf{KS}$
 & $\Theta(n\log n)$ & $O(\sqrt n)$ & $O(\sqrt n)$\\
Slot condition
 & \eqref{eq:direct-capacity}
 & \eqref{eq:he-capacity}
 & \eqref{eq:he-capacity}\\
\bottomrule
\end{tabular}%
}
\end{table}

\subsection{Circuit Fusion}\label{subsec:HE-complexity}
\subsubsection{Controller-output fusion}\label{sbsubsec:output-fusion}
The controller output and state update use the same lifted controller state. Evaluating $\mathbf H\widehat{\mathbf z}_k$ separately requires a plaintext multiplication and an inner-product reduction, costing $O(\log p)$ rotations when the output coordinates are evaluated in parallel. We avoid this separate reduction by computing both results together:
\[
 \underbrace{
 \begin{pmatrix}
  \llbracket\mathbf A(\mathbf v_k)\rrbracket\\
  \mathbf H
 \end{pmatrix}
 \llbracket\widehat{\mathbf z}_k\rrbracket
 }_{\text{shared multiplication and summation}}
 =
 \begin{pmatrix}
  \llbracket\widehat{\mathbf z}_{k+1}\rrbracket\\
  \llbracket\widehat{\mathbf u}_k\rrbracket
 \end{pmatrix}.
\]
We place the rows of $\mathbf H$ in unused blocks so that the existing multiplication and summation compute both results. A separate plaintext mask extracts the control-output slots for transmission to the plant, while the state follows the original update path.

Fusion requires sufficient slots and levels on the output branch but consumes no additional state levels. The output uses the pre-update state $\llbracket\widehat{\mathbf z}_k\rrbracket$, although its availability may be delayed until the new lifted input arrives.

\subsubsection{Linear transformation fusion with bootstrapping}\label{subsec:bootstrap-fusion}
We reduce the computation at scheduled bootstrap points by incorporating a fixed transformation into bootstrapping. 
We rewrite the update as
\[
 \widehat{\mathbf z}_{k+1}
 =\sum_{r=0}^{q-1}\mathbf v_k[r]\mathbf K_r\widehat{\mathbf z}_k,
 \qquad
 \mathbf K_r[i,j]=\mathbf C_i[j,r].
\]
With $\mathbf B=\operatorname{blockdiag}(\mathbf K_0,\ldots,\mathbf K_{q-1})$, repeated state packing allows
\[
 \llbracket\mathbf Y_k\rrbracket
 =\mathbf B(\llbracket\mathbf1\otimes\widehat{\mathbf z}_k\rrbracket)
 =\left\llbracket\begin{pmatrix}
  \mathbf K_0\widehat{\mathbf z}_k\\
  \vdots\\
  \mathbf K_{q-1}\widehat{\mathbf z}_k
 \end{pmatrix}
 \right\rrbracket
\]
to be evaluated in parallel. The plant supplies $\llbracket\mathbf v_k\rrbracket$ with each component repeated throughout its block. A slotwise multiplication produces $\mathbf v_k[r]\mathbf K_r\widehat{\mathbf z}_k$, and block summation completes the update.

The fixed map $\mathbf B$ can be combined with a bootstrap of the state:
\[
 \underbrace{
 \text{BTS}
 \;\longrightarrow\;
 \text{evaluate }\mathbf B
 }_{\text{separate linear evaluation}}
 \quad\Longrightarrow\quad
 \underbrace{
 \text{BTS incorporating }\mathbf B
 }_{\text{directly generates }\llbracket\mathbf Y_k\rrbracket}.
\]
Following~\cite{aes}, we compose $\mathbf B$ with a blockwise factor of the SlotsToCoeffs (StC).
Input multiplication and block summation remain outside bootstrapping. At scheduled bootstrap points, fusion eliminates the separate PCMV for $\mathbf B$, saving its rotations, plaintext multiplications, and one state level. On updates without bootstrapping, $\mathbf B$ is evaluated separately.
% Implementation
\section{Simulation Results}
\label{sec:Implementation}
Our homomorphic simulations are built on HEaaN2~\cite{heaan2} library, which provides algorithmic and GPU-level optimizations for CKKS. All experiments were conducted using a single CPU thread on an Intel Xeon Gold 6542Y and one NVIDIA RTX~4090 GPU. All parameter sets achieve 128-bit security according to the lattice estimator~\cite{lattice_esti} using commit \texttt{8d38f52} and Pulles' fork,\footnote{\url{https://github.com/ludopulles/lattice-estimator}} which estimates the cost of RLWE-based attacks~\cite{HJO26}.
\Cref{tab:params} summarizes the parameter sets and their bootstrapping output precisions. We calibrate the assumed error budgets for re-lifting period selection using measured numerical errors from homomorphic updates and re-lifting.

We evaluate the encrypted controller on two benchmarks: Inverted Pendulum Problem (IPP) and Quadruple-Tank System (QTS)~\cite{QuadTank}. We repeat the 5,000-iteration IPP and 40,000-iteration QTS closed-loop simulations ten times, excluding the GPU warm-up phase from latency statistics. Server-side evaluation and plant-side encryption and decryption are timed separately. 

\begin{table}[t]
\centering
\caption{FHE parameter set for simulation. We use a secret key with Hamming weight 1024 and a temporary sparse secret~\cite{sse} with Hamming weight 32. Precision is computed from the maximum observed bootstrapping output error.}
\label{tab:params}
\begin{tabular}{c c c c c}
\toprule
& $\log N$ & $\log(PQ)$ &  $\#~\operatorname{Mult}$ levels & Precision (bits) \\ \midrule
$\mathsf{Param}_a$  & 15 & 830 & 3 & 14.9 \\
$\mathsf{Param}_b$  & 16 & 1211 & 3 & 19.2 \\
\bottomrule
\end{tabular}
\end{table}

\subsection{Simulation Scenarios}
Full description of the detailed settings is shown in \Cref{appendix:simulsetup}.
\subsubsection{Inverted Pendulum Problem}
For IPP, we use the nonlinear controller of Laila et al.~\cite{benchmarkinvpendulum} with a sampling period of 20 ms:
\begin{align*}
    &\widehat{\mathbf{x}}_{k+1} = \begin{pmatrix}
        0 \\
        -(\frac{1}{\Delta t} + \Delta t \cdot k_1)\widehat{x}_{1, k} - \Delta t \cdot c(\widehat{x}_{1, k})\widehat{x}_{2,k}
    \end{pmatrix} + \begin{pmatrix}
        1 \\
        \frac{1}{\Delta t}
    \end{pmatrix}y_{k+1}, \\&
    u_k = -\sin \widehat{x}_{1,k} - k_1\widehat{x}_{1, k} - c(\widehat{x}_{1, k})\widehat{x}_{2,k},
\end{align*}
where $c(x)=\Delta t\cdot\kappa(\cos x+k_1)+k_v$ with constants $k_1,k_v,\kappa$. Re-lifting is not used for IPP, and the observed approximation and numerical errors remain bounded over the simulated horizon.

\subsubsection{Quadruple-Tank System}
For QTS, we use the discretized nonlinear controller of Huang et al.~\cite{huang2017fourtank}, assuming common cross-sectional area and a fixed reference water level. We write the controller state and the controller input as
\[
\mathbf{x}_k =
\begin{pmatrix}
    \mathbf{z}_k^{\mathsf T} & \mathbf{d}_k^{\mathsf T} & \mathbf{s}_k^{\mathsf T}
\end{pmatrix}^{\mathsf T} \in \mathbb{R}^{12},~~\mathbf{y}_k \in \mathbb{R}^4,
\]
where $\mathbf{z}_k$ denotes the prediction rate of the water levels of four tanks, $\mathbf{d}_k$ and $\mathbf{s}_k$ denote the
internal state of disturbance, $\mathbf{y}_k$ denotes the measured water levels, and $\mathbf{u}_k \in \mathbb{R}^2$ denotes the flow rate of the pump.
Then, we can write the recursive controller equation as
\begin{equation*}
    \mathbf{x}_{k+1} = \begin{pmatrix}
        (\mathbf{I}_4 - \mathbf{L_x}) \cdot \mathbf{z}_k + \mathbf{d}_k + H(\mathbf{z}_k) + \mathbf{M} \cdot \kappa(\mathbf{z}_k, \mathbf{d}_k) \\
        \mathbf{d}_k + \mathbf{s}_k - \mathbf{L_d}\mathbf{z}_k \\
        \mathbf{s}_k - \mathbf{L_s}\mathbf{z}_k
    \end{pmatrix} + \begin{pmatrix}
        \mathbf{L_x} \\
        \mathbf{L_d} \\
        \mathbf{L_s}
    \end{pmatrix} \cdot \mathbf{y}_k,
\end{equation*}
with nonlinear functions $H : \mathbb{R}^4 \rightarrow \mathbb{R}^4$, $\kappa : \mathbb{R}^4 \times \mathbb{R}^4 \rightarrow \mathbb{R}^2$, and with constant matrices $\mathbf{M} \in \mathbb{R}^{4 \times 2}$, $\mathbf{L}_\mathbf{x}, \mathbf{L}_{\mathbf{d}}, \mathbf{L}_{\mathbf{s}} \in \mathbb{R}^{4 \times 4}$.

\subsection{Homomorphic Evaluation Results}
Both benchmarks use the optimized circuits of~\Cref{sec:addopt}, including fused controller-output evaluation and fusion of the block-diagonal transformation into scheduled bootstrapping. Bootstrapping restores the level budget when the retained state ciphertext has insufficient levels for the upcoming computation. Re-lifting instead reconstructs the state monomials to limit the accumulated lifted-state discrepancy. The timing rows in~\Cref{tab:controller-performance} distinguish round types within the same execution according to whether these additional operations are performed.

Figures showing the closed-loop responses and trajectory-error comparisons for both benchmarks are provided in~\Cref{app:closed-loop-responses}.

\paragraph{Inverted pendulum problem}
We evaluate IPP with a sampling period of $20$\,ms and initial angle $\theta_0=1.0$\,rad. We use a degree-five Taylor approximation and retain the full monomial basis up to degree five for each lifting map, giving state and input dimensions $p=21$ and $q=6$. We use $\mathsf{Param}_a$, with bootstrapping every second update. Detailed controller parameters, basis scaling, and packing settings are provided in~\Cref{appendix:simulsetup}. \Cref{tab:controller-performance} summarizes the latency and precision results. Bootstrapped updates have a mean per-run maximum latency of $7.26$\,ms, well below the $20$\,ms sampling period. 
\Cref{fig:ipp-convergence} shows that the plaintext lifted trajectory approaches the nominal trajectory as the state converges, while the encrypted trajectory exhibits a residual angle of approximately $10^{-6}$\,rad.

\paragraph{Quadruple-tank system.}
We evaluate QTS with a sampling period of $100$\,ms, starting from the closed-loop equilibrium and introducing a constant inflow disturbance to tank~1 at $k=100$. A degree-four Taylor approximation with level-two Smolyak basis selection reduces the state basis from $1820$ to $313$ observables. We additionally express the observer-state dynamics in real Schur coordinates~\cite[Sec.~7.4.1]{GolubVanLoan2013} to improve the consistency-error bounds. The coordinate transformation and its effect on re-lifting period selection are detailed in~\Cref{appendix:simulsetup}. We use $\mathsf{Param}_b$ and perform re-lifting every ten updates. \Cref{tab:controller-performance} reports the latency and precision results.

In addition to the latency comparison in~\Cref{tab:controller-performance}, the proposed circuits reduce the average key-switching count by $14.4\times$ for IPP and $118.5\times$ for QTS. The operation counts and round-wise breakdown are provided in~\Cref{app:ks-comparison}.

\paragraph{Re-lifting period selection.}
Using an update-error budget calibrated from the largest measured normalized-slot error of $3.10\times10^{-6}$, the HE-aware bound permits $T^\star=13$. We use $T_{\mathsf{rlft}}=10$. The numerical constants and reconstruction-error budget are provided in~\Cref{appendix:simulsetup}; the resulting guarantee is conditional on the stated error bounds.

\begin{table}[t]
\centering
\setlength{\tabcolsep}{3pt}
\caption{Latency and precision of homomorphic controller evaluation. Timing rows distinguish round types within each execution. Latency is reported as the mean of per-run maximum server-side times in milliseconds. Control-input precision is computed as $-\log_2\!\left(\max_k\|u_{\mathrm{HE}}(k)-u_{\mathrm{plain}}(k)\|_\infty/\max_k\|u_{\mathrm{plain}}(k)\|_\infty\right)$. Water-level precision is $-\log_2(e_h)$, where $e_h$ is the maximum absolute water-level error in meters. IPP and QTS use $\mathsf{Param}_a$ and $\mathsf{Param}_b$, respectively.}
\label{tab:controller-performance}
\begin{tabular}{ccrrrr}
\toprule
 & & \multicolumn{2}{c}{IPP} & \multicolumn{2}{c}{QTS} \\
\cmidrule(lr){3-4}\cmidrule(lr){5-6}
BTS & Re-lifting & Ours & Tensor & Ours & Tensor \\
\midrule
No  & No  & 1.51 & ---   & 7.84  & --- \\
Yes & No  & 7.26 & 21.97 & 15.29 & 720.86 \\
No  & Yes & ---  & ---   & 29.06 & --- \\
Yes & Yes & ---  & ---   & 36.35 & 729.76 \\
\midrule
\multicolumn{2}{l}{Sampling period}
 & 20 & 20 & 100 & 100 \\
\midrule
\multicolumn{6}{l}{Precision (bits)} \\
\multicolumn{2}{l}{Control input}
 & 12.4 & 12.7 & 17.9 & 17.1 \\
\multicolumn{2}{l}{Water level}
 & --- & --- & 26.7 & 24.5 \\
\bottomrule
\end{tabular}
\end{table}
% Conclusion
\section{Conclusion}
\label{sec:Conclusion}

We proposed an HE-friendly architecture for evaluating nonlinear dynamic controllers by revisiting their bilinear representation. The architecture propagates the lifted controller state across iterations, avoiding repeated reconstruction of state monomials. We analyzed error propagation and derived a sufficient periodic re-lifting condition that bounds the closed-loop deviation over an infinite time horizon under the stated robustness assumptions. Alternating state layouts and circuit fusion further reduce key-switching costs and state-level consumption. Our CKKS implementations achieve speedups of up to $19.6\times$ over tensor-product evaluation and complete controller evaluation within the sampling periods of both benchmarks.

\bibliographystyle{ACM-Reference-Format}
\bibliography{refs}

\clearpage
\newpage
\appendix
\crefalias{section}{appendix}
\crefalias{subsection}{appendix}
\crefalias{subsubsection}{appendix}
\crefname{appendix}{Appendix}{Appendices}
\Crefname{appendix}{Appendix}{Appendices}

\section*{AI Tools Usage Disclosure}
We used OpenAI's ChatGPT (GPT-6.1 Sol) and Anthropic's Claude Code (Claude Opus 5.5) for grammar correction and rephrasing, as well as experimental code development and debugging. The authors take full responsibility for all content and results presented in this paper.

\section*{Appendices}

\section{Coefficient Construction and Approximation Error}
\subsection{Construction of the Coefficient Matrices}
\label{app:coefficient-construction}

We provide the details of the offline coefficient construction and the recursive evaluation algorithm described in~\Cref{subsubsec:bilin-representation,subsubsec:ptxt-recursive-eval}. Let $\widetilde{\mathbf f}=(\widetilde f_1,\ldots,\widetilde f_m)^{\mathsf T}$ be the polynomial approximation defined in~\Cref{eq:multi_taylor}.

\paragraph{State-update coefficients.}
For each selected observable $\phi_i(\mathbf x)=\mathbf x^{\alpha^{(i)}}$, we expand
\[
    \phi_i\!\left(\widetilde{\mathbf f}(\mathbf x,\mathbf y)\right)
    =
    \prod_{j=1}^{m}
    \widetilde f_j(\mathbf x,\mathbf y)^{\alpha_j^{(i)}}
    =
    \sum_{\alpha,\beta}
    c_{i,\alpha,\beta}\mathbf x^\alpha\mathbf y^\beta.
\]
The expansion is performed by polynomial multiplication, collecting terms with the same state and input multi-indices. Each resulting coefficient is assigned to $\mathbf C_i$ if its indices belong to $\Lambda_{\mathbf{x}}\times\Lambda_{\mathbf{y}}$:
\[
    \mathbf C_i[\alpha,\beta]
    :=c_{i,\alpha,\beta},
    \qquad
    \alpha\in\Lambda_{\mathbf{x}},\quad\beta\in\Lambda_{\mathbf{y}}.
\]
The rows and columns follow the fixed basis orderings, and entries without a corresponding term are zero. The remaining coefficients define
\begin{equation}\label{eq:excluded-polynomial-terms}
    \rho_i(\mathbf x,\mathbf y)
    :=
    \sum_{(\alpha,\beta)\notin\Lambda_{\mathbf{x}}\times\Lambda_{\mathbf{y}}}
    c_{i,\alpha,\beta}\mathbf x^\alpha\mathbf y^\beta.
\end{equation}
Thus, the retained and excluded terms satisfy
\[
    \phi_i\!\left(\widetilde{\mathbf f}(\mathbf x,\mathbf y)\right)
    =
    \bbf{\Phi}_1(\mathbf x)^{\mathsf T}
    \mathbf C_i\bbf{\Phi}_2(\mathbf y)
    +\rho_i(\mathbf x,\mathbf y).
\]
The coefficients of the excluded terms are retained offline for the residual-bound calculation; they are not used during controller evaluation. For the constant observable $\phi_0=1$, the only nonzero coefficient is $\mathbf C_0[\mathbf0,\mathbf0]=1$, so its update is exact.

\paragraph{Output coefficients.}
For an output approximation supported on the selected state basis,
\[
    \widetilde h_i(\mathbf x)
    =
    \sum_{\alpha\in\Lambda_{\mathbf{x}}}
    d_{i,\alpha}\mathbf x^\alpha,
    \qquad i=1,\ldots,\ell,
\]
we set $\mathbf H[i,\alpha]:=d_{i,\alpha}$, using the same state-basis ordering as in $\mathbf C_i$. This gives $\widetilde{\mathbf h}(\mathbf x)=\mathbf H\bbf{\Phi}_1(\mathbf x)$. All matrices $\mathbf C_0,\ldots,\mathbf C_{p-1}$ and $\mathbf H$ are computed before recursive evaluation.

\paragraph{Recursive evaluation.}
Algorithm~\ref{alg:itercontroleq_ptxt} summarizes the plaintext evaluation without re-lifting. The output at time $k$ is computed from $\widehat{\mathbf z}_k$, and the state update uses the newly supplied lifted controller input $\mathbf v_k$. All next-state coordinates are computed from the same retained state. Periodic re-lifting can additionally be applied before evaluation at the prescribed iterations, as described in~\Cref{subsec:Re-lifting}.

\begin{algorithm}[t]
\caption{Recursive Evaluation of the Lifted Controller in Plaintext}
\label{alg:itercontroleq_ptxt}
\KwIn{Initial controller state $\mathbf x_0$; lifting map $\bbf{\Phi}_1$; coefficient matrices $\mathbf C_0,\ldots,\mathbf C_{p-1}$ and $\mathbf H$; number of updates $K$.}
\KwOut{Controller outputs $\widehat{\mathbf u}_0,\ldots,\widehat{\mathbf u}_{K-1}$ and final lifted state $\widehat{\mathbf z}_K$.}
$\widehat{\mathbf z}_0\leftarrow\bbf{\Phi}_1(\mathbf x_0)$\;
\For{$k=0,\ldots,K-1$}{
    $\widehat{\mathbf u}_k\leftarrow\mathbf H\widehat{\mathbf z}_k$\;
    Receive lifted controller input $\mathbf v_k=\bbf{\Phi}_2(\mathbf y_k)$\;
    \For{$i=0,\ldots,p-1$}{
        $\widehat{\mathbf z}_{k+1}[i]\leftarrow
        \widehat{\mathbf z}_k^{\mathsf T}\mathbf C_i\mathbf v_k$\;
    }
}
\end{algorithm}

\section{Error Analysis}
\label{appendix:error_analysis}
\subsection{\texorpdfstring{Proof of \Cref{prop:basis_error}}{Proof of the lifted-update residual bound}}\label{appendix:lifted-error-analysis}

We prove \Cref{prop:basis_error} by decomposing the lifted-update residual into the Taylor approximation error $\boldsymbol\eta$ and the basis truncation error $\boldsymbol\rho$, and then bounding each part.

We first denote the basis of $\mathbf{x}$ and $\mathbf{y}$ as
\[
    \Phi_1(\mathbf{x}) = (\mathbf{x}^\alpha)_{\alpha \in \Lambda_{\mathbf{x}}} \in \mathbb{R}^p,~~
    \Phi_2(\mathbf{y}) = (\mathbf{y}^\beta)_{\beta \in \Lambda_{\mathbf{y}}} \in \mathbb{R}^q,
\]
respectively.
Here, we recall that the dimensions of $\mathbf{x}$ and $\mathbf{y}$ are $m$ and $n$, respectively, where $p$ and $q$ denote the lifted dimensions of $\Phi_1(\mathbf{x})$ and $\Phi_2(\mathbf{y})$, respectively.
We assume that $x_1, x_2, \cdots, x_m \in \Phi_1(\mathbf{x})$, since it is necessary to read the state $x_1, x_2, \cdots, x_m$
for controller output $\mathbf{u}$.

Suppose the discrete controller equation is denoted as 
\[
\mathbf{x}_{k+1} = \mathbf f(\mathbf{x}_k, \mathbf{y}_k),
\]
where we can write
\[
\mathbf{x}_{k+1}[j] = f_j(\mathbf{x}_k, \mathbf{y}_k)
\]
for each index $j = 1, 2, \cdots, m.$ Now, we approximate each $f_j$ by its Taylor polynomial $\widetilde f_j$ of total degree at most $d$ in~\Cref{eq:multi_taylor}, and write $\widetilde{\mathbf f}:=(\widetilde f_1,\ldots,\widetilde f_m)^{\mathsf T}$.
Now, as in~\Cref{subsubsec:bilin-representation}, we write $\Phi_1(\mathbf{x}) = (\phi_0(\mathbf{x}), \ldots, \phi_{p-1}(\mathbf{x}))^{\mathsf T}$, where
$\phi_i(\mathbf{x}) := \mathbf{x}^{\alpha^{(i)}} = \prod_{j = 1}^m x_j^{\alpha_j^{(i)}}$ and $\alpha^{(i)} \in \Lambda_{\mathbf{x}}$ is the $i$-th selected multi-index.
Then, we calculate $\phi_i(\mathbf{x}_{k+1})$ as
\[
    \phi_i(\mathbf{x}_{k+1}) = \mathbf{x}_{k+1}^{\alpha^{(i)}} = \prod_{j = 1}^{m} f_j(\mathbf{x}_k, \mathbf{y}_k)^{\alpha_j^{(i)}}.
\]
Considering that
\[
    \phi_i(\widetilde{\mathbf f}(\mathbf{x}, \mathbf{y}))
    = \prod_{j = 1}^{m} \widetilde f_j(\mathbf{x}, \mathbf{y})^{\alpha_j^{(i)}}
    = \sum_{\alpha,\beta}c_{i,\alpha,\beta} \mathbf{x}^\alpha \mathbf{y}^\beta
\]
for some coefficients $c_{i,\alpha,\beta} \in \mathbb{R}$, which vanish unless $|\alpha|+|\beta|\le d\,|\alpha^{(i)}|$, we can write that
\begin{equation*}
    \phi_i( \mathbf{f}(\mathbf{x}, \mathbf{y})) = \sum_{\alpha,\beta}c_{i,\alpha,\beta} \mathbf{x}^\alpha \mathbf{y}^\beta + \eta_i(\mathbf{x}, \mathbf{y}),
\end{equation*}
where $\eta_i:\mathbb{R}^{m+n} \rightarrow \mathbb{R}$ is defined as
\[
    \eta_i(\mathbf{x}, \mathbf{y}) 
    := \phi_i(\mathbf f(\mathbf{x}, \mathbf{y}))
    - \phi_i(\widetilde{\mathbf f}(\mathbf{x}, \mathbf{y}))
\]
for each $i = 0, \ldots, p-1$. That is, for each $i$, $\eta_i$ denotes the error in evaluating the monomial $\mathbf{x}^{\alpha^{(i)}} \in \Phi_1(\mathbf{x})$ induced by approximating $\mathbf f$ with $\widetilde{\mathbf f}$. Now, we consider the additional error for basis reduction, since monomials not included in $\mathbf{\Phi}_1(\mathbf{x})$ or $\mathbf{\Phi}_2(\mathbf{y})$ are truncated.
That is, we need to eliminate the terms with $(\alpha, \beta) \notin \Lambda_{\mathbf{x}} \times \Lambda_{\mathbf{y}}$.

To sum up, we get the equation as
\begin{equation*}
     \phi_i(\mathbf{f}(\mathbf{x}, \mathbf{y})) = \sum_{\substack{\alpha \in \Lambda_{\mathbf{x}} \\ \beta \in \Lambda_{\mathbf{y}}}}c_{i,\alpha,\beta} \mathbf{x}^\alpha \mathbf{y}^\beta + \eta_i(\mathbf{x}, \mathbf{y}) + \rho_i(\mathbf{x}, \mathbf{y}),
\end{equation*}
where $\rho_i:\mathbb{R}^{m+n} \rightarrow \mathbb{R}$ is defined as
\begin{equation}
    \rho_i(\mathbf{x}, \mathbf{y}) := \sum_{(\alpha, \beta) \notin \Lambda_\mathbf{x} \times \Lambda_\mathbf{y}}c_{i,\alpha,\beta} \mathbf{x}^\alpha \mathbf{y}^\beta
    \label{eq:basisreducerror}
\end{equation}
for each $i = 0, \ldots, p-1$.
In other words, $\rho_i$ is the error which occurs by basis reduction, for each $i$.
Now, we can write the equation as
\begin{equation*}
    \Phi_1(\mathbf{x}_{k+1}) = \mathbf{A}(\mathbf{y}_k) \Phi_1(\mathbf{x}_k) + \eta(\mathbf{x}_k, \mathbf{y}_k) + \rho(\mathbf{x}_k, \mathbf{y}_k),
\end{equation*}
where $\eta, \rho : \mathbb{R}^{m+n} \rightarrow \mathbb{R}^p$, and
\[
    \mathbf{A}_\beta \in \mathbb{R}^{p \times p}, ~~\mathbf{A}_\beta[i, j] = c_{i, \alpha^{(j)}, \beta}
\]
for each $\beta \in \Lambda_\mathbf{y}$ and $\mathbf{A}(\mathbf{y})$ defined as
\[
    \mathbf{A}(\mathbf{y}) := \sum_{\beta \in \Lambda_\mathbf{y}}\mathbf{y}^\beta \mathbf{A}_\beta.
\]
Hence, we can lift the dimension from $m$ to $p$, and approximate as
\begin{equation*}
    \mathbf{z}_{k+1} \approx \mathbf{A}(\mathbf{y}_k) \cdot \mathbf{z}_k
\end{equation*}
with the error $\|\eta + \rho\|_{\infty}$.

Now, to estimate the error bound, recall the domain $\mathcal{D}$ in~\Cref{eq:domain}:
\begin{equation*}
    \mathcal{D} := \{ (\mathbf{x}, \mathbf{y}) \, | \, \| \mathbf{x} \|_{\infty} \leq X_{\mathsf{max}}, \, \| \mathbf{y} \|_{\infty} \leq Y_{\mathsf{max}}  \}.
\end{equation*}
By applying the triangle inequality in Equation~(\ref{eq:basisreducerror}), we get that
\begin{equation*}
    |\rho_i(\mathbf{x}, \mathbf{y})| \leq \sum_{(\alpha, \beta) \notin \Lambda_\mathbf{x} \times \Lambda_\mathbf{y}} |c_{i,\alpha,\beta}| \cdot X_{\mathsf{max}}^{|\alpha|}
    \cdot Y_{\mathsf{max}}^{|\beta|}
\end{equation*}
for each $i = 0, \ldots, p-1$. This sum is finite and can be computed exactly, since every coefficient
$c_{i,\alpha,\beta}$ is obtained by expanding the polynomials $\widetilde f_1,\ldots,\widetilde f_m$.
For convenience, we write the term as
\[
   B_i := \sum_{(\alpha, \beta) \notin \Lambda_\mathbf{x} \times \Lambda_\mathbf{y}} |c_{i,\alpha,\beta}| \cdot X_{\mathsf{max}}^{|\alpha|}
    \cdot Y_{\mathsf{max}}^{|\beta|}.
\]
Now, we analyze the error term $\eta$, which comes from replacing $\mathbf f$ with its Taylor polynomial.
Recall that
\[
    \eta_i(\mathbf{x}, \mathbf{y}) 
    = \phi_i(\mathbf f(\mathbf{x}, \mathbf{y}))
    - \phi_i(\widetilde{\mathbf f}(\mathbf{x},\mathbf{y})).
\]
Suppose the two functions $\mathbf f, \widetilde{\mathbf f}$ satisfy
\begin{equation*}
    \| \mathbf f - \widetilde{\mathbf f} \|_{\infty} \leq \epsilon_{\mathbf f}, ~~ \max \{ \| \mathbf f\|_{\infty},\,\| \widetilde{\mathbf f}\|_{\infty} \} \leq U_{\mathbf f}.
\end{equation*}
Now, we define a function $\boldsymbol{\zeta} : [0, 1] \rightarrow \mathbb{R}^{m}$ as
\[
    \boldsymbol{\zeta}(t) := (1-t) \cdot \widetilde{\mathbf f}(\mathbf{x},\mathbf{y}) + t \cdot \mathbf f(\mathbf{x}, \mathbf{y}),~~0\leq t \leq 1
\]
for fixed $\mathbf{x}, \mathbf{y}$. When we define a function $\omega:\mathbb{R} \rightarrow \mathbb{R}$ as
\begin{equation*}
    \omega(t) := \phi_i(\boldsymbol{\zeta}(t)),
\end{equation*}
then we can express as
\[
\eta_i = \omega(1) - \omega(0)
\]
for each $i$. Then, by chain rule, we get that
\begin{equation*}
    \omega(1) - \omega(0) = \int_{0}^{1}\omega'(t) \, dt = \int_{0}^{1} \left( \sum_{j = 1}^m \frac{\partial \phi_i}{\partial \zeta_j}(\boldsymbol{\zeta}(t)) \frac{d\zeta_j(t)}{dt}  \right) dt.
\end{equation*}
Since
\[
    \frac{d\zeta_j(t)}{dt} = f_j(\mathbf{x}, \mathbf{y}) - \widetilde f_j(\mathbf{x}, \mathbf{y}),
\]
we get that
\begin{equation*}
    \eta_i(\mathbf{x}, \mathbf{y}) = \int_{0}^{1} \sum_{j = 1}^{m} \frac{\partial \phi_i}{\partial \zeta_j}(\boldsymbol{\zeta}(t)) \cdot(f_j - \widetilde f_j) \, dt.
\end{equation*}
Now we calculate the derivative of the monomial $\boldsymbol{\zeta}^{\alpha^{(i)}}$. When we let $\phi_i(\boldsymbol{\zeta}) = \boldsymbol{\zeta}^{\alpha^{(i)}}$,
we get that
\begin{equation*}
    \frac{\partial \phi_i}{\partial \zeta_j}(\boldsymbol{\zeta}) = \begin{cases} 
    \alpha_j^{(i)}\zeta_j^{\alpha_j^{(i)} - 1} \prod_{r \neq j}\zeta_r^{\alpha_r^{(i)}} & \text{if}~ \alpha_j^{(i)} > 0 \\ 
    0 & \text{otherwise} 
\end{cases} .
\end{equation*}
Hence, we get that
\begin{align*}
    \left| \frac{\partial \phi_i}{\partial \zeta_j}(\boldsymbol{\zeta}(t)) \right| &= \alpha_j^{(i)} |\zeta_j(t)|^{\alpha_j^{(i)} - 1} \prod_{r \neq j}|\zeta_r(t)|^{\alpha_r^{(i)}} \\
    &\leq \alpha_j^{(i)} U_{\mathbf f}^{\alpha_j^{(i)} - 1} \prod_{r \neq j}U_{\mathbf f}^{\alpha_r^{(i)}} = \alpha_j^{(i)}U_{\mathbf f}^{|\alpha^{(i)}| - 1},
\end{align*}
since
\begin{equation*}
    |\zeta_j(t)| = |(1-t)\widetilde f_j + tf_j| \leq (1-t)|\widetilde f_j| + t|f_j| \leq U_{\mathbf f}.
\end{equation*}
Hence, we get that
\begin{align*}
    |\eta_i| &\leq \int_0^1 \sum_{\substack{j = 1 \\ \alpha_j^{(i)} > 0}}^{m} \left| \frac{\partial \phi_i}{\partial \zeta_j} (\boldsymbol{\zeta}(t)) \right| \cdot |f_j - \widetilde f_j| \, dt \\
    &\leq \int_0^1 \sum_{\substack{j = 1 \\ \alpha_j^{(i)} > 0}}^{m} \alpha_j^{(i)} U_{\mathbf f}^{|\alpha^{(i)}| - 1}\epsilon_{\mathbf f} \, dt \\
    &= \left( \sum_{j = 1}^m \alpha_j^{(i)} \right) U_{\mathbf f}^{|\alpha^{(i)}| - 1}\epsilon_{\mathbf f} \\
    &= |\alpha^{(i)}|U_{\mathbf f}^{|\alpha^{(i)}| - 1}\epsilon_{\mathbf f}.
\end{align*}

Summarizing the above, we obtain the following restatement of \Cref{prop:basis_error}.

\begin{proposition}[Restatement of \Cref{prop:basis_error}]\label{prop:basis_error_app}
For every $(\mathbf x,\mathbf y)\in\mathcal D$, the lifted-update residual satisfies
\[
    \|\mathbf r(\mathbf x,\mathbf y)\|_\infty\le e_3,
\]
where
\[
    e_3:=
    \max_{0\le i<p}B_i
    +
    \max_{\substack{\alpha\in\Lambda_{\mathbf x}\\|\alpha|\ge1}}
    |\alpha|U_{\mathbf f}^{|\alpha|-1}\epsilon_{\mathbf f}.
\]
\end{proposition}

\begin{proof}
For each nonconstant observable, the preceding bounds give
\[
    |\rho_i(\mathbf x,\mathbf y)|\le B_i,
    \qquad
    |\eta_i(\mathbf x,\mathbf y)|
    \le
    |\alpha^{(i)}|
    U_{\mathbf f}^{|\alpha^{(i)}|-1}\epsilon_{\mathbf f}.
\]
Since $\mathbf r=\boldsymbol\eta+\boldsymbol\rho$, the triangle inequality yields
\[
\begin{aligned}
    \|\mathbf r(\mathbf x,\mathbf y)\|_\infty
    &\le
    \|\boldsymbol\eta(\mathbf x,\mathbf y)\|_\infty
    +\|\boldsymbol\rho(\mathbf x,\mathbf y)\|_\infty\\
    &\le e_3.
\end{aligned}
\]
The constant observable is represented exactly and has zero residual. The bound holds throughout $\mathcal D$.
\end{proof}

\begin{remark}[Accumulation without re-lifting]
Without re-lifting, the residuals accumulate over iterations. Let $\mathbf{e}_k$ denote the accumulated basis approximation error at the $k$-th iteration. Then
\begin{equation*}
    \mathbf{e}_{k+1} = \mathbf{A}(\mathbf{y}_k)\mathbf{e}_k + (\eta(\mathbf{x}_k, \mathbf{y}_k) + \rho(\mathbf{x}_k, \mathbf{y}_k)).
\end{equation*}
Assume $\mathbf{e}_0 = \mathbf{0} \in \mathbb{R}^p$, since the initial lifted state is computed exactly. Then, we get that
\begin{equation} \label{eq:accum-error}
    \mathbf{e}_k = \sum_{j = 0}^{k-1}\mathbf{A}(\mathbf{y}_{k-1})\mathbf{A}(\mathbf{y}_{k-2})\cdots\mathbf{A}(\mathbf{y}_{j+1})(\eta_j + \rho_j)
\end{equation}
for each $k$. If we assume that $\| \mathbf{A}(\mathbf{y}_k) \|_{\infty} \leq L$ for any $k$, we can get that
\begin{equation*}
    \| \mathbf{e}_k \|_\infty \leq e_3 \sum_{j = 0}^{k-1}L^j = \begin{cases}
        ke_3 & \text{if}~L = 1 \\
        e_3 \cdot \frac{L^k - 1}{L - 1} & \text{if}~L \neq 1
    \end{cases}
\end{equation*}
for every $k$. If $L>1$, this bound grows geometrically in $k$, which motivates the periodic re-lifting analyzed in~\Cref{app:relifting-analysis}.
\end{remark}

\subsection{Error Analysis of Periodic Re-lifting}\label{app:relifting-analysis}
This subsection analyzes error propagation in the polynomially approximated controller without numerical errors from homomorphic evaluation. Re-lifting is therefore treated as an exact reconstruction of the selected monomials. The extension accounting for homomorphic update errors and inexact reconstruction is given in~\Cref{sec:app-relift}.

\subsubsection{Controller Perturbations and Uniform Bounds}
Recall that $\widehat{\mathbf x}_k=\mathbf P\widehat{\mathbf z}_k$ and $\widehat{\mathbf u}_k=\mathbf H\widehat{\mathbf z}_k$. Define the state-update and output residuals by
\begin{align}
    \mathbf r_{\mathsf{state}}(\mathbf x,\mathbf y)
    &:=\bbf{\Phi}_1(\mathbf f(\mathbf x,\mathbf y))
       -\mathbf A(\mathbf y)\bbf{\Phi}_1(\mathbf x),
       \label{eq:re-lift-1}\\
    \mathbf r_{\mathsf{output}}(\mathbf x)
    &:=\mathbf h(\mathbf x)-\mathbf H\bbf{\Phi}_1(\mathbf x).
       \label{eq:re-lift-2}
\end{align}
The function $\mathbf r_{\mathsf{state}}$ is the residual $\mathbf r$ in~\Cref{eq:carleman-lifted-dynamics}. The perturbations induced by the approximate controller are
\[
\begin{aligned}
    e_k^x
    &:=\widehat{\mathbf x}_{k+1}
       -\mathbf f(\widehat{\mathbf x}_k,\widehat{\mathbf y}_k),\\
    e_k^u
    &:=\widehat{\mathbf u}_k-\mathbf h(\widehat{\mathbf x}_k).
\end{aligned}
\]
Since re-lifting preserves the original controller-state coordinates, we have $\widehat{\mathbf x}_{k+1}=\mathbf P\widehat{\mathbf z}_{k+1}^{-}$. Using $\mathbf P\bbf{\Phi}_1(\mathbf x)=\mathbf x$ and the definition of $\mathbf e_k^{\mathsf{lift}}$ therefore gives
\begin{align}
    e_k^x
    &=\mathbf P\mathbf A(\widehat{\mathbf y}_k)
       \mathbf e_k^{\mathsf{lift}}
       -\mathbf P\mathbf r_{\mathsf{state}}
       (\widehat{\mathbf x}_k,\widehat{\mathbf y}_k),
       \label{eq:state-err}\\
    e_k^u
    &=\mathbf H\mathbf e_k^{\mathsf{lift}}
       -\mathbf r_{\mathsf{output}}(\widehat{\mathbf x}_k).
       \label{eq:output-err}
\end{align}

Take $\mathcal D=\mathcal D_{\mathbf x}\times\mathcal D_{\mathbf y}$, where
\[
\begin{aligned}
    \mathcal D_{\mathbf x}
    &:=\{\mathbf x\in\mathbb R^m:
          \|\mathbf x\|_\infty\le X_{\mathsf{max}}\},\\
    \mathcal D_{\mathbf y}
    &:=\{\mathbf y\in\mathbb R^n:
          \|\mathbf y\|_\infty\le Y_{\mathsf{max}}\}.
\end{aligned}
\]
Define the uniform bounds
\[
\begin{aligned}
    a
    &:=\sup_{\mathbf y\in\mathcal D_{\mathbf y}}
       \|\mathbf A(\mathbf y)\|_\infty,\\
    a_{\mathbf x}
    &:=\sup_{\mathbf y\in\mathcal D_{\mathbf y}}
       \|\mathbf P\mathbf A(\mathbf y)\|_\infty,\\
    \epsilon_{\mathbf z}
    &:=\sup_{(\mathbf x,\mathbf y)\in\mathcal D}
       \|\mathbf r_{\mathsf{state}}(\mathbf x,\mathbf y)\|_\infty,\\
    \epsilon_{\mathbf x}
    &:=\sup_{(\mathbf x,\mathbf y)\in\mathcal D}
       \|\mathbf P\mathbf r_{\mathsf{state}}
       (\mathbf x,\mathbf y)\|_\infty,\\
    \epsilon_{\mathsf{output}}
    &:=\sup_{\mathbf x\in\mathcal D_{\mathbf x}}
       \|\mathbf r_{\mathsf{output}}(\mathbf x)\|_\infty.
\end{aligned}
\]
Here, matrix norms are induced infinity norms. These bounds are finite because the functions are continuous on the compact domains.

Let $\widetilde{\mathcal D}_{\mathbf x}$ be a compact convex set containing both $\mathcal D_{\mathbf x}$ and $\{\mathbf f(\mathbf x,\mathbf y):(\mathbf x,\mathbf y)\in\mathcal D\}$. Since $\bbf{\Phi}_1$ is polynomial, there exists a finite constant $L_0>0$ satisfying
\[
    \|\bbf{\Phi}_1(\mathbf x_1)-\bbf{\Phi}_1(\mathbf x_2)\|_\infty
    \le L_0\|\mathbf x_1-\mathbf x_2\|_\infty,
    \qquad
    \mathbf x_1,\mathbf x_2\in\widetilde{\mathcal D}_{\mathbf x}.
\]

For $(\widehat{\mathbf x}_k,\widehat{\mathbf y}_k)\in\mathcal D$, \Cref{eq:state-err,eq:output-err} imply
\[
\begin{aligned}
    \|e_k^x\|_\infty
    &\le a_{\mathbf x}\|\mathbf e_k^{\mathsf{lift}}\|_\infty
       +\epsilon_{\mathbf x},\\
    \|e_k^u\|_\infty
    &\le\|\mathbf H\|_\infty\|\mathbf e_k^{\mathsf{lift}}\|_\infty
       +\epsilon_{\mathsf{output}}.
\end{aligned}
\]
Thus, the bound in~\Cref{eq:errorinfnorm} holds with
\[
    \epsilon_0
    :=\max\{\epsilon_{\mathbf x},\epsilon_{\mathsf{output}}\},
    \qquad
    C_1:=\max\{a_{\mathbf x},\|\mathbf H\|_\infty\}.
\]

\subsubsection{Discrepancy Between Re-lifting Steps}

Before re-lifting at time $k+1$, the lifted-state discrepancy is
\[
\begin{aligned}
    \mathbf e_{k+1}^{\mathsf{lift},-}
    &:=\widehat{\mathbf z}_{k+1}^{-}
       -\bbf{\Phi}_1(\widehat{\mathbf x}_{k+1})\\
    &=\mathbf A(\widehat{\mathbf y}_k)
       \mathbf e_k^{\mathsf{lift}}
       -\mathbf r_{\mathsf{state}}
       (\widehat{\mathbf x}_k,\widehat{\mathbf y}_k)\\
    &\quad+\bbf{\Phi}_1\!\left(
       \mathbf f(\widehat{\mathbf x}_k,\widehat{\mathbf y}_k)\right)\\
    &\quad-\bbf{\Phi}_1\!\left(
       \mathbf f(\widehat{\mathbf x}_k,\widehat{\mathbf y}_k)
       +e_k^x\right).
\end{aligned}
\]
If $(\widehat{\mathbf x}_k,\widehat{\mathbf y}_k)\in\mathcal D$ and $\widehat{\mathbf x}_{k+1}\in\mathcal D_{\mathbf x}$, both arguments of $\bbf{\Phi}_1$ lie in $\widetilde{\mathcal D}_{\mathbf x}$. The triangle inequality and the Lipschitz bound yield
\[
\begin{aligned}
    \|\mathbf e_{k+1}^{\mathsf{lift},-}\|_\infty
    &\le a\|\mathbf e_k^{\mathsf{lift}}\|_\infty
       +\epsilon_{\mathbf z}+L_0\|e_k^x\|_\infty\\
    &\le(a+L_0a_{\mathbf x})
       \|\mathbf e_k^{\mathsf{lift}}\|_\infty
       +\epsilon_{\mathbf z}+L_0\epsilon_{\mathbf x}.
\end{aligned}
\]
Define
\[
    K_1:=a+L_0a_{\mathbf x},
    \qquad
    K_2:=\epsilon_{\mathbf z}+L_0\epsilon_{\mathbf x}.
\]
Then
\begin{equation}\label{eq:relift-discrepancy-recursion}
    \|\mathbf e_{k+1}^{\mathsf{lift},-}\|_\infty
    \le K_1\|\mathbf e_k^{\mathsf{lift}}\|_\infty+K_2.
\end{equation}

Both initialization and re-lifting give zero discrepancy. Consequently, repeated application of~\Cref{eq:relift-discrepancy-recursion} gives
\[
    \|\mathbf e_{jT_{\mathsf{rlft}}+\tau}^{\mathsf{lift}}\|_\infty
    \le K_2\sum_{s=0}^{\tau-1}K_1^s,
    \qquad
    0\le\tau<T_{\mathsf{rlft}},
\]
as long as the required domain conditions hold. An empty sum is interpreted as zero. Since $K_1,K_2\ge0$, this implies
\[
    \|\mathbf e_k^{\mathsf{lift}}\|_\infty
    \le K_2\sum_{s=0}^{T_{\mathsf{rlft}}-2}K_1^s.
\]
Combining this inequality with~\Cref{eq:errorinfnorm} gives
\begin{equation}\label{eq:relift-uniform-perturbation}
    \left\|
    \begin{pmatrix}
        e_k^x\\
        e_k^u
    \end{pmatrix}
    \right\|_\infty
    \le
    \epsilon_0+C_1K_2
    \sum_{s=0}^{T_{\mathsf{rlft}}-2}K_1^s.
\end{equation}

\subsubsection{Proof of the Sufficient Re-lifting Condition}

\begin{proof}[Proof of \Cref{prop:relifting-period}]
We verify the domain conditions and perturbation bounds by induction. The nominal and approximate systems have the same plant initial state, and the controller initial states differ by $e^\ini$. By initialization, $\mathbf e_0^{\mathsf{lift}}=\mathbf0$.

First consider the auxiliary perturbed system with the same initial conditions and zero subsequent perturbations. Since $\|e^\ini\|_\infty\le\delta\le\delta_0$, \Cref{assumption:perturbstability} bounds its deviation from the nominal trajectory by $\gamma(\delta)$. Its controller state and plant output at time zero coincide with those of the approximate system. Thus,
\[
    \|\widehat{\mathbf x}_0\|_\infty,
    \ \|\widehat{\mathbf y}_0\|_\infty
    \le M+\gamma(\delta),
\]
so $(\widehat{\mathbf x}_0,\widehat{\mathbf y}_0)\in\mathcal D$.

Suppose that the approximate trajectory remains in $\mathcal D$ through time $k$ and that its lifted-state discrepancy satisfies the bound derived above. By~\Cref{eq:relift-uniform-perturbation} and the assumed period condition,
\[
    \left\|
    \begin{pmatrix}
        e_k^x\\
        e_k^u
    \end{pmatrix}
    \right\|_\infty
    \le\delta.
\]
To apply the robustness assumption without presupposing bounds on future perturbations, consider an auxiliary system whose perturbations equal the actual perturbations through time $k$ and are zero thereafter. Its entire perturbation sequence is bounded by $\delta$. By causality, its controller and plant states at time $k+1$ coincide with those of the approximate system. Its plant output at that time also coincides with $\widehat{\mathbf y}_{k+1}$. Therefore, \Cref{assumption:perturbstability} gives
\[
    \|\widehat{\mathbf x}_{k+1}\|_\infty,
    \ \|\widehat{\mathbf y}_{k+1}\|_\infty
    \le M+\gamma(\delta).
\]
Since $X_{\mathsf{max}},Y_{\mathsf{max}}>M+\gamma(\delta)$, the next state--input pair remains in $\mathcal D$.

The discrepancy recurrence is consequently valid for the transition from $k$ to $k+1$. If $k+1$ is a re-lifting time, the discrepancy is reset to zero; otherwise, the recurrence gives the bound for one additional update since the last reset. This completes the induction.

Thus, the trajectory remains in $\mathcal D$ and every controller perturbation is bounded by $\delta$. Applying \Cref{assumption:perturbstability} to the actual perturbation sequence gives
\[
    \left\|
    \begin{pmatrix}
        \bar{\mathbf x}_{p,k}-\widehat{\mathbf x}_{p,k}\\
        \bar{\mathbf x}_k-\widehat{\mathbf x}_k\\
        \bar{\mathbf u}_k-\widehat{\mathbf u}_k\\
        \bar{\mathbf y}_k-\widehat{\mathbf y}_k
    \end{pmatrix}
    \right\|_\infty
    \le\gamma(\delta)<\epsilon_{\mathsf{accum}},
    \qquad \forall k\ge0,
\]
where $\widehat{\mathbf x}_{p,k}$ denotes the plant state driven by the approximate controller.
\end{proof}

\subsubsection{Explicit Bounds on the Re-lifting Period}

The sufficient period condition is
\begin{equation}\label{eq:relift-period-condition}
    \epsilon_0+C_1K_2
    \sum_{s=0}^{T_{\mathsf{rlft}}-2}K_1^s
    \le\delta.
\end{equation}
If $\epsilon_0>\delta$, no period satisfies this condition. If $\epsilon_0\le\delta$ and $C_1K_2=0$, every positive integer period satisfies it. Below, assume $\epsilon_0\le\delta$ and $C_1K_2>0$.

For $K_1>1$, evaluating the geometric sum in~\Cref{eq:relift-period-condition} yields
\[
    T_{\mathsf{rlft}}
    \le
    1+\left\lfloor
    \frac{
        \log\!\left(
        1+\frac{(K_1-1)(\delta-\epsilon_0)}{C_1K_2}
        \right)
    }{\log K_1}
    \right\rfloor.
\]
For $K_1=1$, the corresponding condition is
\[
    T_{\mathsf{rlft}}
    \le
    1+\left\lfloor
    \frac{\delta-\epsilon_0}{C_1K_2}
    \right\rfloor.
\]

For $0<K_1<1$, every positive integer period satisfies the condition if
\[
    \frac{C_1K_2}{1-K_1}\le\delta-\epsilon_0.
\]
Otherwise, the admissible periods satisfy
\[
    T_{\mathsf{rlft}}
    \le
    1+\left\lfloor
    \frac{
        \log\!\left(
        1-\frac{(1-K_1)(\delta-\epsilon_0)}{C_1K_2}
        \right)
    }{\log K_1}
    \right\rfloor.
\]
Finally, if $K_1=0$, the condition always holds for $T_{\mathsf{rlft}}=1$ and holds for every larger period exactly when $\epsilon_0+C_1K_2\le\delta$.

\subsection{HE-aware Re-lifting Period Selection}
\label{sec:app-relift}

The plaintext analysis assumes that re-lifting removes the lifted-state discrepancy exactly. In a homomorphic implementation, numerical errors enter both the controller update and the reconstruction. We account for these errors explicitly and derive a period condition using a weighted norm on the higher-order coordinates.

\paragraph{Numerical errors and consistency dynamics.}
Let $\Lambda_{\mathsf h}:=\{\alpha\in\Lambda_{\mathbf{x}}:|\alpha|\ge2\}$ and write $\mathbf e_k^{\mathsf h}:=\mathbf e_k^{\mathsf{lift}}[\Lambda_{\mathsf h}]$. Since the first-order coordinates define $\widehat{\mathbf x}_k=\mathbf P\widehat{\mathbf z}_k$, their consistency errors are zero. The constant observable is treated as the exact public value one; numerical effects associated with its implementation are included in the errors of the other coordinates.

At the decoded numerical level, write the update and output evaluation as
\[
\begin{aligned}
    \widehat{\mathbf z}_{k+1}^{-}
    &=\mathbf A(\widehat{\mathbf y}_k)\widehat{\mathbf z}_k
      +\boldsymbol\varepsilon_k,\\
    \widehat{\mathbf u}_k
    &=\mathbf H\widehat{\mathbf z}_k
      +\boldsymbol\varepsilon_k^u.
\end{aligned}
\]
The error budgets must cover the entire implemented round, including bootstrapping when present. At a re-lifting round, numerical perturbations of the first-order coordinates are included in the effective update error, while the post-reconstruction higher-order discrepancy is bounded separately.

Define
\[
    \boldsymbol\omega_k
    :=
    \mathbf A(\widehat{\mathbf y}_k)\mathbf e_k^{\mathsf{lift}}
    +\boldsymbol\varepsilon_k
    -\mathbf r_{\mathsf{state}}
      (\widehat{\mathbf x}_k,\widehat{\mathbf y}_k).
\]
The controller-state and output perturbations then take the form
\[
\begin{aligned}
    e_k^x
    &=\mathbf P\boldsymbol\omega_k,\\
    e_k^u
    &=\mathbf H\mathbf e_k^{\mathsf{lift}}
      -\mathbf r_{\mathsf{output}}(\widehat{\mathbf x}_k)
      +\boldsymbol\varepsilon_k^u.
\end{aligned}
\]
For
\[
\begin{aligned}
    \overline{\mathbf D}_k
    &:=
    \int_0^1
    D\bbf{\Phi}_1\!\left(
        \mathbf f(\widehat{\mathbf x}_k,\widehat{\mathbf y}_k)
        +t\mathbf P\boldsymbol\omega_k
    \right)\,\mathrm dt,\\
    \mathbf M_k&:=\mathbf I-\overline{\mathbf D}_k\mathbf P,
\end{aligned}
\]
the discrepancy before reconstruction satisfies
\[
    \mathbf e_{k+1}^{\mathsf{lift},-}
    =\mathbf M_k\boldsymbol\omega_k.
\]
Consequently,
\[
\begin{aligned}
    \mathbf e_{k+1}^{\mathsf h,-}
    &=\mathbf G_k\mathbf e_k^{\mathsf h}+\mathbf d_k,\\
    \mathbf G_k
    &:=
    \bigl(\mathbf M_k\mathbf A(\widehat{\mathbf y}_k)\bigr)
    [\Lambda_{\mathsf h},\Lambda_{\mathsf h}],\\
    \mathbf d_k
    &:=
    \left(
        \mathbf M_k
        \bigl(
            \boldsymbol\varepsilon_k
            -\mathbf r_{\mathsf{state}}
              (\widehat{\mathbf x}_k,\widehat{\mathbf y}_k)
        \bigr)
    \right)[\Lambda_{\mathsf h}].
\end{aligned}
\]

\paragraph{Regional bounds.}
Choose positive weights $w_\alpha$ and define
\[
    \|\mathbf e^{\mathsf h}\|_{\mathbf w}
    :=
    \max_{\alpha\in\Lambda_{\mathsf h}}
    \frac{|e_\alpha|}{w_\alpha}.
\]
All bounds below use the same coordinates, operating region $\Omega$, slot scaling, and weighted norm. The derivative bounds are taken over the segments $\mathbf f(\Omega)+\{t\mathbf P\boldsymbol\omega:0\le t\le1,\ \|\boldsymbol\omega\|_\infty\le\bar w\}$, where $\bar w>0$ is a prescribed perturbation allowance.

Suppose that the regional bounds give
\[
    \|\mathbf G_k\|_{\mathbf w}\le g,
    \qquad
    \|\mathbf d_k\|_{\mathbf w}\le b,
\]
and
\[
\begin{aligned}
    \|\boldsymbol\omega_k\|_\infty
    &\le K_A\|\mathbf e_k^{\mathsf h}\|_{\mathbf w}+a_z,\\
    \|e_k^x\|_\infty+\|e_k^u\|_\infty
    &\le K_\delta\|\mathbf e_k^{\mathsf h}\|_{\mathbf w}+a_\delta.
\end{aligned}
\]
Here, $g$ bounds discrepancy propagation, $b$ includes both approximation residuals and injected numerical errors, and the remaining constants connect the discrepancy to the controller perturbations. These constants can be obtained from regional bounds on $\mathbf A$, $\mathbf H$, the residuals, and $\mathbf M$; componentwise majorants can be used to avoid unnecessary conservatism.

We additionally require a regional robustness condition for the nominal closed loop. Specifically, suppose that perturbations satisfying $\|e_k^x\|_\infty+\|e_k^u\|_\infty\le\mu$ keep the implemented trajectory in $\Omega$ and bound its controller-state and output deviation by
\[
    \max_{0\le j\le k}
    \left\|
    \begin{pmatrix}
        \widehat{\mathbf x}_j-\bar{\mathbf x}_j\\
        \widehat{\mathbf u}_j-\bar{\mathbf u}_j
    \end{pmatrix}
    \right\|_\infty
    \le
    \Gamma
    \max_{0\le j\le k}
    \bigl(\|e_j^x\|_\infty+\|e_j^u\|_\infty\bigr),
\]
on every finite horizon, with the same constants $\mu,\Gamma>0$ and identical nominal and implemented initial states. This regional condition concerns the original closed loop, independently of whether the higher-order lifted dynamics are contractive.

\paragraph{Period condition.}
Let $\varepsilon_R$ bound the higher-order discrepancy immediately after re-lifting, measured relative to the first-order coordinates retained after that operation. Initialization is assumed to satisfy the same bound. Define
\[
    F(s)
    :=
    g^s\varepsilon_R+b\sum_{j=0}^{s-1}g^j,
    \qquad
    F(0)=\varepsilon_R.
\]

\begin{proposition}[HE-aware re-lifting bound]
\label{prop:relift}
Suppose that the regional robustness, circuit-range, and numerical-error conditions above hold. For a re-lifting period $T_{\mathsf{rlft}}$, define
\[
    E_{T_{\mathsf{rlft}}}
    :=
    \max_{0\le s\le T_{\mathsf{rlft}}}F(s).
\]
If
\[
    K_AE_{T_{\mathsf{rlft}}}+a_z\le\bar w,
    \qquad
    K_\delta E_{T_{\mathsf{rlft}}}+a_\delta\le\mu,
\]
then the higher-order discrepancy is bounded by $E_{T_{\mathsf{rlft}}}$ between reconstructions and immediately before them. The controller-state and output deviation is bounded by $\Gamma(K_\delta E_{T_{\mathsf{rlft}}}+a_\delta)$ at every implemented output evaluation.
\end{proposition}

\begin{proof}
Starting from a post-reconstruction discrepancy at most $\varepsilon_R$, the recurrence gives $\|\mathbf e_{k_0+s}^{\mathsf h}\|_{\mathbf w}\le F(s)$ until the next reconstruction, including the pre-reconstruction value at $s=T_{\mathsf{rlft}}$. Reconstruction restores the bound $\varepsilon_R$. The first inequality keeps the perturbation within the region used to bound $\mathbf M$, and the second allows the regional robustness condition to keep the trajectory in $\Omega$. Induction over finite horizons gives the stated discrepancy and performance bounds.
\end{proof}

Choose a budget $d_{\max}$ satisfying
\[
    K_A d_{\max}+a_z\le\bar w,
    \qquad
    K_\delta d_{\max}+a_\delta\le\mu,
\]
together with the circuit-range conditions. Period selection then reduces to $E_{T_{\mathsf{rlft}}}\le d_{\max}$.

\begin{corollary}[Period selected by the scalar bound]\label{cor:relift-period}
Let $g>0$, $b>0$, and $\varepsilon_R<d_{\max}$. For $0<g<1$, define $q_\infty=b/(1-g)$. The largest positive integer period allowed by the scalar bound is
\[
    T^\star=
    \begin{cases}
    \left\lfloor
    \dfrac{\log\!\left(
        \dfrac{d_{\max}+b/(g-1)}
              {\varepsilon_R+b/(g-1)}
    \right)}{\log g}
    \right\rfloor,
    &g>1,\\[2ex]
    \left\lfloor\dfrac{d_{\max}-\varepsilon_R}{b}\right\rfloor,
    &g=1,\\[2ex]
    \infty,
    &0<g<1,\ q_\infty\le d_{\max},\\[1ex]
    \left\lfloor
    \dfrac{\log\!\left(
        \dfrac{q_\infty-d_{\max}}
              {q_\infty-\varepsilon_R}
    \right)}{\log g}
    \right\rfloor,
    &0<g<1,\ q_\infty>d_{\max}.
    \end{cases}
\]
A value below one means that no positive period satisfies this bound.
\end{corollary}

\begin{proof}
For $g\ge1$, $F(s)$ is increasing, so it suffices to solve $F(T_{\mathsf{rlft}})\le d_{\max}$. For $0<g<1$, write $F(s)=q_\infty+g^s(\varepsilon_R-q_\infty)$. If both $\varepsilon_R$ and $q_\infty$ lie within the budget, every period is admissible; otherwise solving the increasing case gives the stated expression.
\end{proof}

The bound includes the value immediately before reconstruction. Its period convention is therefore more conservative than a condition that bounds only the states used after reconstruction. The result is deterministic conditional on the numerical-error and reconstruction-error budgets. Substituting measured maximum errors does not by itself establish a probability of failure or an unconditional guarantee for future executions.

\section{The Detailed CKKS Scheme}
\label{appendix:CKKS}

Here, we describe the detailed explanation of CKKS.

Let $N$ be a power-of-two, which will be used as a ciphertext ring degree, and define
$R := \mathbb{Z}[X]/(X^N+1)$,
$R_{Q_\ell} := R/Q_\ell R$,
$Q_\ell := \prod_{i=0}^{\ell} q_i,$
where $q_0,\ldots,q_\ell$ are distinct prime moduli.
Here, $\ell$ is the ciphertext level, and $Q_\ell$ is the ciphertext modulus.
A CKKS ciphertext holds $N/2$ complex values, with each position called a slot.
The same operation is performed on all slots in parallel, which is referred to as single-instruction-multiple-data (SIMD) arithmetic.
The scaling factor $\Delta$ sets the scale of the represented values.

\paragraph{Encoding/Decoding}

In \Cref{sec:preliminary}, we skip the explanation of the encoding and decoding. Instead, we simplify the encryption and decryption including encoding and decoding, respectively.

CKKS encodes a complex vector into a polynomial, called plaintext, using the encoding function $\operatorname{Ecd}:\mathbb{C}^{N/2}\rightarrow R$, which involves the inverse discrete Fourier transform (iDFT).
Conversely, the decoding function $\operatorname{Dcd}:R\rightarrow\mathbb{C}^{N/2}$ approximately recovers $\mathbf{z}$ using the discrete Fourier transform (DFT).

\begin{itemize}
    \item \textbf{Encoding.}
    For $\mathbf{z}\in\mathbb{C}^{N/2}$, encoding returns
    \[
        m(X):=\operatorname{Ecd}(\mathbf{z})
        =\left\lfloor
            \Delta\operatorname{iDFT}(\mathbf{z})
        \right\rceil\in R.
    \]
    \item \textbf{Decoding.}
    For an encoded polynomial $m(X)=\operatorname{Ecd}(\mathbf{z})\in R$, 
    \[
        \operatorname{Dcd}(m(X))
        :=
        \frac{1}{\Delta}\operatorname{DFT}(m(X))
        \approx \mathbf{z} \in \mathbb{C}^{N/2}.
    \]
\end{itemize}

Here, $\operatorname{DFT}$ denotes the discrete Fourier transform, which maps polynomial coefficients to complex slot values, and $\operatorname{iDFT}$ denotes its inverse.

\paragraph{Encryption/Decryption}
For a message vector $\mathbf{z}\in\mathbb{C}^{N/2}$, let $m(X)=\operatorname{Ecd}(\mathbf{z})\in R$ be its encoded plaintext.

\begin{itemize}
    \item \textbf{Key generation.} 
    Sample a ternary secret polynomial $s\in R$,
    a uniformly random $a\in R_{Q_\ell}$,
    and a small error polynomial $e\in R$.
    The secret key $\mathsf{sk}$ and public key $\mathsf{pk}$ are given by
    \[
        \mathsf{sk}=s,\qquad
        \mathsf{pk}=(b,a),\qquad
        b=-as+e\bmod Q_\ell.
    \]

    \item \textbf{Encryption.}
    For the encoded plaintext $m(X)$, sample a ternary polynomial $v$ and error polynomials $e_0,e_1$, and compute
    \[
        \operatorname{Enc}_{\mathsf{pk}}(m(X))
        =v\cdot\mathsf{pk}+(m(X)+e_0,e_1)
        \bmod Q_\ell.
    \]

    \item \textbf{Decryption.}
    For a given ciphertext $\mathsf{ct}=(c_0,c_1)\in R_{Q_\ell}^{\,2}$
    encrypting $m(X)$, compute
    \[
        \operatorname{Dec}_{\mathsf{sk}}(\mathsf{ct})
        =(c_0+c_1s)\bmod Q_\ell
        \approx m(X).
    \]
\end{itemize}

\paragraph{Arithmetic Operations}
CKKS supports homomorphic addition, multiplication, and
cyclic slot rotation. Let $\mathsf{ct}=(c_0,c_1)$ and
$\mathsf{ct}'=(c'_0,c'_1)$ encrypt messages represented
by unscaled polynomials $m,m'$ at the same level and scale.
Absorbing encoding rounding and encryption noise into
$e,e'$, we write
\[
    c_0+c_1s=\Delta m+e,\qquad
    c'_0+c'_1s=\Delta m'+e'
    \pmod{Q_\ell}.
\]

\begin{itemize}
    \item \textbf{Addition.}
    Component-wise ciphertext addition yields
    \[
        \operatorname{Dec}_s(\mathsf{ct}+\mathsf{ct}')
        =\Delta(m+m')+e+e'
        \pmod{Q_\ell}.
    \]

    \item \textbf{Multiplication.}
    Multiplying ciphertexts gives
    \[
    \begin{aligned}
        (c_0+c_1s)(c'_0+c'_1s)
        &=
        c_0c'_0+(c_0c'_1+c_1c'_0)s+c_1c'_1s^2\\
        &=
        \Delta^2mm'+\Delta(me'+m'e)+ee'.
    \end{aligned}
    \]
    Relinearization uses key switching to reduce the
    three-component ciphertext under $(1,s,s^2)$
    to two components under $(1,s)$.

    \item \textbf{Rotation.}
    We denote by $\operatorname{rot}(\mathbf{z};r)$
    the cyclic left rotation of $\mathbf{z}$ by $r$
    positions. The same notation applies to ciphertexts,
    where rotation requires key switching.

    \item \textbf{Rescaling.}
    After multiplication, rescaling computes
    \[
        \operatorname{RS}(\mathsf{ct})
        :=
        \left\lfloor
        \frac{\mathsf{ct}}{q_\ell}
        \right\rceil
        \bmod Q_{\ell-1}.
    \]
    This reduces the scale from $\Delta^2$ to
    $\Delta^2/q_\ell\approx\Delta$, consuming one
    level and introducing rounding error.
\end{itemize}

\paragraph{Bootstrapping}
Since rescaling consumes one level, the number of successive multiplications is limited.
Bootstrapping~\cite{ckksbts} restores these levels without decryption, allowing homomorphic computations to continue:

\[
    \mathsf{ct}\in R_q^{\,2}
    \rightarrow
    \mathsf{ct}'\in R_Q^{\,2}.
\]
Here, $Q \gg q$ and
$\operatorname{Dec}_{\mathsf{sk}}(\mathsf{ct}')\approx
\operatorname{Dec}_{\mathsf{sk}}(\mathsf{ct})$.

Bootstrapping requires a large ciphertext modulus, which necessitates a large ring degree $N$ to maintain the target RLWE security level.
The CKKS bootstrapping procedure consists of four stages:
\begin{itemize}
    \item \textbf{SlotsToCoeffs (StC)} homomorphically evaluates the DFT to convert slot values into a coefficient representation.
    \item \textbf{ModRaise} increases the modulus, introducing integer multiples of the base modulus.
    \item \textbf{CoeffsToSlots (CtS)} homomorphically evaluates the inverse DFT to move the resulting coefficients back into slots.
    \item \textbf{EvalMod} homomorphically evaluates an approximation to reduction modulo $q$ to remove the multiples.
\end{itemize}

\section{Koopman Operator and Carleman (Bi)linearization}

The Koopman operator and Carleman (bi)linearization \cite{Koopman1931, Carleman} provide related approaches to representing nonlinear dynamics in a higher-dimensional space.
We first consider a discrete-time nonlinear system whose dynamics depend only on the current state:
\[
    x_{k+1} = f(x_k),
\]
where $x_k \in \mathbb{R}^m$ and $f:\mathbb{R}^m \rightarrow \mathbb{R}^m$ is a nonlinear function.
In~\Cref{subsubsec:carleman-bilin}, we extend this state-only formulation to include the controller input. 

\subsection{Koopman Operator}
The Koopman operator represents the dynamics of a nonlinear system using
functions of the system state, called observables~\cite{Koopman1931, Koopman2005}. For a scalar observable
$\phi:\mathbb{R}^m\rightarrow\mathbb{R}$, the Koopman operator $\mathcal{K}$
is defined as
\begin{equation*}
    (\mathcal{K}\phi)(x):=\phi(f(x)).
\end{equation*}
Although $f$ is nonlinear, $\mathcal{K}$ is linear with respect to the
observable function $\phi$. Given a finite collection of observables, let
\begin{equation*}
    \Phi(x)=
    \begin{bmatrix}
        \phi_1(x)&\cdots&\phi_p(x)
    \end{bmatrix}^{\mathsf T}
    \in\mathbb{R}^p,
\end{equation*}
where $p$ denotes the lifted dimension. The nonlinear dynamics can then be
approximated in the lifted space as
\begin{equation*}
    \Phi(x_{k+1})\approx K\Phi(x_k),
\end{equation*}
where $K$ is a finite-dimensional approximation of the Koopman operator.

The choice of observables determines the lifted representation and its
dimension. In particular, when the observables are chosen as monomials of
the state, the lifted representation leads to the Carleman linearization
described below.

\subsection{Carleman Linearization}

Carleman linearization constructs a lifted representation of nonlinear
dynamics by using monomials of the original state as observables~\cite{Carleman}. To
represent these monomials compactly, let
$\alpha=(\alpha_1,\ldots,\alpha_m)\in\mathbb{Z}_{\geq 0}^{m}$ denote the
exponents of the state variables, and define
\begin{equation*}
    x^\alpha:=\prod_{i=1}^{m}x_i^{\alpha_i}.
\end{equation*}
Let $\Lambda$ denote the set of selected multi-indices. The corresponding
monomials can then be collected into a lifted vector as
\[
    \Phi(x)
    =\left(x^\alpha\right)_{\alpha\in\Lambda}.
\]

When the complete set of monomials is considered,
each monomial evaluated at $x_{k+1}$ can be expressed as a linear combination of monomials evaluated at $x_k$,
yielding
\[
    \Phi(x_{k+1}) \approx K\Phi(x_k).
\]
In practice, only a finite subset of monomials is retained, giving
\[
    \Phi(x_{k+1}) = K\Phi(x_k) + r_k,
\]
where $r_k$ denotes the truncation error due to the finite basis.

More generally, if all monomials with degree no greater than $N_1$ are
included, then
\begin{equation*}
    \Lambda_{\mathbf{x}}
    \subseteq
    \left\{
        \alpha\in\mathbb{Z}_{\geq0}^{m}:|\alpha|\leq N_1
    \right\},
    \qquad
    |\alpha|:=\sum_{i=1}^{m}\alpha_i.
\end{equation*}
The corresponding lifted dimension satisfies
\begin{equation*}
    p=|\Lambda_{\mathbf{x}}|
    \leq
    \binom{m+N_1}{N_1}.
\end{equation*}

\subsection{Carleman Bilinearization}
\label{subsubsec:carleman-bilin}

Carleman bilinearization extends the preceding formulation to nonlinear systems with controller inputs. Consider a discrete-time nonlinear system of the form
\begin{equation*}
    x_{k+1}=\bbf{f}(x_k,y_k),
\end{equation*}
where $y_k\in\mathbb{R}^n$ denotes the controller input and $\bbf{f}:\mathbb{R}^m\times\mathbb{R}^n\rightarrow\mathbb{R}^m$ is a nonlinear function.

Suppose that each component of $\bbf{f}=(f_0, f_1 ,\ldots , f_{m-1})$ is approximated by a multivariate
polynomial.
For the $i$-th component, let
$\Lambda_{\mathbf{x}}$ and $\Lambda_{\mathbf{y}}$ denote the selected sets of
multi-indices for the state and input variables, respectively. Then
\begin{equation*}
    f_i(x,y)
    \approx
    \sum_{\alpha\in\Lambda_{\mathbf{x}}}
    \sum_{\beta\in\Lambda_{\mathbf{y}}}
    c_{i,\alpha,\beta}x^\alpha y^\beta,
\end{equation*}
where $c_{i,\alpha,\beta}\in\mathbb{R}$ are the polynomial
coefficients, and
\begin{equation*}
\begin{aligned}
    x^\alpha &:= \prod_{j=1}^{m}x_j^{\alpha_j},
    &\alpha&=(\alpha_1,\ldots,\alpha_m)\in\mathbb{Z}_{\geq0}^{m},\\
    y^\beta &:= \prod_{j=1}^{n}y_j^{\beta_j},
    &\beta&=(\beta_1,\ldots,\beta_n)\in\mathbb{Z}_{\geq0}^{n}.
\end{aligned}
\end{equation*}
These coefficients can be obtained from a multivariate Taylor expansion about the operating point~\cite[Theorem~2.68]{Folland2023AdvancedCalculus}. In coordinates centered at this point, each retained Taylor term has coefficient $c_{i,\alpha,\beta}=\partial_{\mathbf x}^{\alpha}\partial_{\mathbf y}^{\beta}f_i(\mathbf0,\mathbf0)/(\alpha!\,\beta!)$.

The state and input monomials are collected into separate lifting bases of dimensions $p=|\Lambda_{\mathbf{x}}|$ and $q=|\Lambda_{\mathbf{y}}|$:
\begin{equation*}
    \Phi_1(x)
    =
    \left(x^\alpha\right)_{\alpha\in\Lambda_{\mathbf{x}}}
    \in\mathbb{R}^{p},
    \qquad
    \Phi_2(y)
    =
    \left(y^\beta\right)_{\beta\in\Lambda_{\mathbf{y}}}
    \in\mathbb{R}^{q}.
\end{equation*}

By defining $C_i\in\mathbb{R}^{p\times q}$ such that
\begin{equation*}
    C_i[\alpha,\beta]=c_{i,\alpha,\beta},
\end{equation*}
the $i$-th component of the nonlinear map can be written as
\begin{equation*}
    f_i(x,y)
    \approx
    \Phi_1(x)^{\mathsf T}
    C_i
    \Phi_2(y).
\end{equation*}
Thus, the nonlinear dependence on the original state and input is
represented as a bilinear form in the lifted variables. Defining
\begin{equation*}
    z_k:=\Phi_1(x_k),
    \qquad
    v_k:=\Phi_2(y_k),
\end{equation*}
the lifted recursive dynamics can be expressed as

\begin{equation*}
    z_{k+1}
    \approx
    \begin{bmatrix}
        z_k^{\mathsf T}C_1v_k\\
        \vdots\\
        z_k^{\mathsf T}C_pv_k
    \end{bmatrix}
    +r_k.
\end{equation*}
Equivalently, the lifted system can be written as
\begin{equation*}
    z_{k+1}
    \approx
    A(y_k)z_k+r_k,
    \qquad
    A(y)
    =
    \sum_{\beta\in\Lambda_{\mathbf{y}}}y^\beta A_\beta,
\end{equation*}
where each $A_\beta\in\mathbb{R}^{p\times p}$ is a corresponding constant matrix.

This representation is particularly useful for recursive evaluation because
the lifted state $z_k$ can be carried from one iteration to the next, while
the input-dependent basis $\Phi_2(y_k)$ is updated at each iteration.

When approximating a system in bilinear form using lifted bases, one can use general observables in place of monomial bases, which is also referred to as `Generalized Koopman Operator'. Generalized Koopman operators involving two variables have also been studied~\cite{generalkoop18,spectralkoop23}, and more recently, a generalized Koopman operator has been implemented using a Chebyshev polynomial basis~\cite{chebygeneralkoop}.

\subsection{Evaluation Algorithm}
Here, we describe an algorithm for bilinear evaluation circuit in plaintext.

\begin{algorithm}[!t]
    \SetKwInOut{KwIn}{Input}
    \SetKwInOut{KwOut}{Output}

    \KwIn{
        Initial controller state $\mathbf{x}_0$;
        lifting maps $\mathbf{\Phi}_1,\mathbf{\Phi}_2$;
        precomputed matrices
        $\mathbf{C}_0,\ldots,\mathbf{C}_{p-1}$;
        number of updates $K$.
    }
    \KwOut{
        Approximate lifted state
        $\widehat{\mathbf{z}}_K$.
    }

    $\widehat{\mathbf{z}}
        \gets \mathbf{\Phi}_1(\mathbf{x}_0)$\;

    \For{$k=0,\ldots,K-1$}{
        Receive controller input $\mathbf{y}_k$\;
        $\mathbf{v}_k
        \gets \mathbf{\Phi}_2(\mathbf{y}_k)$\;

        \For{$i=0,\ldots,p-1$}{
            $\mathbf{w}[i]
            \gets
            \widehat{\mathbf{z}}^{\mathsf T}
            \mathbf{C}_i
            \mathbf{v}_k$\;
        }

        $\widehat{\mathbf{z}}
        \gets\mathbf{w}$\;
    }

    \KwRet{$\widehat{\mathbf{z}}$}\;

    \caption{Recursive Evaluation of the Lifted Controller in Plaintext
    }
    \label{alg:itercontroleq_ptxt_carleman}
\end{algorithm}

\section{The Detailed Smolyak Algorithm}
\label{appendix:smolyak-detail}
Smolyak algorithm, which was first proposed at~\cite{smolyak1963}, is an optimizing method for approximating, integrating, or interpolating tensor product based high dimensional functions with reduced computational cost using sparse grids.
As in~\Cref{subsec:smolyak}, we rescale $\mathcal{D}$ to $[-1,1]^{m+n}$ and write $\mathbf{t}=(t_1,\ldots,t_{m+n}):=(\mathbf{x},\mathbf{y})$ for the rescaled variables.
Suppose we interpolate a function $f(\mathbf{t}) : [-1,1]^{m+n} \, \rightarrow \, \mathbb{R}$. In full tensor method, we use every combination of the basis for each variable for interpolation. When we use $k$ bases for each variable, then the number of multivariate bases is $k^{m+n}$.
On the other hand, when it comes to Smolyak method, we choose `important' bases, instead of using every combination of the basis. There are many
methods for appropriate basis selection, one of which is also known as Clenshaw-Curtis method~\cite{clenshaw1960method}.
In this method, it constructs Smolyak sparse grids using nested sets of points, as
\begin{equation*}
    S_0 = \{ 0 \}, ~ S_i = \left\{ \cos\left( \frac{j \pi}{2^i} \right) : 0 \leq j \leq 2^i  \right\}, \qquad i \geq 1.
\end{equation*}
For example, we can get that
\[
    S_1 = \{0, -1, 1\}, \quad S_2 = \left\{ 0, -1, 1, -\frac{1}{\sqrt{2}}, \frac{1}{\sqrt{2}} \right\}, \quad \cdots
\]
For convenience, we denote $S_i$ as $S_i = \{ \xi_{i,1}, \xi_{i,2}, \ldots, \xi_{i,|S_i|} \}$.
Then, we can easily know that the cardinality of each set is
\[
    |S_0| = 1, \qquad |S_i| = 2^{i} + 1, \quad i \geq 1,
\]
and $S_0 \subset S_1 \subset S_2 \subset \cdots$. Also, since the interpolation operator $U^{i}$ on $S_i$ defined below is exact for polynomials of degree less than $|S_i|$, we define the level of an exponent $p$ as $\lambda(p):=\min\{i : |S_i|>p\}$. By the selection of sparse grids, we can easily know that
\[
    \lambda(p) = \begin{cases}
        0 & (p=0) \\
        1 & (p = 1) \\
        \lceil \log_2(p) \rceil & (p \geq 2)
    \end{cases}, ~~~ p \in \mathbb{Z}_{\geq 0}.
\]
Then, for an appropriate constant $L$, we only use the monomials $\mathbf{x}^{\alpha}\mathbf{y}^{\beta}$ which satisfy $\sum_{i=1}^{m}\lambda(\alpha_i)+\sum_{j=1}^{n}\lambda(\beta_j) \leq L$, that is, the monomials in $\Gamma(L)$.
For interpolation of the function $f$, it makes tensor interpolation polynomial in each $S_{i_1} \times S_{i_2} \times \cdots \times S_{i_{m+n}},$ then combine them with appropriate coefficients. For a multi-index $\mathbf{i}=(i_1,\ldots,i_{m+n})\in\mathbb{Z}_{\geq 0}^{m+n}$, we can write this as
\begin{equation*}
    f \approx \mathcal{A}_L f := \sum_{|\mathbf{i}| \leq L} c_{\mathbf{i}} \cdot (U^{i_1} \otimes \cdots \otimes U^{i_{m+n}})f,
\end{equation*}
where $c_{\mathbf{i}} = (-1)^{L - |\mathbf{i}|} \binom{m+n-1}{L - |\mathbf{i}|}$, which vanishes unless $\max(0, L-m-n+1) \leq |\mathbf{i}| \leq L$. Here, $U^{i}g$ for a univariate function $g$ is defined as
\[
    (U^{i}g)(t) = \sum_{j = 1}^{|S_i|}g(\xi_{i, j})\ell_{i,j}(t),
\]
and $\ell_{i,j}$ is the Lagrange polynomial expressed as
\[
    \ell_{i,j}(t) = \prod_{\substack{k = 1 \\ k \neq j}}^{|S_i|} \frac{t - \xi_{i,k}}{\xi_{i,j} - \xi_{i,k}}.
\]
For generalized tensor product of $U^{i_1}, U^{i_2}, \ldots, U^{i_{m+n}}$, it is expressed as
\begin{align*}
    &[(U^{i_1} \, \otimes \, \cdots \, \otimes \, U^{i_{m+n}} )f](t_1, t_2, \cdots, t_{m+n}) \\
    =& \sum_{j_1 = 1}^{|S_{i_1}|} \cdots \sum_{j_{m+n} = 1}^{|S_{i_{m+n}}|}f(\xi_{i_1, j_1}, \ldots, \xi_{i_{m+n}, j_{m+n}}) \prod_{k = 1}^{m+n} \ell_{i_k, j_k}(t_k).
\end{align*}
Hence, we can interpolate the function $f$ with less dimension, since the interpolation grids become sparse.

It is valid for both monomial bases and Chebyshev bases, especially fitting for Chebyshev bases. (When the dimension is too big, the conditional number becomes an overhead for monomial bases.) There are several works which apply Smolyak Algorithm in interpolating function with reduction of the dimension of the basis~\cite{judd2014smolyak}.

\begin{remark}[Error for Using Sparse Basis]
\label{rem:smolyak_error}
When Smolyak algorithm is applied to construct a sparse basis for the interpolation,
an approximation error occurs relative to the original polynomial. There are several prior works which show that when the basis is selected using the Clenshaw-Curtis method, this error remains acceptable as $O(V^{-a} \cdot (\log V)^{ak} )$ for some constant $a, k>0$, where $V$ denotes the number of sparse grids. ~\cite{barthelmann2000smolyakerror, eggl2026sparseerror,nobile2008sparse}. In our case, we can express $V = |\Gamma(L)|$. In particular, for analytic function $f$, the error bound $E_{\mathsf{sparse}}$ between $f$ and a polynomial approximation using Clenshaw-Curtis method is given as
\[
    E_{\mathsf{sparse}} \leq C \cdot V^b \exp(-c \cdot V^{\nu_d}), \qquad \nu_d = \frac{\ln2}{d(1+\ln(2d))},
\]
where $b, c, C$ are constants depending on the function $f$, and $d$ is the number of variants, which value is $m+n$ in our case. Hence, when we take the Smolyak level $L$ large enough, we can sufficiently reduce the error $E_{\mathsf{sparse}}$ as $V = |\Gamma(L)|$ increases.
\end{remark}

\begin{remark}[Generalization for Anisotropic Smolyak Space]
\label{rem:cost-func-gen}
Several works consider using anisotropic Smolyak space~\cite{costfctngen2008, judd2014smolyak}, so that one can use weighted sum with some coefficients $w_1, \ldots, w_m, v_1, \ldots, v_n$, further optimizing the dimension of required basis.
So, we can consider using the following instead of $\Gamma(L)$ defined in \Cref{eq:gamma_L}:
\[
    \widetilde{{\Gamma}}(L) = \Bigl\{ \mathbf{x}^\alpha \mathbf{y}^\beta : \textstyle\sum_{i = 1}^m w_i \lambda(\alpha_i) + \sum_{i = 1}^n v_i \lambda(\beta_i) \leq L \Bigr\}.
\]
\end{remark}

\section{Homomorphic Controller Equation Evaluations}

\subsection{Tensor-Product Evaluation}\label{app:direct-evaluation}
A direct evaluation of the polynomial approximation explicitly constructs the state--input tensor products before applying the plaintext coefficients. We consider this approach under the same input packing as our circuit: the approximate lifted controller state is supplied in layout $\mathcal R$, and the lifted controller input satisfies $\mathsf{ct}_{\mathbf v}[s]=\mathbf v_k[s\bmod q]$. The tensor-product basis is stored in $q$ blocks of length $P$, with each block corresponding to one lifted input component.

First, we transform the periodic input packing into a ciphertext $\mathsf{ct}_{\mathbf v}^{\mathrm{rep}}$ satisfying
\[
 \mathsf{ct}_{\mathbf v}^{\mathrm{rep}}[rP+j]
 =
 \begin{cases}
 \mathbf v_k[r], & r<q,\ j<p,\\
 0, & \text{otherwise},
 \end{cases}
\]
for $0\le r<S/P$ and $0\le j<P$. As in the PCMV construction, this transformation uses $q$ plaintext coefficient vectors and can be evaluated with $\beta(q)$ rotations and $q$ plaintext--ciphertext multiplications. A single ciphertext--ciphertext multiplication then generates the packed tensor-product basis:
\begin{equation*}
 \mathsf{ct}_{\mathrm{tensor}}
 =\mathsf{ct}_{\mathbf z}\odot
 \mathsf{ct}_{\mathbf v}^{\mathrm{rep}},
\end{equation*}
where
\[
 \mathsf{ct}_{\mathrm{tensor}}[rP+j]
 =\widehat{\mathbf z}_k[j]\mathbf v_k[r],
 \qquad r<q,\ j<p,
\]
and all remaining slots are zero. We choose a power-of-two slot count satisfying
\begin{equation}\label{eq:direct-capacity}
 S\ge\max\left\{
 P^2,\;
 2^{\lceil\log_2(Pq)\rceil},\;
 (q-1)P+p+q-1
 \right\}.
\end{equation}
This condition accommodates the tensor-product basis and layout $\mathcal R$, and prevents the required input accesses from wrapping around the slot boundary.

For each output coordinate $i$, define a plaintext coefficient vector $\mathbf c_i$ by
\[
 \mathbf c_i[rP+j]=\mathbf C_i[j,r],
 \qquad r<q,\ j<p,
\]
with zeros elsewhere. Starting from $\mathsf{ct}_i=\mathbf c_i\odot\mathsf{ct}_{\mathrm{tensor}}$, we sum the tensor-product terms through
\[
 \mathsf{ct}_i\leftarrow
 \mathsf{ct}_i+\operatorname{Rot}(\mathsf{ct}_i;2^\ell),
 \qquad
 \ell=0,\ldots,L+\lceil\log_2q\rceil-1.
\]
After this summation, slot zero contains
\[
 \sum_{r=0}^{q-1}\sum_{j=0}^{p-1}
 \mathbf C_i[j,r]\widehat{\mathbf z}_k[j]\mathbf v_k[r]
 =\widehat{\mathbf z}_{k+1}[i].
\]
Evaluating these inner products independently for all $p$ output coordinates requires $p$ plaintext--ciphertext multiplications and $p(L+\lceil\log_2q\rceil)$ rotations.

To restore layout $\mathcal R$, we move each output coordinate from slot zero to slot $i$ and retain it using a plaintext mask:
\[
 \mathsf{ct}_{\mathrm{gather}}
 =\sum_{i=0}^{p-1}
 \mathbf e_i\odot
 \operatorname{Rot}(\mathsf{ct}_i;-i).
\]
This step requires $p$ plaintext--ciphertext multiplications and $p-1$ rotations. After rescaling, we replicate the first block across the ciphertext using $H$ additional rotations, as in the row-block construction.

The resulting direct baseline uses one ciphertext--ciphertext multiplication, $q+2p$ plaintext--ciphertext multiplications, and
\begin{equation*}
 \mathsf{KS}_{\mathrm{direct}}
 =\beta(q)+p\bigl(L+\lceil\log_2q\rceil\bigr)+p+H
\end{equation*}
key-switching operations. This count includes $\beta(q)$ rotations for input rearrangement, one key switch for tensor-product multiplication, $p(L+\lceil\log_2q\rceil)$ rotations for the inner products, and $p-1+H$ rotations for output packing. In comparison, row-block evaluation requires
\[
 \mathsf{KS}_{\mathrm{row}}
 =\beta(q)+\beta(p)+L+H+1.
\]
Direct evaluation separately sums the tensor-product terms for each output coordinate. Our circuit instead incorporates the plaintext coefficients into the input transformation and computes all output coordinates through a shared blockwise multiplication and summation, avoiding these repeated inner-product reductions.

The direct baseline also consumes three state levels: one for tensor-product generation, one for coefficient multiplication, and one for output masking. Input rearrangement uses the additional level supplied with the fresh input ciphertext. 

The costs above explicitly account for both basis dimensions $p$ and $q$. When $p=\Theta(q)$ and $S$ is polynomial in $n=\max\{p,q\}$, this direct baseline requires $\Theta(n\log n)$ key-switching operations, whereas the row-block and alternating-layout circuits require $O(\sqrt n)$. Thus, relative to this explicit tensor-product construction, the proposed circuits reduce both the key-switching count and the state-level consumption.

\subsection{Construction of the Homomorphic Re-lifting Circuit}\label{app:relift-circuit}

We provide the detailed construction and cost analysis of
the homomorphic re-lifting circuit summarized in
\Cref{subsec:HE-relift}. The circuit reconstructs the selected
monomials from the original-state coordinates using
factor placement, shared BSGS evaluation, and a balanced
multiplication tree. Specifically, it evaluates
\[
 \widehat{\mathbf z}_k^{+}
 =\bbf{\Phi}_1\!\left(\mathbf P\widehat{\mathbf z}_k^{-}\right)
\]

\paragraph{Factor assignment.}
Let $\alpha_i\in\mathbb Z_{\ge0}^{m}$ denote the multi-index of lifted coordinate $i$, and define
\[
 \mathcal I_{\mathrm{high}}
 =\{i:|\alpha_i|\ge2\},
 \qquad
 d=\max_i|\alpha_i|,
 \qquad
 n_f=2^{\lceil\log_2d\rceil}.
\]
For each $i\in\mathcal I_{\mathrm{high}}$, fix a sequence
\[
 f_{i,1},\ldots,f_{i,n_f}\in\{0,1,\ldots,m\}
\]
such that coordinate index $j$ occurs exactly $\alpha_i[j]$ times, and the remaining entries are zero. Index zero represents the constant factor $1$. Such a sequence can be constructed by listing the coordinate indices with their prescribed multiplicities in a fixed order and padding with zeros. The chosen order is fixed before circuit evaluation and is not optimized during BSGS split selection.

Writing $\widehat{\mathbf x}_k=\mathbf P\widehat{\mathbf z}_k^{-}$ and defining
\[
 F_j(\widehat{\mathbf x}_k)
 =
 \begin{cases}
  1, & j=0,\\
  \widehat{\mathbf x}_k[j], & 1\le j\le m,
 \end{cases}
\]
we have
\[
 \prod_{s=1}^{n_f}F_{f_{i,s}}(\widehat{\mathbf x}_k)
 =\widehat{\mathbf x}_k^{\alpha_i}.
\]
Each factor position $s$ will be evaluated simultaneously for all higher-order output coordinates.

For each factor position $s$, we construct a ciphertext
$\mathbf U_s$ containing the assigned factor at every
higher-order output slot. These ciphertexts satisfy
\[
    \prod_{s=1}^{n_f}\mathbf U_s[i]
    =\widehat{\mathbf x}_k^{\alpha_i},
    \qquad |\alpha_i|\ge2.
\]
A balanced multiplication tree over
$\mathbf U_1,\ldots,\mathbf U_{n_f}$
reconstructs all higher-order monomials directly in
their required positions.

\paragraph{Constructing the gathers.}
Let $\mathbf c$ encrypt $\widehat{\mathbf z}_k^{-}$, and let $u_j$ be the slot containing $\widehat{\mathbf x}_k[j]$. Under the basis ordering specified by $\mathbf P$, the logical first-order slots satisfy $u_j=j$. We use the left-rotation convention
\[
 \operatorname{Rot}(\mathbf c;a)[i]
 =\mathbf c[i+a],
\]
with indices interpreted according to the ciphertext rotation cycle.

If $f_{i,s}=j\ne0$, the factor required at output slot $i$ is obtained with offset
\[
 a=u_j-i.
\]
For each factor position $s$, collect these offsets into $\mathcal K_s$ and define the plaintext masks
\[
 \mathbf w_{s,a}[i]
 =
 \begin{cases}
  1, & i\in\mathcal I_{\mathrm{high}},
       \ f_{i,s}\ne0,\ u_{f_{i,s}}-i=a,\\
  0, & \text{otherwise}.
 \end{cases}
\]
Offsets representing the same ciphertext rotation are combined according to the implementation's offset convention. Define the constant-factor plaintext by
\[
 \mathbf b_s[i]
 =
 \begin{cases}
  1, & i\in\mathcal I_{\mathrm{high}},\ f_{i,s}=0,\\
  0, & \text{otherwise}.
 \end{cases}
\]
The gather
\begin{equation}\label{eq:relift-gather}
 \mathbf U_s
 =\sum_{a\in\mathcal K_s}
   \mathbf w_{s,a}\odot\operatorname{Rot}(\mathbf c;a)
   +\mathbf b_s
\end{equation}
then satisfies
\[
 \mathbf U_s[i]
 =
 \begin{cases}
  F_{f_{i,s}}(\widehat{\mathbf x}_k),
     & i\in\mathcal I_{\mathrm{high}},\\
  0, & \text{otherwise}.
 \end{cases}
\]
In particular, every selected ciphertext entry is a first-order coordinate; no existing higher-order value contributes to the gather.

If the state packing contains repeated copies, the masks and constant plaintexts are extended to the corresponding output copies, using the associated first-order source copies. For example, shifting both source and target by the same copy stride leaves the required rotation offset unchanged. This produces the repeated output packing directly, without a separate replication step.

Public slot scaling can also be incorporated into the plaintexts. If source slot $u_j$ stores $\lambda_j\widehat{\mathbf x}_k[j]$ and target slot $i$ requires $\lambda_i\widehat{\mathbf x}_k^{\alpha_i}$, choose public factor weights $\eta_{i,s}$ satisfying
\[
 \prod_{s=1}^{n_f}\eta_{i,s}=\lambda_i.
\]
For a nonconstant factor $f_{i,s}=j$, replace the corresponding mask entry by $\eta_{i,s}/\lambda_j$; for a constant factor, replace the entry of $\mathbf b_s$ by $\eta_{i,s}$.

\paragraph{Shared BSGS evaluation.}
Since all gathers in~\Cref{eq:relift-gather} act on
the same ciphertext $\mathbf c$, a common BSGS split
allows their baby-step rotations to be reused.
Fix a baby-step size $n_1$.
For each offset $a$, use the prescribed offset representative to obtain a decomposition
\[
 a\equiv \gamma(a)+b(a),
\]
where the equivalence is modulo the ciphertext rotation cycle, $\gamma(a)$ is a giant-step offset, and $b(a)$ belongs to the common baby-step set. For example, a positive-direction decomposition uses
\[
 a=gn_1+b,
 \qquad 0\le b<n_1,
 \qquad \gamma(a)=gn_1.
\]
A negative-direction decomposition can be handled analogously. The same representative and decomposition rules must be used during split selection and circuit execution.

Precompute the baby ciphertexts
\[
 \mathbf B_b=\operatorname{Rot}(\mathbf c;b)
\]
once for all gathers. The zero-offset ciphertext is $\mathbf B_0=\mathbf c$. For each gather $s$ and giant-step offset $\gamma$, form
\[
 \mathbf V_{s,\gamma}
 =
 \sum_{\substack{a\in\mathcal K_s\\\gamma(a)=\gamma}}
 \operatorname{Rot}(\mathbf w_{s,a};-\gamma)
 \odot\mathbf B_{b(a)}.
\]
The rotations of plaintext masks are performed offline. The gather output is evaluated as
\begin{equation}\label{eq:relift-bsgs}
 \mathbf U_s
 =
 \sum_{\gamma}
 \operatorname{Rot}(\mathbf V_{s,\gamma};\gamma)
 +\mathbf b_s.
\end{equation}
Correctness follows from
\[
\begin{aligned}
 &\operatorname{Rot}\!\left(
   \operatorname{Rot}(\mathbf w_{s,a};-\gamma)
   \odot\operatorname{Rot}(\mathbf c;b);
   \gamma
 \right)\\
 &\hspace{2em}
 =\mathbf w_{s,a}\odot
   \operatorname{Rot}(\mathbf c;b+\gamma).
\end{aligned}
\]
Thus, \Cref{eq:relift-bsgs} evaluates the required masked gather while reusing the same baby ciphertexts across all factor positions. The accumulated linear output is rescaled once, and $\mathbf b_s$ is added at the matching level and scale.

\paragraph{Product tree and preserved coordinates.}
The factor ciphertexts are multiplied using a balanced binary tree:
\[
 \mathbf V_s^{(0)}=\mathbf U_s,
 \qquad 1\le s\le n_f,
\]
and
\[
 \mathbf V_t^{(\ell+1)}
 =\mathbf V_{2t-1}^{(\ell)}
  \odot\mathbf V_{2t}^{(\ell)},
 \qquad
 1\le t\le\frac{n_f}{2^{\ell+1}},
\]
for $\ell=0,\ldots,\log_2n_f-1$. Each multiplication is followed by the required key switch and rescaling. The final product $\mathbf V_{\mathrm{high}}$ satisfies
\[
 \mathbf V_{\mathrm{high}}[i]
 =\widehat{\mathbf x}_k^{\alpha_i},
 \qquad i\in\mathcal I_{\mathrm{high}},
\]
with the prescribed scaling when applicable. Its other slots are zero.

Let $\mathbf M_{\mathrm{low}}$ select the constant and first-order slots, including their copies in the chosen packing. In parallel with the gathers, compute
\[
 \mathbf V_{\mathrm{low}}
 =\mathbf M_{\mathrm{low}}\odot\mathbf c
\]
and rescale. After matching its level and scale to those of $\mathbf V_{\mathrm{high}}$, the output is
\[
 \mathbf c^{+}
 =\mathbf V_{\mathrm{high}}+\mathbf V_{\mathrm{low}}.
\]
It encodes $\bbf{\Phi}_1(\mathbf P\widehat{\mathbf z}_k^{-})$ in the prescribed packing. Since the gather outputs are already restricted to the higher-order slots, no mask is required after the product tree.

\paragraph{Split selection and cost.}
For a fixed split, let
\[
 \Gamma_s
 =\{\gamma(a):a\in\mathcal K_s\},
 \qquad
 g_s=|\Gamma_s\setminus\{0\}|.
\]
Generating the full common baby-step set requires $n_1-1$ rotations, while the gathers require $\sum_s g_s$ giant-step rotations. The product tree contains $n_f-1$ ciphertext--ciphertext multiplications, each contributing one key switch. Hence,
\[
 \mathsf{KS}_{\mathrm{relift}}
 =(n_1-1)+\sum_{s=1}^{n_f}g_s+(n_f-1).
\]
The offline procedure enumerates the permitted BSGS splits, computes their giant-step sets using the actual slot configuration and offset convention, and selects a split minimizing this expression. If multiple rotation directions are supported, each is evaluated in the same way. The factor assignment remains fixed throughout this search.

For comparison, evaluating the gathers independently with baby-step sizes $n_{1,s}$ gives
\[
 \mathsf{KS}_{\mathrm{separate}}
 =\sum_{s=1}^{n_f}
   \bigl(n_{1,s}-1+g_s(n_{1,s};S)\bigr)
   +(n_f-1).
\]
At a common split $n_{1,s}=n_1$, sharing saves exactly
\[
 (n_f-1)(n_1-1)
\]
baby-step rotations relative to generating the full baby-step set independently for every gather. When each scheme selects its own split, their costs are compared after the respective offline searches.

Finally, the gathers consume one level, and the product tree consumes
\[
 \log_2n_f=\lceil\log_2d\rceil
\]
levels. The preserved-coordinate branch is evaluated in parallel and does not increase this depth. Therefore,
\[
 D_{\mathrm{relift}}=1+\lceil\log_2d\rceil.
\]
The ciphertext--ciphertext multiplication depth is minimal for constructing a degree-$d$ monomial from first-order coordinates, since multiplication depth $\ell$ can produce degree at most $2^\ell$.

\subsection{Diagonal-wise Evaluation}\label{sec:he-diag}
Diagonal-wise evaluation reduces the state depth to one by accumulating contributions across ciphertexts, avoiding the masking step used in the row-block and alternating-layout constructions. This reduction comes at the expense of additional ciphertext--ciphertext multiplications. Unlike the block-based constructions, this method does not require $S\ge P^2$; instead, we choose a power-of-two slot count satisfying $S\ge 2p+q$.

Define the cyclic diagonals of $\mathbf A(\mathbf v_k)$ by
\[
 \mathbf d_j[i]
 =\mathbf A(\mathbf v_k)[i,(i+j)\bmod p],
 \qquad 0\le i,j<p.
\]
The controller update admits the representation
\begin{equation}\label{eq:he-diags}
 \widehat{\mathbf z}_{k+1}
 =\sum_{j=0}^{p-1}
   \mathbf d_j\odot
   \operatorname{Rot}_p(\widehat{\mathbf z}_k;j),
\end{equation}
where $\operatorname{Rot}_p$ denotes cyclic rotation of a length-$p$ vector. Each term contributes directly to the final position of each output coordinate, eliminating the need for subsequent gathering.

We store two consecutive copies of $\widehat{\mathbf z}_k$ in slots $0,\ldots,2p-1$, with zeros elsewhere. This duplication implements the required length-$p$ rotations using ordinary ciphertext rotations on the relevant slot windows. Choose an integer BSGS split $1\le B\le p$ and let $G=\lceil p/B\rceil$. For each $0\le g<G$ and $0\le b<B$ satisfying $gB+b<p$, we apply a plaintext linear transformation to the encrypted lifted controller input $\mathbf v_k$ to generate a coefficient ciphertext satisfying
\[
 \ct_{\mathbf E_{g,b}}[gB+i]
 =\mathbf A(\mathbf v_k)[i,(i+gB+b)\bmod p],
 \qquad 0\le i<p,
\]
with zeros outside the window $[gB,gB+p)$. These transformations use the same periodic input packing as the row-block construction, with plaintext coefficients chosen for the required output positions. The condition $S\ge 2p+q$ provides sufficient space for the output windows and the required input rotations.

As in the row-block construction, the fresh input ciphertext is supplied one level above the retained state. Generating the coefficient ciphertexts therefore consumes an input level without consuming a level of the retained state. The circuit then evaluates
\begin{align*}
 \ct_g
 &=\sum_{\substack{0\le b<B\\gB+b<p}}
   \ct_{\mathbf E_{g,b}}\odot
   \operatorname{Rot}(\ct_{\mathbf z};b),
\\
 \ct_{\mathrm{next}}
 &=\sum_{g=0}^{G-1}
   \operatorname{Rot}(\ct_g;gB).
\end{align*}
Products within each baby-step group are accumulated before applying a single key switch to the group result, prior to its giant-step rotation. Rescaling is deferred until after the giant-step sum.

To verify the output arrangement, consider slot $gB+i$ of a product in group $g$. The duplicated state packing gives
\[
 \operatorname{Rot}(\ct_{\mathbf z};b)[gB+i]
 =\widehat{\mathbf z}_k[(i+gB+b)\bmod p].
\]
Multiplication by $\ct_{\mathbf E_{g,b}}$ therefore produces the corresponding term of \Cref{eq:he-diags}. The subsequent rotation by $gB$ moves this contribution to slot $i$. Since each coefficient ciphertext is supported only on $[gB,gB+p)$, every rotated group is supported on slots $0,\ldots,p-1$. Thus, after summing the groups and rescaling, $\ct_{\mathrm{next}}$ contains $\widehat{\mathbf z}_{k+1}$ in these slots and zeros elsewhere. We restore the duplicated state packing by
\[
 \ct_{\mathrm{next}}
 \leftarrow
 \ct_{\mathrm{next}}
 +\operatorname{Rot}(\ct_{\mathrm{next}};-p).
\]

\paragraph{Evaluation cost.}
When coefficient generation uses shared direct rotations of the input ciphertext, all coefficient ciphertexts reuse the same $q-1$ input rotations. For a fixed BSGS split, the remaining computation requires $B-1$ baby-step rotations, $G-1$ giant-step rotations, $G$ key switches for the accumulated ciphertext products, and one rotation to restore the duplicated state packing. Consequently,
\[
 \begin{aligned}
 \sigma(p)
 &=\min_{\substack{B\in\mathbb Z\\1\le B\le p}}
   \left(B+2\left\lceil\frac pB\right\rceil-1\right),\\
 \mathsf{KS}_{\mathrm{diag}}
 &=q-1+\sigma(p).
 \end{aligned}
\]
The circuit uses $p$ ciphertext--ciphertext multiplications and up to $pq$ plaintext--ciphertext multiplications per update. All state-dependent products are accumulated before a single rescaling, so the retained state consumes one level. Diagonal-wise evaluation therefore offers lower state depth and a smaller slot requirement at the expense of additional multiplications, making it useful when the available level budget or slot capacity is limited.

\subsection{Detailed Construction of Alternating-Layout Evaluation}
\label{app:alternating-layout}

We provide the detailed construction of the two layout
transitions summarized in \Cref{sec:he-alt}.

\paragraph{From $\mathcal R$ to $\mathcal T$.}
Starting from layout $\mathcal R$, we generate the PCMV
output in row-major order and perform the multiplication
and intra-block summation described in
\Cref{sec:he-row}.
The updated coordinate
$\widehat{\mathbf z}_{k+1}[i]$ is then located at
slot $iP$.

Instead of gathering these coordinates into the first
block, we retain them at their current positions by
multiplying with the plaintext mask
\[
    \mathbf m=\sum_{i=0}^{p-1}\mathbf e_{iP}
\]
and rescaling. Here, $\mathbf e_{iP}$ selects slot
$iP$. We then replicate each retained coordinate
within its block using the rotations given in
\Cref{sec:he-alt}.

Each of the first $p$ blocks now contains $P$ copies
of the corresponding coordinate
$\widehat{\mathbf z}_{k+1}[i]$, while the remaining
blocks contain zeros. The resulting ciphertext is
therefore in layout $\mathcal T$.

\paragraph{From $\mathcal T$ to $\mathcal R$.}
Starting from layout $\mathcal T$, we modify the
plaintext coefficient vectors in the PCMV to generate
its output in column-major order, as specified in
\Cref{sec:he-alt}, with zeros in all remaining slots.
This changes only the plaintext coefficients and
preserves the PCMV evaluation cost.

Since block $j$ of the state ciphertext contains
copies of $\widehat{\mathbf z}_k[j]$, a single
ciphertext--ciphertext multiplication places
$\mathbf A(\mathbf v_k)[i,j]\widehat{\mathbf z}_k[j]$
in slot $jP+i$.

After rescaling, we accumulate contributions across
blocks using the rotations in \Cref{sec:he-alt}.
These rotations preserve the position within each
block. Consequently, slot $i$ of every block contains
\[
    \sum_{j=0}^{p-1}
    \mathbf A(\mathbf v_k)[i,j]
    \widehat{\mathbf z}_k[j]
    =\widehat{\mathbf z}_{k+1}[i],
    \qquad 0\le i<p,
\]
while the padded positions remain zero.
The output is therefore already in layout $\mathcal R$,
without masking or gathering.

\section{Simulation Details} \label{appendix:simulsetup}
\subsection{IPP}
The equation is defined as~\cite{benchmarkinvpendulum}
\[
\begin{aligned}
    q_{k+1} &= q_k + \Delta t \cdot p_k, \\
    p_{k+1} &= p_k + \Delta t \cdot \sin q_k
                   + \Delta t \cdot u_k,
\end{aligned}
\qquad y_k = q_k,
\]
where $q(t)$, $p(t)$, $u(t)$, $y(t)$ denote the angle of the pendulum, normalized angular velocity, normalized plant input,
and controller input, respectively. Writing the given equation as $\mathbf{x}_k = (q_k, p_k)^{\mathsf{T}}$,
\begin{align*}
    &\mathbf{x}_{k+1} = \begin{pmatrix}
        q_k + \Delta t \cdot p_k \\
        p_k + \Delta t \cdot \sin q_k
    \end{pmatrix} + \begin{pmatrix}
        0 \\
        \Delta t
    \end{pmatrix} u_k = f(\mathbf{x}_k) + \mathbf{g} \cdot u_k, \\
    &y_k = \begin{pmatrix}
        1 & 0
    \end{pmatrix} \cdot \mathbf{x}_k.
\end{align*}

\subsection{QTS}
The state $\mathbf{x} = (h_1, h_2, h_3, h_4)$ and the input $\mathbf{y} = (v_1, v_2)$ are given, and the desired sampling time is up to $100\mathrm{ms}$. The plant equation is defined as~\cite{QuadTank}
\begin{align*}
    &\dot{h}_1 = -\frac{a_1}{A_1}\sqrt{2gh_1} + \frac{a_3}{A_1}\sqrt{2gh_3} + \frac{\gamma_1 k_1}{A_1}v_1, \\&
    \dot{h}_2 = -\frac{a_2}{A_2}\sqrt{2gh_2} + \frac{a_4}{A_2}\sqrt{2gh_4} + \frac{\gamma_2 k_2}{A_2}v_2, \\&
    \dot{h}_3 = -\frac{a_3}{A_3}\sqrt{2gh_3}  + \frac{(1-\gamma_2) k_2}{A_3}v_2, \\&
    \dot{h}_4 = -\frac{a_4}{A_4}\sqrt{2gh_4} + \frac{(1-\gamma_1) k_1}{A_4}v_1.
\end{align*}
For our benchmark, we apply the discretized control equation for QTS which was proposed by Huang et al.~\cite{huang2017fourtank}, assuming a common cross-sectional area and a fixed reference water level. We write the controller state and the controller input as
\[
\mathbf{x}_k =
\begin{pmatrix}
    \mathbf{z}_k^{\mathsf T} & \mathbf{d}_k^{\mathsf T} & \mathbf{s}_k^{\mathsf T}
\end{pmatrix}^{\mathsf T} \in \mathbb{R}^{12},~~\mathbf{y}_k \in \mathbb{R}^4,
\]
where $\mathbf{z}_k$ denotes the prediction rate of the water level of four tanks, and $\mathbf{d}_k, \mathbf{s}_k$ denote the
internal state of disturbance. $\mathbf{y}_k$ denotes the measured water level, and $\mathbf{u}_k \in \mathbb{R}^2$ denotes
the flow rate of the pump. We define a nonlinear function $H : \mathbb{R}^4 \rightarrow \mathbb{R}^4$ as
\[
    H(z) = \frac{T_s}{S}\begin{pmatrix}
        -a_1 \sqrt{2gz_1} + a_3 \sqrt{2gz_3} \\
        -a_2 \sqrt{2gz_2} + a_4 \sqrt{2gz_4} \\
        -a_3 \sqrt{2gz_3} \\
        -a_4 \sqrt{2gz_4}
    \end{pmatrix},
\]
and we write the controller output equation as
\begin{equation} \label{eq:quadtank_output}
    \mathbf{u}_k = \begin{pmatrix}
        \frac{S}{T_s \gamma_a}\{F_1(r_1 - \mathbf{z}_k[1]) - \mathbf{d}_k[1] - H(\mathbf{z}_k)[1] \} \\
        \frac{S}{T_s \gamma_b}\{F_2(r_2 - \mathbf{z}_k[2]) - \mathbf{d}_k[2] - H(\mathbf{z}_k)[2] \}
    \end{pmatrix}.
\end{equation}
When we write the right-hand side of \Cref{eq:quadtank_output} as $\kappa(\mathbf{z}_k, \mathbf{d}_k)$, we can write the recursive controller equation as
\begin{equation*}
    \mathbf{x}_{k+1} = \begin{pmatrix}
        (\mathbf{I}_4 - \mathbf{L_x}) \cdot \mathbf{z}_k + \mathbf{d}_k + H(\mathbf{z}_k) + \mathbf{M} \cdot \kappa(\mathbf{z}_k, \mathbf{d_k}) \\
        \mathbf{d}_k + \mathbf{s}_k - \mathbf{L_d}\mathbf{z}_k \\
        \mathbf{s}_k - \mathbf{L_s}\mathbf{z}_k
    \end{pmatrix} + \begin{pmatrix}
        \mathbf{L_x} \\
        \mathbf{L_d} \\
        \mathbf{L_s}
    \end{pmatrix} \cdot \mathbf{y}_k,
\end{equation*}
where $\mathbf{M} \in \mathbb{R}^{4 \times 2}$ and $\mathbf{L}_\mathbf{x}, \mathbf{L}_{\mathbf{d}}, \mathbf{L}_{\mathbf{s}} \in \mathbb{R}^{4 \times 4}$ are defined as
\[
    \mathbf{M} = \frac{T_s}{S} \begin{pmatrix}
        \gamma_a & 0 & 0 & 1-\gamma_a \\
        0 & \gamma_b & 1-\gamma_b & 0
    \end{pmatrix}^{\mathsf T}
\]
and
\begin{align*}
    &\mathbf{L}_\mathbf{x} = \ell_\mathbf{x} \mathbf{I}_4, \quad \mathbf{L}_\mathbf{d} = \ell_\mathbf{d} \mathbf{I}_4,
    \quad \mathbf{L}_\mathbf{s} = \ell_\mathbf{s} \mathbf{I}_4
\end{align*}
for
\begin{align*}
    &\ell_{\mathbf{x}}= \sum_{j = 1}^3 \alpha_j, \quad \ell_{\mathbf{d}}= \sum_{1 \leq i < j \leq 3} \alpha_i \alpha_j, \quad \ell_{\mathbf{s}}= \prod_{j = 1}^3 \alpha_j.
\end{align*}
Here, we use the values of the parameters as shown in ~\Cref{tab:QTSbenchmark}, so we get that
\[
    \mathbf{M} = \begin{pmatrix}
        \frac{5}{6} & 0 & 0 & \frac{5}{6} \\
        0 & 1 & \frac{2}{3} & 0
    \end{pmatrix}^{\mathsf T}
\]
and
\begin{align*}
    \ell_{\mathbf{x}} = 0.0239, \quad \ell_{\mathbf{d}}= 1.8303 \times 10^{-4}, \quad \ell_{\mathbf{s}} = 4.44465 \times 10^{-7}.
\end{align*}

\begin{table}[!ht]
    \ADLinactivate
    \centering
    \caption{QTS Controller Parameters}
    \label{tab:QTSbenchmark}

    \small
    \setlength{\tabcolsep}{5pt}
    \renewcommand{\arraystretch}{1.3}

    \begin{tabularx}{\linewidth}{
        @{}
        >{\raggedright\arraybackslash}p{0.21\linewidth}
        >{\raggedright\arraybackslash}p{0.22\linewidth}
        >{\raggedright\arraybackslash}X
        @{}
    }
        \toprule
        \textbf{Parameters}
        & \textbf{Values}
        & \textbf{Meanings} \\
        \midrule

        \(T_s\)
        & \(100\,\mathrm{ms}\)
        & Sampling Time \\

        \(S\)
        & \(0.06\,\mathrm{m}^{2}\)
        & Cross-sectional area of four tanks \\

        \(\begin{pmatrix}
            a_1 \\
            a_2 \\
            a_3 \\
            a_4
        \end{pmatrix}\)
        & \(\begin{pmatrix}
            1.31 \\
            1.51 \\
            0.927 \\
            0.882
        \end{pmatrix} \mathrm{cm}^2\)
        & Discharge Area of each tanks \\

        \(\gamma_a,\gamma_b\)
        & \(0.5,~0.6\)
        & Fraction of the flow from pump \(a\) directed to tank 1, Fraction of the flow from pump \(b\) directed to tank 2, respectively. Chosen from the range of \(\gamma_a +\gamma_b > 1\). \\

        \(g\)
        & \(9.81\,\mathrm{m/s}^{2}\)
        & Gravitational acceleration \\

        \(F_1,F_2\)
        & \(0.067\) each
        & Discrete-time tracking feedback gains for the two lower tanks \\

        \(\alpha_1,\alpha_2,\alpha_3\)
        & \((0.0051,\allowbreak 0.0083,\allowbreak 0.0105)\)
        & Discrete-time complementary eigenvalues \\

        \(\mathbf{r} = (r_1, r_2)\)
        & \((0.65,0.66) \mathrm{m}\)
        & Constant tank-level setpoints \\

        \(\mathbf{z}_0\)
        & \(\begin{pmatrix}
            0.65 \\
            0.66 \\
            0.1354 \\
            0.6572
        \end{pmatrix} \mathrm{m}\)
        & Initial predicted tank levels \\

        \(\mathbf{d}_0\)
        & \((0,0,0,0) \mathrm{m}\)
        & Initial disturbance states \\

        \(\mathbf{s}_0\)
        & \((0,0,0,0) \mathrm{m}\)
        & 	Initial disturbance increment state \\

        \bottomrule
    \end{tabularx}
\end{table}

\paragraph{Smolyak basis selection.}
We approximate the controller dynamics using a degree-four Taylor polynomial. For the twelve controller-state coordinates, the full monomial basis of total degree at most four contains $\binom{16}{4}=1820$ observables. The level-two Smolyak construction reduces this number to $313$. We retain this index set without additional monomial restrictions or pruning. The resulting reduction in the lifted dimension lowers the storage and computation required for encrypted evaluation.

\paragraph{Observer-coordinate transformation.}
Before constructing the monomial observables, we transform the observer-state coordinates using a real Schur decomposition. Let $\mathbf J_o$ denote the controller Jacobian block associated with $(z_3,z_4,d_3,d_4,s_3,s_4)$ at the equilibrium, and write
\[
    \mathbf J_o=\mathbf Q\mathbf U\mathbf Q^{\mathsf T},
    \qquad
    \mathbf Q^{\mathsf T}\mathbf Q=\mathbf I.
\]
We use $\mathbf Q$ on this observer block and the identity on the remaining coordinates to form a block-diagonal matrix $\mathbf T$. The transformed coordinates are
\[
    \boldsymbol\xi
    =\mathbf T^{-1}(\mathbf x-\mathbf x^\star),
\]
and the corresponding controller dynamics are
\[
    \boldsymbol\xi_{k+1}
    =
    \mathbf T^{-1}
    \left(
        \mathbf f(\mathbf x^\star+\mathbf T\boldsymbol\xi_k,\mathbf y_k)
        -\mathbf x^\star
    \right).
\]
The lifting basis consists of monomials of $\boldsymbol\xi$. The coefficient matrices and output map are constructed in these coordinates, while the plant-supplied lifted measurement input is unchanged. Recursive evaluation and re-lifting operate directly in the transformed coordinates, without a separate coordinate transformation at each update.

This transformation preserves the exact controller when its dynamics and output map are transformed consistently. The finite lifted approximation and its error bounds, however, depend on the chosen coordinates. In the original observer coordinates, $\rho(\mathbf J_o)\approx0.9948$, whereas $\rho(|\mathbf J_o|)\approx1.0076$. In Schur coordinates, $\rho(|\mathbf U|)\approx0.9966$. Thus, the transformation improves the absolute-value bounds used in the consistency-error analysis. These local spectral quantities alone do not establish the regional period condition.

\paragraph{Effect on the re-lifting bound.}
\Cref{tab:qts-coordinate-effect} compares the regional bounds obtained with and without the observer-coordinate transformation, using the same Smolyak index set. Without the transformation, the analysis yields no admissible positive re-lifting period, even when the assumed HE error is reduced to negligible levels. The limitation is dominated by the approximation-residual bound rather than numerical precision.

The operating region is particularly narrow in several observer disturbance coordinates. Their updates contain larger terms that cancel in the exact dynamics, but componentwise absolute-value bounds discard this cancellation. Expanding higher-order monomials amplifies this conservatism. The coordinate transformation substantially improves the resulting bounds and permits a positive re-lifting period.

\begin{table}[t]
\centering
\caption{Effect of the observer-coordinate transformation on QTS period selection. Both configurations use the level-two Smolyak basis with $p=313$. Bounds are evaluated over the prescribed operating region under the stated numerical-error assumptions. A period of zero denotes that no positive period satisfies the sufficient condition.}
\label{tab:qts-coordinate-effect}
\begin{tabular}{lcc}
\toprule
 & Smolyak only & Smolyak + Schur \\
\midrule
Propagation bound $g$
 & $18.95$ & $1.0009$ \\
Residual bound $b$
 & $4.05\times10^{15}$ & $8.5\times10^3$ \\
Admissible budget $d_{\max}$
 & --- & $1.0\times10^5$ \\
$T^\star$, $\eta_{\mathsf{HE}}=4.2\times10^{-6}$
 & $0$ & $12$ \\
$T^\star$, $\eta_{\mathsf{HE}}\to0$
 & $0$ & $15$ \\
\bottomrule
\end{tabular}
\end{table}

The bounds and admissible budgets must be interpreted in their corresponding weighted norms. They characterize the sufficient condition used here, rather than the necessity of the transformation for closed-loop operation.

\paragraph{Effect on homomorphic evaluation.}
The transformation increases the number of nonzero coefficients from $16\,355$ to $146\,338$. Nevertheless, both configurations use the same $625$ in-block diagonal offsets in the block-diagonal evaluation circuit. Consequently, the planned rotation and plaintext-multiplication counts remain unchanged. The transformation therefore improves the period bound without increasing these online operation counts.

\paragraph{Numerical error measurement.}
We measure local numerical errors by comparing each decoded HE result with the corresponding double-precision computation applied to the same decoded inputs. These errors are measured in normalized-slot units and are distinct from differences between independently simulated closed-loop trajectories. A normalized-slot budget $\eta_{\mathsf{HE}}$ corresponds to the coordinatewise bound $|\varepsilon_k[\alpha]|\le\eta_{\mathsf{HE}}S_\alpha$ in the analysis coordinates.

\paragraph{Re-lifting period selection.}
We apply~\Cref{prop:relift,cor:relift-period} to the level-two Smolyak basis in Schur coordinates. For the assumed update-error budget $\eta_{\mathsf{HE}}=3.10\times10^{-6}$, the calculation gives
\[
    g=1.00146,\quad
    b=935.85,\quad
    \varepsilon_R=7.98,\quad
    d_{\max}=12799.5.
\]
Using the unrounded constants, we obtain
\[
    F(13)\approx12281.3
    \le d_{\max}
    <F(14)\approx13235.1.
\]
Thus, the bound permits $T^\star=13$, and we use $T_{\mathsf{rlft}}=10$. Constants are rounded for presentation.

The Perron-vector regularization and slot scales are selected separately for each assumed numerical-error budget. Consequently, the resulting weights, propagation bounds, residual bounds, and admissible budgets must be used together. With numerical errors reduced to a negligible level, the corresponding calculation permits $T^\star=15$, indicating that the approximation residual continues to limit the period even when HE errors are negligible. These results are conditional on the stated regional, update-error, and reconstruction-error bounds; no failure probability is inferred from the measured maxima.

\subsection{Key-Switching Cost Comparison}
\label{app:ks-comparison}

\Cref{tab:ks-comparison} compares key-switching counts for the two benchmarks. Counts include controller-state updates, output evaluation, and re-lifting, but exclude key switches internal to bootstrapping. Both approaches use the same lifted bases. The tensor-product implementation requires bootstrapping at every iteration, whereas the proposed implementation incorporates the state-side linear transformation into scheduled bootstrapping.

\begin{table}[t]
\centering
\setlength{\tabcolsep}{3pt}
\caption{Key-switching counts outside bootstrapping. A dash denotes a round type that does not occur. IPP round-specific counts for the proposed circuit are derived from its operation count; the average is measured.}
\label{tab:ks-comparison}
\begin{tabular}{ccrrrr}
\toprule
 & & \multicolumn{2}{c}{IPP}
 & \multicolumn{2}{c}{QTS} \\
\cmidrule(lr){3-4}\cmidrule(lr){5-6}
BTS & Re-lifting & Ours & Tensor & Ours & Tensor \\
\midrule
No  & No  & 17 & --- & 56  & --- \\
Yes & No  & 11 & 202 & 16  & 5043 \\
No  & Yes & --- & --- & 122 & --- \\
Yes & Yes & --- & --- & 82  & 5109 \\
\midrule
\multicolumn{2}{l}{Average KS}
 & 14 & 202 & 42.6 & 5049.6 \\
\multicolumn{2}{l}{BTS/iteration}
 & 0.5 & 1.0 & 0.6 & 1.2 \\
\bottomrule
\end{tabular}
\end{table}

\paragraph{Proposed evaluation.}
Without bootstrapping or re-lifting, the circuit uses BSGS rotations for the block-diagonal transformation, one key switch associated with ciphertext multiplication, and block-summation rotations. The counts are
\[
\begin{aligned}
    \mathsf{KS}_{\mathsf{IPP}}&=11+1+5=17,\\
    \mathsf{KS}_{\mathsf{QTS}}&=(20+29)+1+6=56.
\end{aligned}
\]
At scheduled bootstrap points, the block-diagonal transformation is incorporated into StC, eliminating its separate BSGS rotations. Extracting the controller output then requires additional intra-block summation, giving
\[
\begin{aligned}
    \mathsf{KS}_{\mathsf{IPP,boot}}&=1+5+5=11,\\
    \mathsf{KS}_{\mathsf{QTS,boot}}&=1+6+9=16.
\end{aligned}
\]
For QTS, re-lifting adds $66$ key switches to either round type.

\paragraph{Direct tensor-product evaluation.}
Let $B_{\mathsf{blk}}$ denote the number of packing blocks. Before output evaluation and re-lifting, the direct implementation uses
\[
\begin{aligned}
    \mathsf{KS}_{\mathsf{tensor}}
    ={}&\beta(q)+1
    +p\bigl(L+\lceil\log_2q\rceil\bigr)\\
    &+(p-1)+\log_2 B_{\mathsf{blk}}.
\end{aligned}
\]
For IPP, this gives
\[
    3+1+21(5+3)+20+5=197.
\]
Output evaluation adds five key switches, giving $202$ per iteration. For QTS, the corresponding count is
\[
    11+1+313(9+6)+312+6=5025.
\]
Output evaluation adds $18$, giving $5043$ before re-lifting. The repeated inner-product reductions contribute $168$ and $4695$ key switches for IPP and QTS, respectively, accounting for most of the direct evaluation cost.

Averaged over all iterations, the proposed and tensor-product implementations use $14$ versus $202$ key switches for IPP and $42.6$ versus $5049.6$ for QTS. These correspond to reductions of $14.4\times$ and $118.5\times$. The bootstrapping counts are reported separately because their internal key-switching operations are excluded from this comparison.

\subsection{Closed-Loop Responses}\label{app:closed-loop-responses}
\begin{figure*}[!t]
    \centering
    \begin{minipage}[t]{0.48\textwidth}
        \centering
        \vspace{0pt}
        \includegraphics[width=\linewidth]{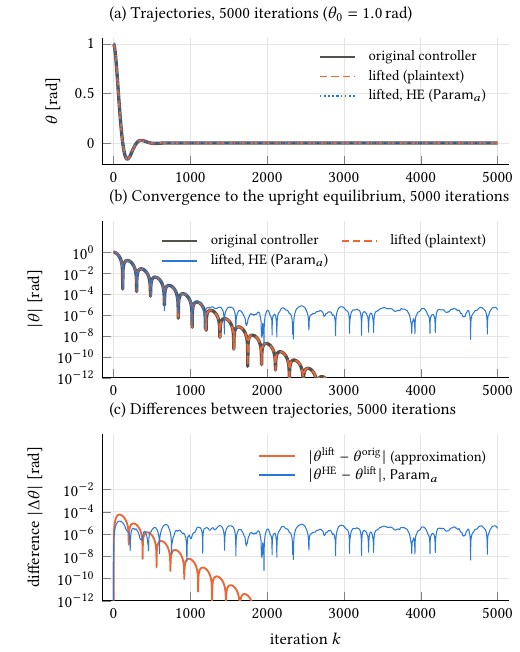}
        \caption{IPP closed-loop responses from $\theta_0=1.0$\,rad over $5000$ iterations. (a) Angle trajectories. (b) Absolute angle approaching the upright equilibrium. (c) Trajectory differences due to lifting approximation and homomorphic evaluation.}
        \label{fig:ipp-convergence}
    \end{minipage}
    \hfill
    \begin{minipage}[t]{0.48\textwidth}
        \centering
        \vspace{0pt}
        \includegraphics[width=\linewidth]{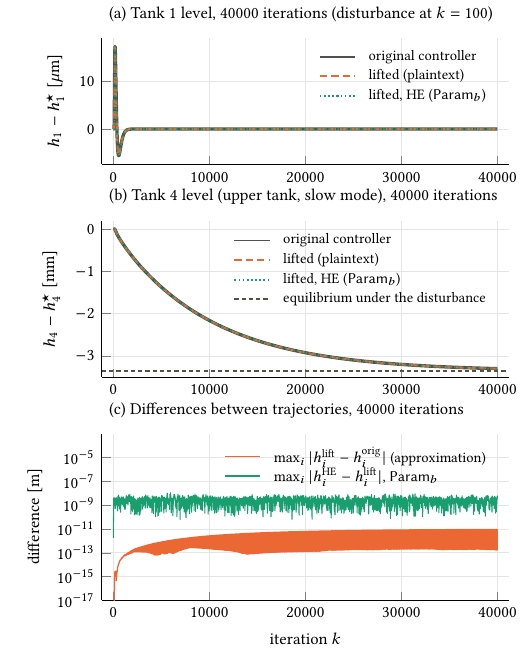}
        \caption{QTS closed-loop responses over $40\,000$ iterations, with a disturbance introduced at $k=100$. (a) Tank~1 water-level deviation. (b) Tank~4 water-level deviation; the dashed line indicates its disturbed equilibrium. (c) Maximum water-level differences due to lifting approximation and homomorphic evaluation.}
        \label{fig:qts-convergence}
    \end{minipage}
    \Description{Side-by-side closed-loop responses for IPP and QTS, each comparing nominal, plaintext lifted, and encrypted lifted controllers. The bottom panels separate lifting-approximation and homomorphic-evaluation errors.}
\end{figure*}

\Cref{fig:ipp-convergence,fig:qts-convergence} compare the nominal, plaintext lifted, and encrypted closed-loop trajectories for IPP and QTS, respectively.

\clearpage

\end{document}